\documentclass[bibyear]{aa} 

\usepackage{graphicx}
\usepackage{txfonts}
\usepackage{hyperref}
\usepackage{comment}
\usepackage{threeparttable} 
\usepackage{subcaption}
\usepackage{lscape}
\usepackage{natbib}
\bibpunct{(}{)}{;}{a}{}{,} 

\begin{document}

   \title{Physical conditions and chemistry of the gas toward Sgr C}


   \author{
          Jairo Armijos-Abenda\~no\inst{\ref{OAQ}}
          \and Sergio Mart\'in\inst{\ref{ESO.Chile},\ref{JAO}}
          \and Denise Riquelme-V\'asquez\inst{\ref{Serena}}
          \and Rolf G\"usten\inst{\ref{MPIfR}}
          \and V\'ictor~M.~Rivilla\inst{\ref{CAB}}
          \and Miguel~A.~Requena-Torres\inst{\ref{Towson}}
          }

   \institute{
          Observatorio Astron\'omico de Quito, Observatorio Astron\'omico Nacional, Escuela Polit\'ecnica Nacional, 170403, Quito, Ecuador\label{OAQ}
          \and European Southern Observatory, Alonso de Córdova, 3107, Vitacura, Santiago 763-0355, Chile\label{ESO.Chile}
          \and Joint ALMA Observatory, Alonso de Córdova, 3107, Vitacura, Santiago 763-0355, Chile\label{JAO}
          \and Departamento de Astronom\'ia, Universidad de La Serena, Ra\'ul Bitr\'an 1305, La Serena, Chile\label{Serena}
          \and Max-Planck-Institut f\"ur Radioastronomie, Auf dem H{\"u}gel 69, 53121 Bonn, Germany\label{MPIfR}
          \and Centro de Astrobiología (CAB), CSIC-INTA, Ctra. de Ajalvir Km. 4, 28850, Torrejón de Ardoz, Madrid, Spain\label{CAB}
          \and Department of Physics, Astronomy, and Geosciences, Towson University, Towson, MD 21252, USA\label{Towson}
             }

   \date{Received September 15, 1996; accepted March 16, 1997}

 
  \abstract{}
   {We investigate the physical conditions and processes responsible for the heating and influencing the chemistry of the molecular gas in the Sgr C region of the Galactic Center.}
   {We use IRAM 30-meter and APEX observations to derive column densities of eight molecules ($^{13}$CO, C$^{18}$O, HNCO, SiO, HOC$^+$, HCO, H$^{13}$CO$^+$, and CH$_3$CCH) for eight positions selected in Sgr C. We also analyze emission of the H42$\alpha$ recombination line to characterize the ionized gas in Sgr C. Data analysis is carried out under conditions of local thermodynamic equilibrium (LTE) and non-LTE. RADEX is used to constrain the gas density in the studied regions of Sgr C. We also use XMM-Newton data to estimate the X-ray ionization rate $\zeta_{\rm X}$. We compare the outputs of UCLCHEM chemical models with derived abundances of HNCO and SiO to constrain the cosmic-ray ionization rate $\zeta$ and the role of shocks in Sgr C.}
   {We derive kinetic temperatures of $\sim$40--70 K and gas densities of $\sim$10$^6$ cm$^{-3}$. We find that a ZAMS star of spectral type O5 is responsible for powering the Sgr C \ion{H}{ii} region, whereas another ZAMS star 09.5 is ionizing a nearby \ion{H}{ii} region. X-rays from Sgr A* would play a minimal role in gas heating when multiple velocity component regions are exposed to X-rays, but X-rays would have a greater impact on gas heating and/or chemistry when they are reflected on just one velocity component. However, in both cases the effects are much lower than those due to cosmic rays, because the $\zeta$ of 1.3$\times$10$^{-16}$ s$^{-1}$ is at least a factor of 7 higher than the $\zeta_{\rm X}$. The $\zeta$ value is constrained using UCLCHEM models that mimic shocks of 30 km s$^{-1}$ and 40 km s$^{-1}$ that reproduce the abundances derived for HNCO and SiO as well as their HNCO/SiO ratio. The chemical models show that the HNCO/SiO ratio increases as the shock velocity increases.
   Many molecules studied here provide evidence of expanding gas as probed by broad molecular lines and high negative velocities toward the nearby \ion{H}{ii} region and a shell of molecular gas previously discovered. We find that UV photons are required for the production of HCO toward one position of recent star formation, however, we calculate a HCO$^+$/HCO ratio of 16$\pm$2 - much higher than in Galactic photon dominated regions (PDRs) - supporting that the gas in this position is not as affected by UV photons as in PDRs.}
   {}

   \maketitle
%

\section{Introduction}

The Galactic Center (GC) hosts an extreme ISM that differs substantially from that of the Galactic disk, with molecular gas characterized by high temperatures and densities, large velocity dispersions, strong magnetic fields, and enhanced cosmic-ray and radiation fields~\citep{1996ARA&A..34..645M,2023ASPC..534...83H}. Most of the molecular gas in the inner few hundred parsecs is concentrated within the Central Molecular Zone (CMZ), a region extending roughly 200--300 pc around the GC~\citep{1996ARA&A..34..645M,2023ASPC..534...83H}. The CMZ contains a substantial reservoir of dense molecular gas and exhibits highly turbulent and dynamically complex conditions, making it an exceptional environment for studying the interplay between gas dynamics, interstellar chemistry, and star formation~\citep{2013MNRAS.429..987L,2016MNRAS.457.2675H,2023ASPC..534...83H}. However, despite its large reservoir of dense gas, the CMZ forms stars at a rate significantly lower than expected from star-formation relations established for molecular clouds in the Galactic disk~\citep{2013MNRAS.429..987L,2017MNRAS.469.2263B}, suggesting that the extreme physical conditions of the GC play an important role in regulating the evolution of molecular gas and star formation.

Sagittarius C (Sgr C) is a prominent molecular cloud complex and active star-forming region located within the CMZ.
Multi-wavelength observations have revealed several manifestations of the influence of energetic processes on the molecular gas of Sgr C, including non-thermal radio structures~\citep{2022ApJ...925..165H}, evidence for past X-ray irradiation associated with the supermassive black hole Sgr~A* flares through variable Fe K$\alpha$ emission~\citep{2018A&A...610A..34C}, and recent JWST observations revealing massive star formation and protostellar outflows~\citep{2025ApJ...983...19C}. 
Observations of \ion{C}{ii} have revealed an expanding ring-like structure around the giant Sgr C \ion{H}{II} region (an ionized gas shell of roughly 5 pc in size), possibly driven by stellar feedback or a past supernova event~\citep{2026A&A...710A.309R}. 
\cite{2025ApJ...988..252Z} mapped the magnetic-field morphology and strength in Sgr C using SOFIA/HAWS+ 214 $\mu$m polarimetry, finding field strengths from $\sim$30$\mu$G to 1 mG and evidence that the Sgr C \ion{H}{ii} region and stellar outflows shape the surrounding gas and magnetic-field structure. In addition, \cite{2025ApJ...983...20B} revealed a highly filamentary Sgr C \ion{H}{ii} region using JWST/NIRCam Br$\alpha$ observations and proposed that magnetic fields dominate the dynamics of the ionized gas, confining it into narrow filamentary structures. \cite{2025ApJ...983...66D} identified only a few massive young stellar object (YSO) candidates in Sgr C, together with a relatively high fraction of lower-mass YSO candidates, suggesting that Sgr C hosts limited star formation compared with other GC \ion{H}{ii} regions.
\ion{H}{i} absorption observations reveal velocity components toward the Sgr C complex, at $\sim$-60 km s$^{-1}$ and -100 km s$^{-1}$, associated with molecular gas~\citep{2010ApJS..191..275L}. These components indicate a complex line-of-sight structure in which atomic and molecular gas at different velocities overlap toward Sgr C. 
\cite{2026ApJ..1002...24L} found that a combined multi-wavelength orbital model favors a near-side location of Sgr C, consistent with previous estimates placing Sgr C $\sim$70-100 pc in front of the GC.
The Sgr C \ion{H}{II} region could have created a cavity in the molecular emission as well as regions of shocked and compressed gas \citep{1995ApJS...98..259L}.
Radio continuum observations \citep{1995ApJS...98..259L,2022ApJ...925..165H} have shown that Sgr C and a non-thermal filament (NTF) are closely associated in projection. The NTF, identified as filament 13 in \cite{2022ApJ...925..165H}, emits synchrotron radiation and could potentially contribute to the heating and/or chemistry of the molecular gas in Sgr C if the NTF and Sgr C are physically connected.
Two molecular shells with sizes of about 10 pc have been observed in Sgr C; these features may have originated from multiple supernova explosions or hypernova explosions \citep{2014ApJ...783...62T}.
Together, these studies establish Sgr C as a particularly valuable laboratory for investigating how stellar feedback, shocks, and high-energy radiation shape the physical and chemical properties of molecular gas in the GC.

\begin{figure*}
    \centering
    \includegraphics[width=1.0\textwidth]{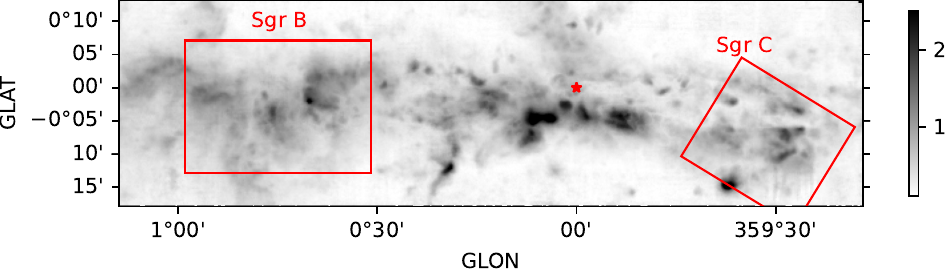}
    \caption{HCO$^+$ $J=1$--0 peak intensity emission \citep{2012MNRAS.419.2961J} in Kelvin showing $\sim$2$^\circ$ in longitude and $\sim$0.5$^\circ$ in latitude of the central region of the Milky Way. The red polygons indicate the Sgr B and Sgr C molecular complexes. The region delimited by the Sgr C polygon is shown in Figure \ref{fig:SgrC_positions}, where the positions studied in this manuscript are indicated. The red star indicates the position of Sgr~A*.}
    \label{fig:CMZfigure}
\end{figure*}

Sgr C, located at negative Galactic longitudes relative to Sgr~A* (see Figure \ref{fig:CMZfigure}), lies in a large-scale environment distinct from that of the cloud complexes Sgr B and Sgr A in the CMZ. Its extended gas appears less molecular and has a lower mean column density of H$_2$ \citep{2011ApJ...735L..33M,2025ApJ...984..156B,2026arXiv260220340L,2026MNRAS.546ag249K}, while showing strong 24 $\mu$m emission \citep{2009PASP..121...76C}. Both Sgr B and Sgr C are located near apocenters of the CMZ orbits \citep{2010ApJ...721..137B,2011ApJ...735L..33M,2026ApJ..1002...24L}, where gas-stream collisions may produce strong shocks and promote molecular cloud and massive star formation.

\subsection{Gas heating and chemistry: tracers}

The molecular gas in the CMZ is exposed to several potential heating and chemical drivers, including cosmic rays, shocks, and UV radiation.
In the Sgr B2 region, H$_3$O$^+$ observations indicate a cosmic-ray ionization rate of $\sim4\times10^{-16}$ s$^{-1}$, substantially higher than typical values in local dense molecular clouds, highlighting the importance of cosmic rays in shaping the physical and chemical conditions of CMZ gas~\citep{2006A&A...454L..99V}.
Shocks provide another important source of heating, with SiO and HNCO serving as complementary tracers of strong and weaker shock processing, respectively; SiO is enhanced by the destruction of dust grains, whereas HNCO can be released from grain mantles by relatively low-velocity shocks~\citep{2011A&A...527A.123G,2018RAA....18...15Y}. UV irradiation can instead drive photochemistry and efficiently destroy molecules such as HNCO in strongly irradiated regions~\citep{2011A&A...526A..54A}. 
The widespread SiO emission in Sgr B2 is well explained by shocks of 5-50 km s$^{-1}$ on timescales of $\lesssim$5$\times$10$^5$ years \citep{2020MNRAS.499.4918A}.
In Sgr B2, HCO and HOC$^+$ have been shown to be sensitive to the effects of UV radiation: UV photons dominate the heating and chemistry in dense \ion{H}{ii} regions, whereas high-temperature chemistry and a cosmic-ray ionization rate of $\sim10^{-16}$ s$^{-1}$ can reproduce the observed HOC$^+$ abundances in quiescent gas; shocks are additionally required to explain the highest HCO abundances~\citep{2020ApJ...895...57A}.
The HCO$^+$/HOC$^+$ ratio is sensitive to the fractional ionization of molecular gas, as the relative abundances of the two isomers depend on the destruction of HOC$^+$ through its reaction with H$_2$ and on dissociative recombination \citep{2002ApJ...578L..87S}. Chemical models further indicate that HCO$^+$/HOC$^+$ and HCO$^+$/HCO ratios can help discriminate between UV-driven and X-ray-driven chemistry \citep{2007A&A...461..793M}. In particular, for specific model conditions, \cite{2007A&A...461..793M} predicted HCO$^+$/HOC$^+\sim100$ for a photo dissociation region (PDR), compared with $\sim10$ for a region dominated by X-rays (XDR). However, enhanced HOC$^+$ abundances can also result from cosmic-ray-driven chemistry \citep{2020ApJ...895...57A}; therefore, although the HCO$^+$/HOC$^+$ ratio provides a useful constraint on the ionization environment, it is not uniquely diagnostic of X-ray irradiation and should be interpreted together with independent tracers of UV radiation, X-rays, and shocks.
These results demonstrate that HNCO, SiO, HCO, and HOC$^+$ provide complementary diagnostics of the mechanisms governing gas heating and chemistry, motivating their combined use to investigate the relative importance of shocks, cosmic rays, and UV radiation in Sgr C.

\cite{2016A&A...595A..94I} found a correlation between the width of the H$_2$CO and the gas temperature across seven CMZ clouds, suggesting that turbulence is a critical driver of gas heating. Their analysis revealed temperature variations between different velocity components of the same source, and even within individual components, indicating that multiple mechanisms may simultaneously drive heating within a single cloud. \cite{2016A&A...586A..50G} also argued that turbulent heating adequately accounts for observed gas temperatures in dense CMZ regions (10$^4$-10$^5$ cm$^{-3}$), concluding that cosmic rays are likely not the main heating driver in these environments.

The possible impact of X-rays on the molecular gas in Sgr C is particularly relevant given the prominent 6.4 keV Fe K$\alpha$ emission, a characteristic tracer of X-ray irradiation and reflection from molecular material~\citep{2013PASJ...65...33R,2018A&A...610A..34C}. Recent X-ray observations have revealed complex diffuse emission in the region, including components possibly associated with a young supernova remnant~\citep{2026ApJ..1001..197Z}. However, the detection of the 6.4 keV line alone is insufficient to quantify the contribution of X-rays to the heating and chemistry of the molecular gas; therefore, it is necessary to estimate the X-ray ionization rate $\zeta_{\rm X}$ to assess their potential impact.

\subsection{Physical conditions and their tracers}

The gas temperature can be estimated by analyzing the emission from symmetric top molecules such as CH$_3$CCH and CH$_3$CN, which have been used to derive gas temperatures of $\sim$50-100 K for cloud complexes in the CMZ \citep{1985A&A...142..381G,2015MNRAS.446.3842A,2022A&A...668A.183B}. 
A cold gas component of 25-50 K and a warm gas component of 50-120 K have been found toward the CMZ using ammonia inversion lines \citep{1993A&A...280..255H,2017ApJ...850...77K, 2013A&A...549A..36R}.
On the other hand, the gas density can be calculated by fitting the molecular line emission with the statistical equilibrium radiative transfer code RADEX \citep{2007A&A...468..627V} as in the study by \cite{2018ApJ...868....7M}, where the gas densities of 10$^3$-10$^4$ cm$^{-3}$ and of (0.8-4)$\times$10$^5$ cm$^{-3}$ were calculated for the low- and high-density components, respectively, of three GC clouds (the 50 km s$^{-1}$ cloud, the 20 km s$^{-1}$ cloud and the "Brick"). Using the RADEX code, \cite{2020MNRAS.499.4918A} found gas densities of $\sim$10$^5$ cm$^{-3}$ for the Sgr B2 cloud. We will use CH$_3$CCH and RADEX to study the physical conditions of the gas in Sgr C.

In this work, we combine the four molecular tracers introduced above -HCO, HOC$^+$, SiO and HNCO - with the HCO$^+$/HOC$^+$ and HCO$^+$/HCO ratios to investigate the main drivers of gas heating in Sgr C. We also analyze the emission of the H42$\alpha$ hydrogen recombination line to probe the physical conditions of the associated ionized gas. Carbon monoxide isotopologues are used as proxies for H$_2$.
We analyze the molecular emission under LTE (local thermodynamic equilibrium) and non-LTE conditions to characterize the physical properties of the gas in Sgr C. We use archival X-ray observations to estimate the $\zeta_{\rm X}$.
In addition, we compare HNCO and SiO abundances derived from our observations with those predicted by chemical models \citep{2025A&A...703A..46D} to assess whether shocks can account for the observed abundances and to constrain the cosmic-ray ionization rate $\zeta$ relevant to their chemistry.
We describe the observations used in our study and the reduction of data in Section \ref{Observations}, whereas our sample positions are described in Section \ref{positions}.
We present the analysis and results of millimeter and X-ray observations in Sections \ref{radio_analysis} and \ref{X-rays}, respectively. We discuss our results in Section \ref{Discussion} and present our conclusions in Section \ref{Conclusion}.

\section{Observations and data reduction}\label{Observations}

To achieve the goals of the present work, we used observations performed with the IRAM 30-meter and APEX\footnote{APEX, the Atacama Pathfinder Experiment was a collaboration between the Max-Planck-Institut f\"ur Radioastronomie, the Onsala Space Observatory (OSO), and the European Southern Observatory (ESO).} telescopes, as well as ancillary data at different wavelengths.

\begin{figure*}
    \centering
    \includegraphics[width=1.0\textwidth]{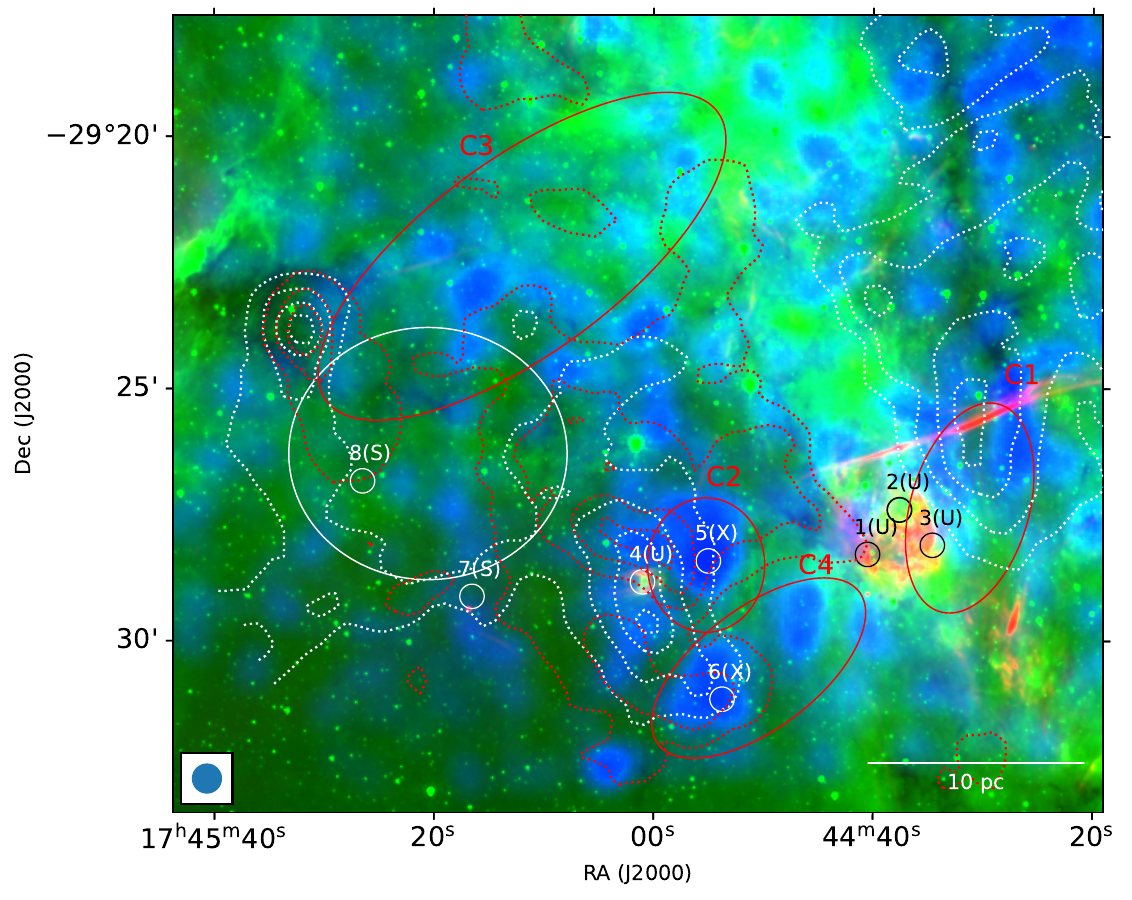}
    \caption{Sgr C viewed at three wavelengths. Green is the 8 $\mu$m emission from Spitzer \citep{2009PASP..121..213C}, blue is the 6.4 keV Fe K$\alpha$ line emission observed in 2000 with the XMM Newton telescope (see Section \ref{Xray_obs}), and red is the 20 cm emission taken with MeerKAT \citep{2019Natur.573..235H,2022ApJ...925..165H}. The MeerKAT and 8 $\mu$m data have resolutions of 4$\arcsec$ and 1.9$\arcsec$, respectively. The eight positions studied in this paper are indicated as black or white circles with the size of the IRAM 30-meter telescope beam of 28\arcsec at 86 GHz. The HCN $J=1$--0 emission from MOPRA \citep{2012MNRAS.419.2961J} integrated in the velocity ranges of -120 to -70 km s$^{-1}$ and of -70 to -10 km s$^{-1}$ is shown with white-dotted and red-dotted contours, respectively. Contours levels start at $3\sigma$ ($\sigma$=6 K km s$^{-1}$) and increase in $1.7\sigma$ steps. The big white ellipse outlines one of the molecular shells (Shell 2) discovered by \cite{2014ApJ...783...62T}. The beam size of the Mopra data (39$\arcsec$) is shown as a filled circle on the left-bottom corner. Red ellipses show four regions (C1, C2, C3, and C4) composed of bright clumps of the Fe K$\alpha$ emission at 6.4 keV studied in \cite{2018A&A...612A.102T}. A scale bar of 10 pc is shown on the right-bottom corner.}
    \label{fig:SgrC_positions}
\end{figure*}

\begin{figure}
    \includegraphics[clip,width=0.5\textwidth]{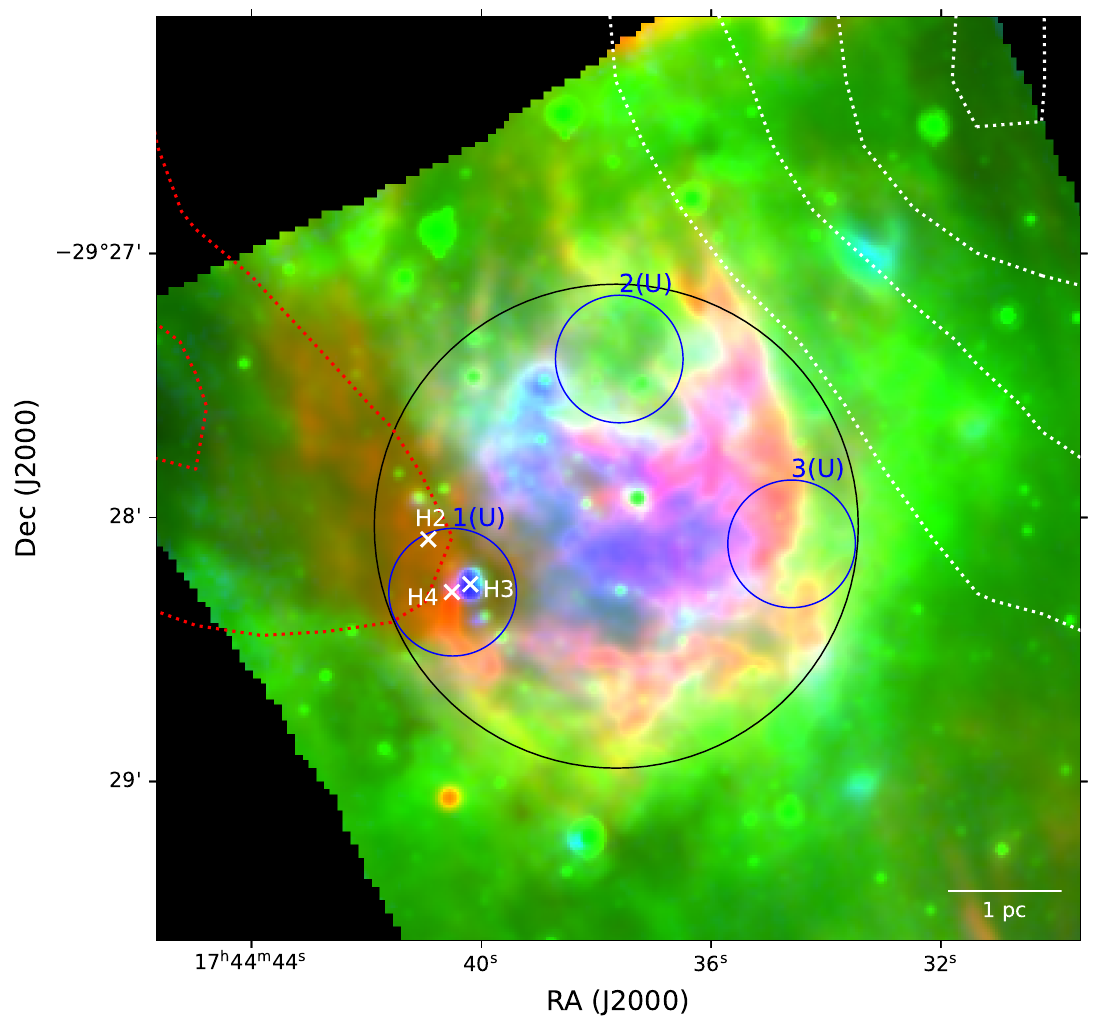}
    \caption{Zoom to the Sgr C \ion{H}{ii} region at three wavelengths. Green and red colors, as well as the white-dotted and red-dotted contours are the same as in Figure \ref{fig:SgrC_positions}.
    Blue is the 25 $\mu$m emission from SOFIA \citep{2020ApJ...894...55H}.
    The blue circles with the size of the IRAM 30-meter telescope beam of 28\arcsec at 86 GHz show the positions 1(U), 2(U), and 3(U).
    The big black circle with a radius of 55$\arcsec$ encloses the Sgr C \ion{H}{ii} region studied in Section \ref{ionized_H2}. We show in this figure the position of the three UC \ion{H}{ii} regions H2, H3 and H4 studied in \cite{2019ApJ...872..171L} using white crosses. 
    A scale bar of 1 pc is shown in the right-bottom corner.}\label{shell_gas}
\end{figure}

\subsection{IRAM 30-meter observations}

The observations made with the IRAM 30-meter telescope (project ID 055-21) covered the frequencies of the molecular transitions and hydrogen recombination line of interest as listed in Table \ref{tab:mol_lines}. We observed eight selected positions (1(U), 2(U), 3(U), 4(U), 5(X), 6(X), 7(S), and 8(S)) in Sgr C as described in Section \ref{positions}.
The IRAM 30-meter observations were carried out on 12 September 2021 and 10 November 2021.
We used the Eight MIxer Receiver \citep[EMIR,][]{2012A&A...538A..89C}, simultaneously recording the horizontal and vertical polarizations in the E090 and E230 bands, covering the frequency ranges of 84-92 GHz, 108-112 GHz, and 258-262 GHz. We used the WILMA (Wideband Line Multiple Autocorrelator) and the FTS (Fast Fourier Transform Spectrometer) as backends for these observations, which provide a spectral resolution of 2 MHz ($\sim$7 km s$^{-1}$) and 200 kHz ($\sim$0.66 km s$^{-1}$), respectively.
In this work, we only used data from the FTS backend, except in the analysis in Section \ref{HOCp_mol}.
Spectra were calibrated using the two-load method \citep{2012A&A...538A..89C}. The angular resolution obtained with the IRAM 30-meter telescope ranges from 9.4$\arcsec$ to 28.8$\arcsec$ at the observed frequencies (see Table \ref{tab:mol_lines}). The spectra were calibrated on the antenna temperature scale (T$_a^*$), then converted to the main beam temperature (T$_{\rm mb}$), using main-beam efficiencies provided by the observatory.
We chose position switching as the observing mode with the emission-free reference position $\alpha_{J2000}$=$17^{\text{h}}46^{\text{m}}00.1^{\text{s}}$ and $\delta_{J2000}$=$-29^{\circ}16'47.0''$. 
Test observations of the CS $J=3$--2 and $J=5$--4 transitions with the IRAM 30-meter telescope by \cite{Martin2008} showed that the reference position used in our observations is a good reference position for sources at negative longitudes in the CMZ. 


With a nominal integration time of $\sim$30 min per pointing, we achieved rms noise levels of $\sim$10 mK at 84–92 GHz, $\sim$20 mK at 108-112 GHz, and $\sim$30 mK at 258-262 GHz, at a spectral resolution of $\sim$3 km s$^{-1}$, toward the eight target positions. There were two exceptions due to poor atmospheric conditions: a) positions 3(U), 6(X), and 8(S) were observed for only 2 min per pointing, resulting in a higher rms noise level of $\sim$150 mK at a spectral resolution of $\sim$3 km s$^{-1}$ in the 258-262 GHz range; and b) the $J=1$--0 transitions of $^{13}$CO and C$^{18}$O were not observed toward positions 3(U), 6(X), and 8(S).

We imported the calibrated IRAM 30-meter data into \textsc{MADCUBA}\footnote{Madrid Data Cube Analysis (\textsc{MADCUBA}) on ImageJ, a software developed at the Center for Astrobiology (CAB) in Madrid, version 9.5.09 (2023 August 31) at \url{https://cab.inta-csic.es/madcuba}.} \citep{2019A&A...631A.159M} to subtract a baseline of 0th or 1st order and perform spectral averaging.

\begin{table}
	\centering
	\caption{Observed spectral lines.}
	\label{tab:mol_lines}
	\begin{tabular}{lcccc} 
	\hline
	Molecular transition\tablefootmark{a} & $\nu$ & E$_{\rm upper}$ & HPBW \\
		       & (GHz) & (K) & (\arcsec) \\
	\hline
	HCO(1$_{0,1}$-0$_{0,0}$)\tablefootmark{b} & 86.671 & 4.2 & 28.3 \\
	HOC$^+$(1-0) &    89.487 & 4.3 & 27.6 \\
	C$^{18}$O(1-0) & 109.782 & 5.3 & 22.4\\
	C$^{18}$O(2-1) & 219.560 & 15.8 & 28.4 \\
    $^{13}$CO(1-0) & 110.201 & 5.3 & 22.3\\
	$^{13}$CO(2-1) & 220.399 & 15.9 & 28.3  \\
	H$^{13}$CO$^+$(1-0) & 86.754 & 4.2 & 28.4  \\
    H$^{13}$CO$^+$(3-2) & 260.255 & 25.0 & 9.5 \\
    HNCO(4$_{0,4}$-3$_{0,3}$) & 87.926 & 10.6 & 28.0 \\
    HNCO(4$_{1,3}$-3$_{1,2}$) & 88.239 & 53.9 & 27.9 \\
    SiO(2-1) & 86.847 & 6.3 & 28.3 \\
    SiO(6-5) & 260.518 & 43.8 & 9.4   \\ 
    CH$_3$CCH(5$_K$-4$_K$)\tablefootmark{c} & 85.457 & 12.3 & 28.8  \\   
    H42$\alpha$ & 85.688 & ... & 28.7 \\
	\hline
	\end{tabular}
    \tablefoot{The frequency $\nu$ and upper energy level E$_{\rm upper}$ for each transition is obtain from the JPL catalogue \citep{1998JQSRT..60..883P}.
\tablefoottext{a}{The spectral lines were observed with the IRAM 30-meter telescope, except the C$^{18}$O(2-1) and $^{13}$CO(2-1) transitions observed with APEX.}
\tablefoottext{b}{Formed by four hyperfine lines, but only the frequency of the most intense ($F=2$-1) of the four lines is given.}
\tablefoottext{c}{$K$ takes values of 0, 1, 2, 3, and 4, but only the frequency of the most intense ($K=0$) of the five components is given.}}
\end{table}

\subsection{APEX observations}

In addition, we used $^{13}$CO and C$^{18}$O $J=2$--1 data from the large-scale high-sensitivity survey toward the CMZ using the 12-meter Atacama Pathfinder EXperiment (APEX) telescope (Riquelme-V\'asquez et al. in preparation). The APEX observations were performed in several periods between March 2017 and September 2018. The survey used the PI230 receiver that was observed in a frequency setup centered at 218.8 GHz, which allows simultaneous observations from 213.0 to 220.8 GHz and from 228.8 to 236.6 GHz and covered the entire CMZ region: $1.72\leq l \leq358.71,-0.31 \leq b \leq+0.4$. For this work, we extracted the $J=2$--1 transition of the $^{13}$CO and C$^{18}$O data observed toward the eight selected regions of Sgr C. We used the Fast Fourier Transform Spectrometer \cite[FFTS4G,][]{2012A&A...542L...3K} as the backend, providing a resolution of 61.03 kHz. The angular resolution of the telescope at this frequency is 28.4\arcsec. The calibration was performed offline with standard APEX calibration procedures, with an estimated error of 10\% in intensity. The data in units of T$_a^*$ were converted to T$_{\rm mb}$ using $\eta_{\mbox{mb}}=0.71$. Data were reduced using the CLASS package of the GILDAS software\footnote{\url{https://www.iram.fr/IRAMFR/GILDAS/}}. We subtracted a polynomial base order 1. Further details of the observations, off-positions, calibration, and data reduction will be presented in the work by Riquelme-V\'asquez et al. (in preparation). 
From the oversampled survey we extracted spectra at the nominal positions of this study (see Table \ref{tab:positions_offsets}).
The rms noise level of the resultant spectra ranges from 60 to 100 mK at a spectral resolution of $\sim$3 km s$^{-1}$.

Using \textsc{MADCUBA}, the 30-meter IRAM and APEX spectra were smoothed to a spectral resolution of $\sim$3 km s$^{-1}$ suitable to resolve typical molecular line widths of 10-20 km s$^{-1}$ in the GC.

\subsection{XMM-Newton observations}\label{Xray_obs}

The X-ray data used in our study were obtained with the EPIC/MOS instruments \citep{2001A&A...365L..27T,2001A&A...365L..18S} of the XMM-Newton telescope in 2000 (ObsID: 0112970701). These data had an exposure time of 24694 seconds. Using the emchain task of the Science Analysis Software\footnote{https://www.cosmos.esa.int/web/xmm-newton/what-is-sas} (SAS, version 19.1.0), we run the default pipeline processing, thus obtaining the calibrated event lists. In addition, we have used the \textsc{SAS} evselect task to create the 6.3-6.5 keV emission map shown in Figure \ref{fig:SgrC_positions}, revealing the 6.4 keV Fe K$\alpha$ line emission. This map has 4.4\arcsec pixel size and was smoothed using a Gaussian kernel of 11\arcsec radius. X-ray data observed with the XMM-Newton telescope toward Sgr C for different years are available in the XMM-Newton database\footnote{https://nxsa.esac.esa.int/nxsa-web/\#search}; however 
we decided to analyze X-ray data from 2000 because we were interested in quantifying the flux of the 6.4 keV Fe K$\alpha$ line and the X-ray luminosity toward the studied regions during the peak of the 6.4 keV Fe K$\alpha$ line brightness, especially in regions C2 and C4 (see Figure \ref{fig:SgrC_positions}), which has decreased by $\sim$50\% in 12 years \citep{2018A&A...612A.102T}.

\section{Sample positions toward Sgr C}\label{positions}

We have selected eight positions that probe gas exposed to different high-energy phenomena for our study. The positions are shown in the multiwavelength image of Sgr C in Figure \ref{fig:SgrC_positions}. 

To study the possible effects of UV photons on gas heating and/or chemistry, we have selected four positions 1(U), 2(U), 3(U), and 4(U) toward regions showing intense 20-cm emission. Positions 1(U)-3(U) were pointed toward the Sgr C \ion{H}{ii} region (see Figure \ref{shell_gas}).
The IRAM 30m telescope beam at position 1(U) covered the positions of three ultra-compact (UC) \ion{H}{ii} regions (H2, H3, and H4) studied in \cite{2019ApJS..244...35L}.
A compact core coincides with the position of the UC \ion{H}{ii} region H3 \citep{2019ApJS..244...35L}. 
\cite{2013ApJ...775L..50K} found evidence of an embedded massive protostar driving an outflow toward an Extended Green Object, whose position is located at less than $\sim$3\arcsec (0.1 pc at the GC distance) from H3. Thus, our observations toward position 1(U) sample a region exposed to UV radiation where recent star formation occurs.
As seen in Figure \ref{fig:SgrC_positions}, position 4(U) traces intense 20 cm emission, but also 8 $\mu$m emission. The 8 $\mu$m emission peaks toward the center of the telescope beam at position 4(U).
The \ion{H}{ii} gas in position 4(U) coincides with the HCN $J=1$--0 emission peak at [-120,-70] km s$^{-1}$. At the same time, this \ion{H}{ii} region is located between two emission peaks of the HCN $J=1$--0 transition at velocities of [-70, -10] km s$^{-1}$.

In addition, we observed two regions in Sgr C, positions 5(X) and 6(X), toward the regions C2 and C4 exposed to X-ray emission (see Figure \ref{fig:SgrC_positions}). As mentioned above, these two regions showed emission peaks of X-rays in 2000, which could have affected the chemistry of the molecular gas associated with Sgr C.
Two more positions were added to our sample, positions 7(S) and 8(S), which were observed toward a molecular shell, named Shell 2, studied by \cite{2014ApJ...783...62T}.
We observed position 7(S) toward an emission peak of the HCN $J=1$--0 transition (see Figure \ref{fig:SgrC_positions}). Position 8(S) was pointed toward an internal region of Shell 2. In both regions, shocks created by the expansion of the gas could be affecting the chemistry and driving the gas heating. 
The main suspected mechanism for heating the molecular gas of our target regions is indicated in Table \ref{tab:positions_offsets}.

\begin{table}
\caption{Positions observed in Sgr C.}
\centering
\label{tab:positions_offsets}
\begin{tabular}{lcc} 
\hline
Pos. & Suspected main & $\Delta\alpha$\tablefootmark{a},$\Delta\delta$\tablefootmark{a}  \\
     & heating mechanism & (\arcsec,\arcsec) \\
\hline
1(U) & UV-photons & (0,0) \\
2(U) & UV-photons & (-37,55) \\
3(U) & UV-photons & (-77,11) \\
4(U) & UV-photons & (261,-34) \\
5(X) & X-rays & (192,-7) \\
6(X) & X-rays & (173,-173) \\
7(S) & Shocks & (470,-50) \\
8(S) & Shocks & (600,86) \\
\hline
\end{tabular}
\tablefoot{
\tablefoottext{a}{Offsets are relative to the position of the ultra compact \ion{H}{ii} region labeled as H4 in \cite{2019ApJ...872..171L}, with $\alpha$ (J2000)=$17^{\text{h}}44^{\text{m}}40.50^{\text{s}}$ and $\delta$ (J2000)=$-29^\circ28'16.99''$.}}
\end{table}

\section{Analysis of the mm data}\label{radio_analysis}

Here, we have analyzed the mm data of the following tracers: the H42$\alpha$ line (tracing ionized gas), $^{13}$CO and C$^{18}$O (proxies of H$_2$), HNCO and SiO (tracers of shocks), HOC$^+$ and HCO (tracers of the effects of UV radiation and/or X-rays on the ISM) and CH$_3$CCH (gas thermometer). We have included H$^{13}$CO$^+$ in our study because this molecule will be used below to derive the HCO$^+$/HOC$^+$ and HCO$^+$/HCO ratios, which are considered useful diagnostics of the effects of X-rays and/or UV photons on ISM.

\subsection{Ionized hydrogen}\label{ionized_H2}

\begin{figure*}
\centering
	\includegraphics[width=18cm]{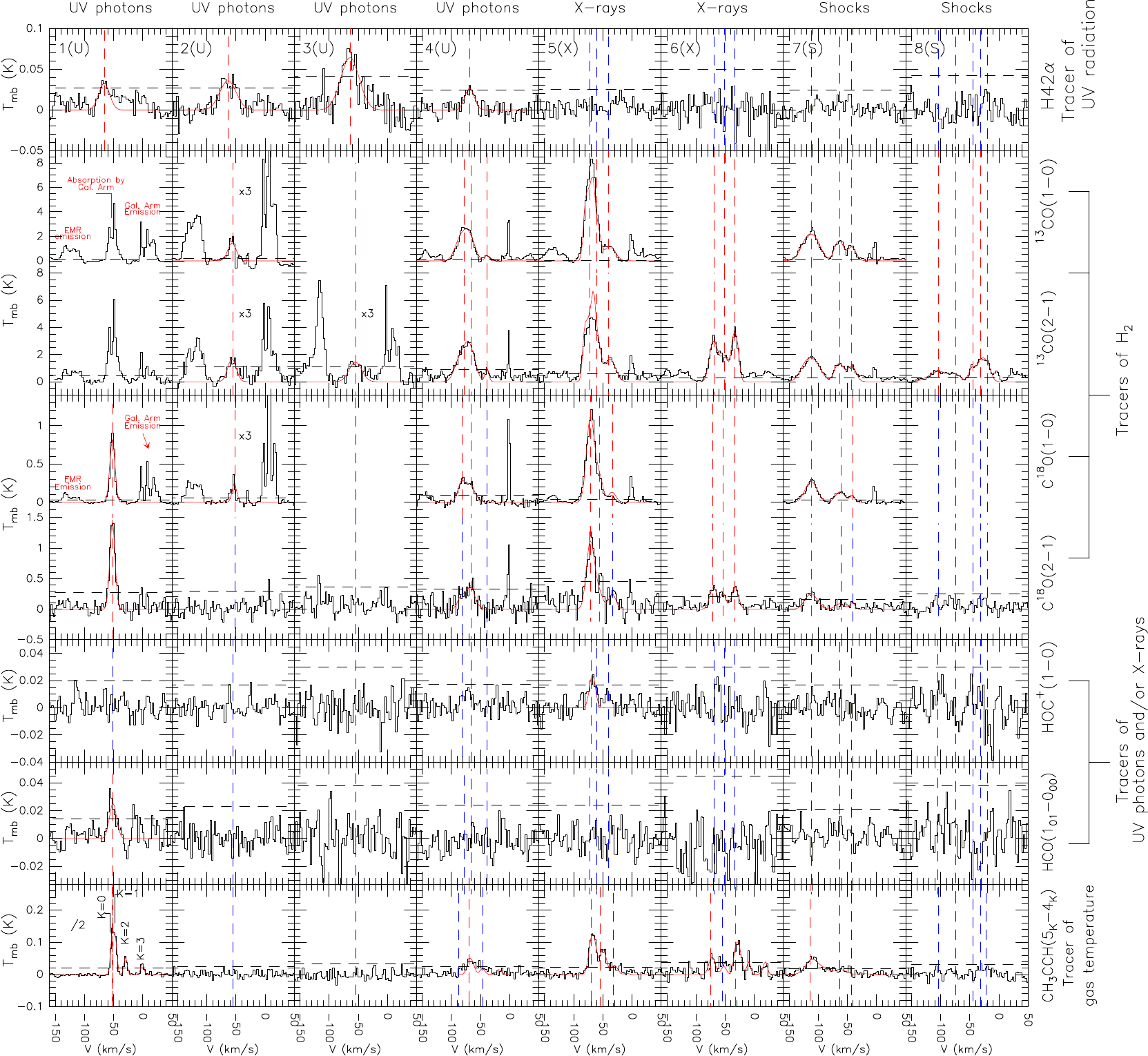}
    \caption{From the top to the bottom: spectra of the H42$\alpha$ RRL, $^{13}$CO $J=1$--0 and $J=2$--1, C$^{18}$O $J=1$--0 and $J=2$--1, HOC$^+$ $J=1$--0, HCO 1$_{01}$-0$_{00}$ $F=2$-1, and CH$_3$CCH 5$_{\rm K}$-4$_{\rm K}$ transitions (labeled at the end of each row, where the type of tracer is also indicated) observed toward eight positions of Sgr C. On the top of each column, we labeled the suspected mechanism heating the gas. The eight positions (indicated on the map of Figure \ref{fig:SgrC_positions}) are labeled on the left-top corner of each panel of the first row. The red and vertical dashed red lines indicate our best fits to the spectral lines and their LSR velocities, respectively, obtained with \textsc{MADCUBA}. The vertical dashed blue lines indicated in some spectra are velocity components shown by C$^{18}$O for position 1(U), and by $^{13}$CO for the other positions, but not detected in the spectra of H42$\alpha$ and other molecules. The $^{13}$CO $J=1$--0 and $J=2$--1 spectra are multiplied by 3 for better visualization in positions 2(U), as well as the $^{13}$CO $J=2$--1 spectrum in position 3(U). The C$^{18}$O $J=1$--0 spectrum in position 2(U) was also multiplied by 3 for better visualization. The emission from the Galactic arms and EMR is indicated in the spectrum of the ground state transition of $^{13}$CO and C$^{18}$O in position 1(U). The $^{13}$CO $J=1$--0 and $J=2$--1 lines are absorbed by a Galactic arm at $\sim$-55 km s$^{-1}$ in position 1(U). The horizontal dashed line indicates the $3\sigma$ level in each spectrum.}
    \label{fig:mol_group1}
\end{figure*}

Radio recombination lines (RRL) are good tracers of the ionized gas. We have detected the emission from the H42$\alpha$ RRL toward positions 1(U)-4(U) in Sgr C (see the first row of Figure \ref{fig:mol_group1}) expectedly as the four positions were selected as emission peaks of the 20 cm continuum map shown in Figure \ref{fig:SgrC_positions}. In Table \ref{tab:RRL_parameters}, we have derived the radial velocity ($V_{\rm LSR}$), the full width at half maximum (FWHM) and the line intensity ($I$) of the H42$\alpha$ RRL for the above four regions using the Gaussian fitter of the \textsc{MADCUBA} package \citep{2019A&A...631A.159M}, whereas we calculated a $3\sigma$ upper limit to the intensity of the H42$\alpha$ RRL for positions 5(X), 6(X), 7(S) and 8(S), where this line emission is not detected above $3\sigma$. 
Our best Gaussian fits to the RRL are shown with red lines in the first row of Figure \ref{fig:mol_group1}. 
Positions 2(U)-3(U) show a wider H42$\alpha$ RRL than in positions 1(U) and 4(U), which could be caused by the overlap of multiple velocity components in gas with broader line widths.

Moreover, we have calculated the continuum flux ($S_{\rm c}$) from the H42$\alpha$ line assuming that the emission is optically thin and the mean electron temperature ($T_{\rm e}$) of 6300 K for compact \ion{H}{ii} regions in the GC \citep{1985MNRAS.215P..69G} using the following equation:

\begin{equation}\label{ecuacion}
\left(\frac{S_{\rm c}}{\text{Jy}}\right) = \frac{5.9\,\,a(\nu, T_{\rm e})}{6985} \,\, \left(\frac{T_{\rm e}}{\text{K}}\right)^{1.15} \,\, \left(\frac{I}{\text{K}}\right) \,\, \left(\frac{FWHM}{\text{km} \,\, \text{s}^{-1}}\right) \,\, \left(1+Y^+\right) \,\, \left(\frac{\nu}{\text{GHz}}\right)^{-1.1} ,
\end{equation}

where $I$ and FWHM are the parameters calculated from the H42$\alpha$ RRL given in Table \ref{tab:RRL_parameters}, $Y^+$ is the helium-to-hydrogen ratio equal to 0.073 for GC clouds \citep{2018MNRAS.476.2446A}, $\nu$ is the frequency, 5.9 is a factor that accounts for the conversion from Kelvin to Jansky\footnote{https://publicwiki.iram.es/Iram30mEfficiencies}, and $a(\nu,T_{\rm e})$ is a correction factor equal to 0.87 calculated using the equation of \cite{1967ApJ...147..471M}:

\begin{equation}\label{factorc}
\begin{split}
    a(\nu, T_{\rm e}) = 0.366\left( \frac{\nu}{\text{GHz}} \right)^{0.1} \left( \frac{T_{\rm e}}{\text{K}} \right)^{-0.15} \\
    \times \left\{ \ln \left(4.995 \times 10^{-2}\left( \frac{\nu}{\text{GHz}} \right)^{-1} \right) + 1.5 \ln \left( \frac{T_{\rm e}}{\text{K}} \right) \right\} .
     \end{split}   
\end{equation}

Our assumption of optically thin emission is based on evidence showing that ionized gas in CG clouds emits under LTE and optically thin conditions \citep{2018MNRAS.476.2446A}. The values of $S_{\rm c}$ for our studied positions are listed in Table \ref{tab:RRL_parameters}. Here, we have verified the validity of the assumed $T_{\rm e}$ by calculating its value using Equation \ref{ecuacion}. For this calculation, we first measured the continuum flux at 1.28 GHz from the MeerKAT map (see Figure \ref{fig:SgrC_positions}) for regions 1(U)-4(U). Then, these values were extrapolated to a frequency of 85.69 GHz as $S_{\rm c}^{85.69}=S_{\rm c}^{1.28} \left(\frac{85.69 \,\,\text{GHz}}{1.28 \,\, \text{GHz}} \right)^{-0.1}$ assuming a thermal optically thin emission. In this way, we obtain a mean $T_{\rm e}$ of 5530$\pm$730 K, which is slightly lower than the value assumed for our calculations.

We also derived the electron density ($n_{\rm e}$) using the expression given in \cite{1969ApJ...156..269S}:

\begin{equation}\label{equa1}
\begin{split}
    \left( \frac{n_{\rm e}}{\text{cm}^{-3}} \right) = 98.152 \,\, a(\nu, T_{\rm e})^{-0.5} \left( \frac{T_{\rm e}}{\text{K}} \right)^{0.175} \left( \frac{\nu}{\text{GHz}} \right)^{0.05} \\
    \times \left(\frac{S_{\rm c}}{\text{Jy}} \right)^{0.5} \left( \frac{D}{\text{kpc}}\right)^{-0.5} \left( \frac{\theta}{\text{arcmin}} \right)^{-1.5} ,
    \end{split}
\end{equation}

where $D$ is the distance to the GC equal to 8.2 kpc \citep{2019A&A...625L..10G},
and $\theta$ is the source size assumed to be equal to the telescope beam size at the frequency of the H42$\alpha$ line.

The derived values of $n_{\rm e}$ are included in Table \ref{tab:RRL_parameters}. The values of $n_{\rm e}$ are in the range of $\sim$158-335 cm$^{-3}$ for positions 1(U)-3(U), which are consistent with those of 206 cm$^{-3}$ derived for the Sgr C \ion{H}{ii} region using observations with a resolution of $\sim$2\arcmin \citep{1995ApJS...98..259L}.

Recent JWST observations revealed that the ionized gas in Sgr C has a highly filamentary and inhomogeneous structure. \cite{2025ApJ...983...20B} derived $n_{\rm e}$ values ranging from $\sim$200 cm$^{-3}$ for the extended diffuse gas in the Sgr C \ion{H}{ii} region to several 10$^3$--10$^4$ cm$^{-3}$ for compact filaments and ionization fronts. Our $n_{\rm e}$ values are consistent with those reported for the diffuse ionized gas in Sgr C.
Two compact \ion{H}{ii} regions, mm1 and mm2 \citep{2025ApJ...983...20B}, with $n_{\rm e}$ values of 5640 and 8856 cm$^{-3}$, respectively, fall within the beam of our observations toward position 1(U). These densities are substantially higher than the value derived for position 1(U), indicating that our H42$\alpha$ observations trace diffuse ionized gas instead than the compact \ion{H}{ii} regions.

We have also estimated the number of Lyman ionizing (uncorrected by opacity) photons ($N^{'}_{\rm Lyc}$) of (2.93$\pm$0.48)$\times$10$^{49}$ s$^{-1}$ for the Sgr C \ion{H}{ii} region (delimited by the large black circle shown in Figure \ref{shell_gas}) using the equation by \cite{1974A&A....32..269M}:

\begin{equation}\label{equation3}
\begin{split}
    \left(\frac{N^{'}_{\rm Lyc}}{\text{s}} \right) = 4.761\times10^{48}\,\, a(\nu, T_{\rm e})^{-1} \left( \frac{\nu}{\text{GHz}} \right)^{0.1}\\
    \times \left( \frac{T_{\rm e}}{\text{K}}\right)^{-0.45} \left( \frac{S_{\rm c}}{\text{Jy}} \right) \left( \frac{D}{\text{kpc}}\right)^2.
\end{split}
\end{equation}

\begin{figure*}
\centering
    \includegraphics[width=18cm]{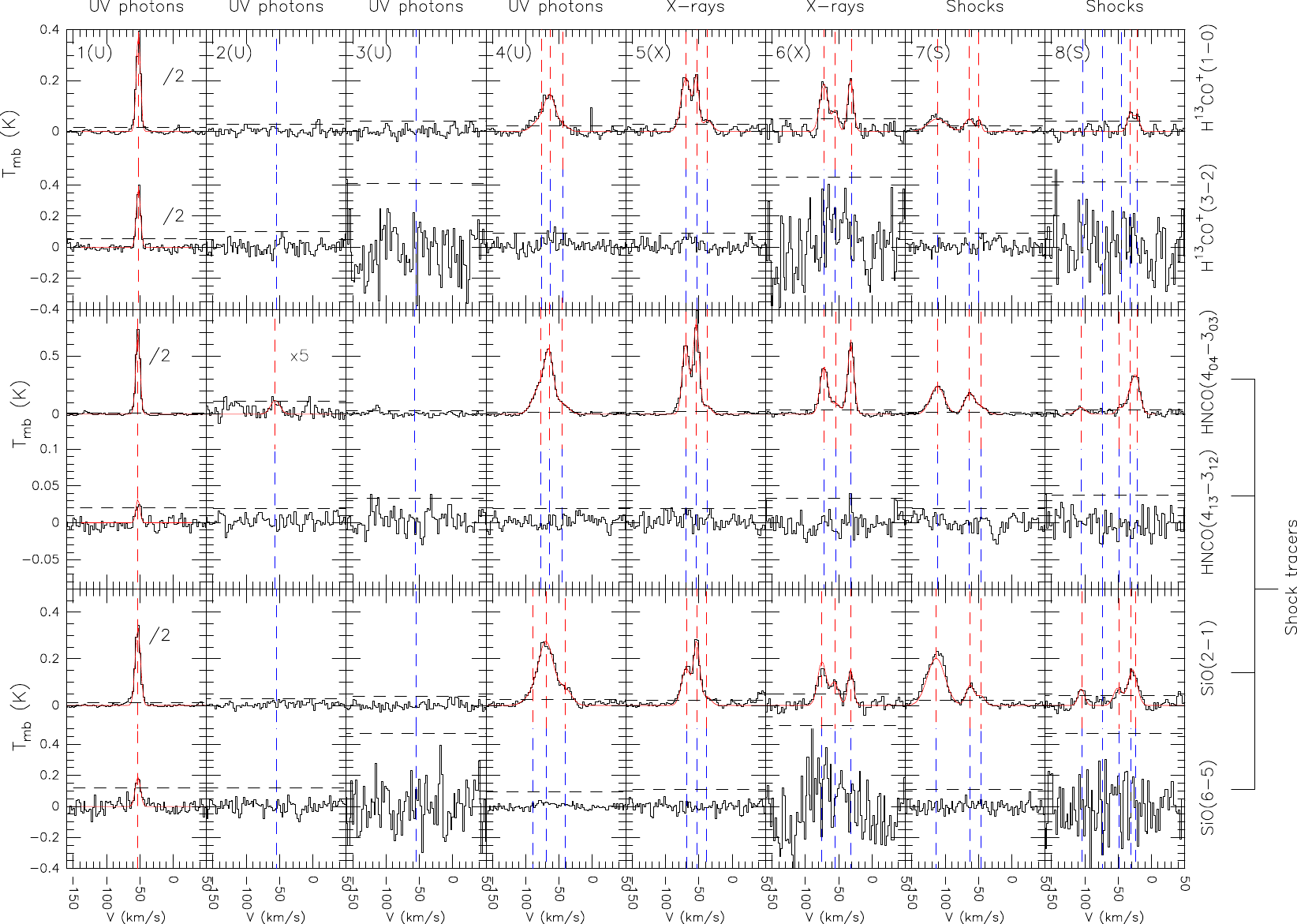}
    \caption{From the top to the bottom: spectra of the H$^{13}$CO$^+$ $J=1$--0 and $J=3$--2, HNCO 4$_{04}$-3$_{03}$ and 4$_{13}$-3$_{12}$, and SiO $J=2$--1 and $J=6$--5 transitions (labeled at the end of each row, where the type of tracer is also indicated in some cases) observed toward eight positions of Sgr C. On the top of each column, we labeled the suspected mechanism heating the gas. The eight positions (indicated on the map of Figure \ref{fig:SgrC_positions}) are labeled on the left-top corner of each panel of the first row. The red and vertical dashed red lines indicate our best fits to the spectral lines and their LSR velocities, respectively, obtained with \textsc{MADCUBA}. The vertical dashed blue lines, indicated in some spectra, are velocity components shown by $^{13}$CO but not detected in the spectra of the other molecules. The spectra of some molecular transitions are divided or multiplied by an indicated factor for a better visualization in positions 1(U) and 2(U). The horizontal dashed line indicates the $3\sigma$ level in each spectrum.}
    \label{fig:mol_group2}
\end{figure*}

For the calculation, we first extrapolated the continuum flux for the region with the area of the large black circle in Figure \ref{shell_gas} from those within the telescope beam for positions 1(U)-3(U) by multiplying the sum of the continuum flux for positions 1(U)-3(U) by 4.93 (the ratio of the large circle area to three times the area of the telescope beam). We also calculated the corrected value of $N_{\rm Lyc}$ by using the equations for the helium absorption cross-section parameter, H-photon absorption optical depth, and fraction of Lyman continuum photons absorbed by the gas ($f_{\rm net}$) from \cite{2022ApJ...933...60D} (their equations 4, 6 and 7, respectively). The corrected value and the uncorrected value are related as $N_{Lyc}=N^{'}_{Lyc}/f_{\rm net}$. In this way, we calculate the $N_{Lyc}$ value of (5.27$\pm$0.9)$\times$10$^{49}$ s$^{-1}$, which corresponds to that produced by an O5 zero-age main-sequence (ZAMS) star considering the work of \cite{1973AJ.....78..929P}. Our value of $N_{Lyc}$ is consistent with that found by \cite{1995ApJS...98..259L} for the Sgr C \ion{H}{ii} region. On the other hand, our value of $N_{Lyc}$ is a factor of 6 lower than that found by \cite{2022ApJ...933...60D}, which may be because they considered a source size 2.4 times larger than in our study.

In addition, we derived the corrected $N_{\rm Lyc}$ value of (7.60$\pm$2.37)$\times$10$^{47}$ s$^{-1}$ for the \ion{H}{ii} region toward position 4(U), implying that a ZAMS star of spectral type O9.5 is ionizing the gas in the \ion{H}{ii} region \citep{1973AJ.....78..929P}.

\begin{table}
	\centering
	\caption{Parameters derived from the H42$\alpha$ RRL.}
	\label{tab:RRL_parameters}
	\begin{tabular}{lccccc} 
		\hline
		Pos. & $V_{\rm LSR}$\tablefootmark{a} & FWHM\tablefootmark{a}  & $I$\tablefootmark{b} &   $S_{\rm c}$\tablefootmark{b} & $n_{\rm  e}$\tablefootmark{b} \\
		     & (km s$^{-1}$) & (km s$^{-1}$) & (mK) & (mJy) & (cm$^{-3}$) \\
		\hline
	   1(U)	 & -66         & 15       & 36$\pm$8 & 60$\pm$13  & 158$\pm$18 \\	 
		 2(U)  & -64$\pm$2   & 33$\pm$4 & 35$\pm$8 & 129$\pm$33 & 231$\pm$30 \\
		 3(U)  & -64$\pm$2   & 38$\pm$4 & 64$\pm$16& 272$\pm$74 & 335$\pm$45 \\
          4(U) & -69$\pm$1& 19$\pm$3 & 26$\pm$7 & 55$\pm$17  & 151$\pm$24 \\
		 5(X)  & ... & ...              & $<$25    & $<$77  & $<$178 \\
		 6(X)  & ... & ...              & $<$50    & $<$153 & $<$251 \\
		 7(S)  & ... & ...              & $<$23    & $<$71  & $<$170 \\
		 8(S)  & ... & ...              & $<$43    & $<$132 & $<$233 \\
		\hline
	\end{tabular}
      \tablefoot{
\tablefoottext{a}{Parameter fixed in the Gaussian fitting when the parameter is given without uncertainty.}
\tablefoottext{b}{Upper limits in this column are $3\sigma$. $S_{\rm c}$ and $n_{\rm  e}$ are derived assuming a $T_{\rm e}$} of 6300 K from \cite{1985MNRAS.215P..69G}.}
\end{table}

\subsection{Physical parameters for targeted molecules}\label{Phys_parameters}

In the following, we have derived the excitation temperature ($T_{\rm ex}$), $V_{\rm LSR}$, FWHM, peak line intensity ($I$), and total column density ($N_{\rm mol}$) values for seven molecules ($^{13}$CO, C$^{18}$O, H$^{13}$CO$^+$, HNCO, SiO, HOC$^+$, and HCO) using the AUTOFIT tool of SLIM in \textsc{MADCUBA} assuming local thermodynamic equilibrium (LTE) conditions and extended emission across the telescope beam.
The results of our analysis for the eight positions are given in Tables \ref{table_13co}-\ref{table_hnco}. The spectra and best fits to the data are shown in Figures \ref{fig:mol_group1} and \ref{fig:mol_group2}.
The number of velocity components in our modeling is based on those shown by C$^{18}$O $J=1$--0 and/or C$^{18}$O $J=2$--1 for positions 1(U)-7(S), whereas to identify the velocity components in position 8(S) we used SiO $J=6$-5, H$^{13}$CO $J=1$-0 and $^{13}$CO $J=2$-1 because C$^{18}$O $J=1$-0 was not observed and C$^{18}$O $J=2$-1 was not detected toward position 8(S).
\textsc{MADCUBA} calculates the modeled spectrum at a given frequency considering the convolution between the solid angle of the source and the main beam of the telescope. In the case of extended emission, the modeled spectrum of the source corresponds to that within the beam \citep{2019A&A...631A.159M}. We derived $T_{\rm ex}$ when two transitions of a molecule are detected above $3\sigma$ (indicated with a horizontal dashed line in the spectra of Figures \ref{fig:mol_group1} and \ref{fig:mol_group2}), whereas when only one transition was observed or detected, the mean $T_{\rm ex}$ determined from our measurements ($T_{\rm ex}$ of 9.5 K for $^{13}$CO, 8.9 K for C$^{18}$O, and 53 K for CH$_3$CCH) is assumed to derive molecular column densities. 
The $T_{\rm ex}$ values of 6 K for HOC$^+$ and 5 K for HCO found in Sgr B2 \citep{2020ApJ...895...57A} are assumed to derive the molecular column densities.
For H$^{13}$CO$^+$, HNCO, and SiO, the $T_{\rm ex}$ is calculated only for position 1(U), which is used to estimate the column densities for the other positions.
The mean $T_{\rm ex}$ is also used to derive the column density of $^{13}$CO in position 1(U) because the emission is absorbed by the Galactic arms and we were unable to derive a $T_{\rm ex}$.
Table \ref{detections} lists the emission detections of our target molecules for different regions and gas components.

\subsubsection{$^{13}$CO and C$^{18}$O molecules}\label{C18O_mol}

We have succeeded in modeling the multiple-component emission of molecules with \textsc{MADCUBA} (see Figures \ref{fig:mol_group1} and \ref{fig:mol_group2}), except for the $^{13}$CO $J=1$--0 and $J=2$--1 transitions in position 5(X).
Our best fit to the data obtained with \textsc{MADCUBA} for position 5(X) underestimates and overestimates the line intensity of the $^{13}$CO $J=1$--0 and $J=2$--1 transitions (at peak velocities $>-60$ km s$^{-1}$), respectively, which may be caused by an incorrect separation of emission from each velocity component in the modeling, an inadequate estimated $T_{\rm ex}$ and/or the effects of line opacity. In fact, using \textsc{MADCUBA}, we found the highest opacities of $\sim 1-3$ for the two velocity components with the highest intensity of both $^{13}$CO transitions in position 5(X) and C$^{18}$O $J=2$--1 in position 6(X). For the other positions, the opacities are $\lesssim$0.4.

$^{13}$CO shows the highest number (5) of velocity components in position 8(S).
$^{13}$CO is the only species in our study that shows a gas component of $-74$ km s$^{-1}$ at position 8(S), toward Shell 2 (see Table \ref{table_13co}). 
$^{13}$CO shows peak velocities in the ranges of $\sim$[-65,-55] km s$^{-1}$ and $\sim$[-110,-100] km s$^{-1}$ toward different target positions. These velocity components are likely associated with the $\sim$-60 km s$^{-1}$ and $\sim$-100 km s$^{-1}$ gas components identified by \cite{2010ApJS..191..275L} in their study of \ion{H}{i} absorption toward Sgr C.
In position 1(U), the emission of $^{13}$CO $J=1$--0 is integrated over a velocity range to derive the column density because the $J=1$--0 and $J=2$--1 lines of $^{13}$CO are absorbed by the Galactic arm of $-55$ km s$^{-1}$. In addition, narrow lines of $\sim$3-4 km s$^{-1}$ are present in the $J=1$--0 and $J=2$--1 spectra of $^{13}$CO and C$^{18}$O at velocities ranging from $-5$ to 30 km s$^{-1}$ in several of the observed regions (see the second and third rows of Figure \ref{fig:mol_group1}). The broad emission between $\sim -150$ and $-100$ km s$^{-1}$ from the expanding molecular ring (EMR) is detected in our spectra. The C$^{18}$O $J=2$--1 emission in Figure \ref{fig:mol_group1} shows that the gas component at $-112$ km s$^{-1}$ in position 7(S) originates in Sgr C, because the EMR emission is not detected in any of the other observed regions. The emission or absorption from the Galactic arms and the EMR emission found in our $^{13}$CO and C$^{18}$O spectra have been widely found in observations toward the GC \citep{1972ApJ...175L.127S,2005ApJ...632..882O,2022PASJ...74L..23S}.

We also derive the column densities of H$_2$ ($N_{\rm H_2}$) in Table \ref{table_13co} from those of $^{13}$CO and C$^{18}$O. For this, we consider the isotopic ratios of $^{12}$C/$^{13}$C=20 and $^{16}$O/$^{18}$O=250 \citep{1994ARA&A..32..191W} and the relative abundance of CO to H$_2$ of 10$^{-4}$ \citep{1982ApJ...262..590F}. The $N_{\rm H_2}$ values derived from $^{13}$CO agree with those calculated from C$^{18}$O for the same position and velocity component, within a factor of 1.8, except for position 1(U), which is due to absorption in the $^{13}$CO lines by the Galactic arm. We found $N_{\rm H_2}$ values of $\sim$(0.1-7)$\times$10$^{22}$ cm$^{-3}$ from $^{13}$CO, which are consistent with those of $\sim$(0.2-4)$\times$10$^{22}$ cm$^{-3}$ found by \cite{2001A&A...365..174R} for Sgr C.
These results suggest that the column densities of $^{13}$CO are slightly affected by opacity effects at positions 2(U)-8(S), which agrees with the low opacities of the $^{13}$CO line of most of the positions studied in Sgr C. 
The values of $N_{\rm H_2}$ derived from $^{13}$CO and C$^{18}$O for positions 1(U)–3(U) are corrected by a factor that accounts for the apparent effects of UV radiation on these molecules, as described in the following paragraph.

\begin{figure}
\includegraphics[width=10cm]{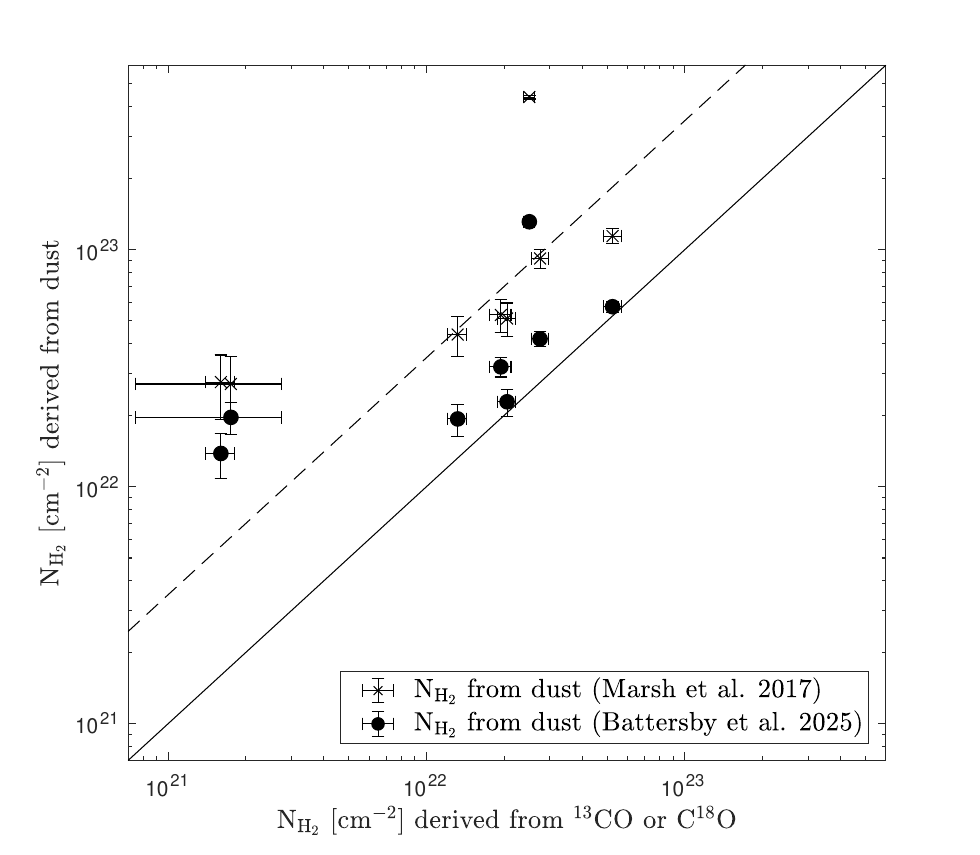}
\caption{Comparison of the $N_{\rm H_2}$ values derived in this study with those obtained from $N_{\rm H_2}$ maps of \cite{2017MNRAS.471.2730M} and \cite{2025ApJ...984..156B}. The black line indicates equality, and the dashed black line indicates a factor of 2 above equality.}\label{H2vsH2fromdust}
\end{figure}

Furthermore, we assess whether the $N_{\rm H_2}$ values derived from the CO isotopologues are consistent with those derived from Herschel continuum data by \cite{2017MNRAS.471.2730M} and \cite{2025ApJ...984..156B}. For this comparison, we use the $N_{\rm H_2}$ values calculated from $^{13}$CO for position 3(U), position 8(S) and the -39 km s$^{-1}$ component of position 4(U), whereas for the remaining gas components of position 4(U) and the other positions, we use the $N_{\rm H_2}$ values calculated from C$^{18}$O.
The maps of \cite{2017MNRAS.471.2730M} provide enhanced spatial resolution (12\arcsec) and account for multiple dust-temperature components along the line of sight, making them particularly suitable for characterizing compact structures. In contrast, the maps of \cite{2025ApJ...984..156B} employ systematic foreground/background subtraction and are optimized for studying the large-scale distribution and mass of dense molecular gas across the CMZ.
The comparison is shown in Figure~\ref{H2vsH2fromdust}. We see in this figure that our $N_{\rm H_2}$ values are factors 1.1-1.7 and 2.2-3.3 lower than those calculated by \cite{2025ApJ...984..156B} and \cite{2017MNRAS.471.2730M}, respectively, for positions 4(U)-8(S), whereas our $N_{\rm H_2}$ values are factors 5.2-11.2 and 15.5-17.6 lower than those of \cite{2025ApJ...984..156B} and \cite{2017MNRAS.471.2730M}, respectively, for positions 1(U)-3(U). 
The reason for the large discrepancy in positions 1(U)-3(U) may be that these regions are located in the Sgr C \ion{H}{ii} region, affected by UV radiation that may photodissociate the CO isotopologues. 
However, other mechanisms—such as optical depth effects and fractionation—could be responsible for these discrepancies.
For this reason, the $N_{\rm H_2}$ values for positions 1(U), 2(U), and 3(U) are multiplied by 5.2, 11.2 and 8.6, respectively.
Our $N_{\rm H_2}$ values for positions 4(U)-8(S) shown in Figure~\ref{H2vsH2fromdust} correspond to the sum of the values of the multiple velocity components. Based on the small difference between the values of $N_{\rm H_2}$ for positions 4(U)-8(S) and those derived from the continuum data, we will use our values from now on. Another justification for this is that for positions 4(U)-8(S) it is not possible to infer the $N_{\rm H_2}$ value for each velocity component separately from the $N_{\rm H_2}$ maps.
We use the values of $N_{\rm H_2}$ to derive the fractional abundances of our target molecules given in Table \ref{abundances}, some of which will be used below in our discussion.

\subsubsection{HOC$^+$ and HCO molecules}\label{HOCp_mol}

In addition to the spectra of HOC$^+$ $J=1$--0 and HCO 1$_{01}$-0$_{00}$ $F=2-1$ shown in Figure \ref{fig:mol_group1}, we also present the spectra that cover the velocities of the four hyperfine transitions $F=2-1$, $1-0$, $1-1$, and $0-1$ of HCO in Figure \ref{hcofour}.

We detected emission from the HOC$^+$ $J=1$--0 transition only at position 5(X) (see Figure \ref{fig:mol_group1}). The detection of the HOC$^+$ $J=1$--0 emission is confirmed in Figure \ref{hocpftswilma}, where we show the combined data from the FTS and WILMA backends. The emission of the $F=2-1$, $1-0$, and $1-1$ transitions of HCO is detected only at position 1(U) (see Figure \ref{hcofour}).

The column densities of HOC$^+$ and HCO will be used in Section \ref{HOCpandHCO} to discuss whether both molecules are tracing regions exposed to high energy emission.

\subsubsection{CH$_3$CCH molecule}\label{CH3CCH_mol}

We have derived the kinetic temperature ($T_{\rm k}$) by fitting the $K$ transitions for a given level $J$ of CH$_3$CCH. The values of $T_{\rm k}$ are listed in Table \ref{table_ch3cch}. We were able to calculate the gas temperature for some velocity components (see Table \ref{table_ch3cch}) by fitting the lines of CH$_3$CCH with \textsc{MADCUBA}.
The emission from the $K=0$, 1, 2, and 3 components of CH$_3$CCH is clearly detected at position 1(U), whereas the emission from the $K=0$, 1 and 2 components is detected above $3\sigma$ in two gas components at position 5(X) and in one gas component in position 6(X) (see Table \ref{table_ch3cch}), allowing $T_{\rm k}$ to be constrained. At the -70 km s$^{-1}$ component of position 4(U), the -75 km s$^{-1}$ component at position 6(X), and the -113 km s$^{-1}$ component at position 7(S), only the emission of the $K=0$ and 1 components is detected above $3\sigma$; therefore, we fixed the temperature (to the mean value of 51 K of our measurements) to derive column densities. 
In cases involving multiple velocity components, the emission is fitted simultaneously.

The kinetic temperatures found in our sample are within $\sim 40-70$ K.
The kinetic temperatures that we found for Sgr C are consistent with those of $50-120$ K found for CMZ molecular clouds \citep{2017ApJ...850...77K,Ginsburg16}.

\subsubsection{Gas physical properties under non-LTE conditions}\label{gasproperties}

To validate our MADCUBA results, derived under the assumption of LTE, and to characterize the physical properties of the gas, we performed a non-LTE analysis of the integrated lines of $^{13}$CO and C$^{18}$O $J=1$--0 and $J=2$--1, as well as SiO $J=2$--1 and $J=6$--5, using the RADEX code \citep{2007A&A...468..627V}. In our modeling, we explored combinations of the $H_{\rm 2}$ density ($n_{\rm H_2}$), the $T_{\rm k}$, and the column densities of $^{13}$CO ($N_{\rm 13CO}$), C$^{18}$O ($N_{\rm C18O}$), and SiO ($N_{\rm SiO}$), whereas the line widths (FWHM) listed in Tables \ref{table_13co} and \ref{table_hnco} were kept fixed. 
RADEX calculates the line fluxes by assuming a Gaussian line profile. We ran our modeling for the two highest-velocity components of positions 4(U), and for the three velocity components of positions 5(X) and 7(S), for which emission from both the $J=1$--0 and $J=2$--1 transitions of $^{13}$CO and C$^{18}$O is detected, as well as SiO $J=2$-1, providing the constraints required to determine the model parameters. 
For the SiO $J=6$--5 transition, we use the $3\sigma$ upper limits in the modeling because this transition is detected only at position 1(U).
We have assumed a beam filling factor of unity considering that the emission of the three molecules is similar and extended compared to the beam, based on existing maps of $^{13}$CO and C$^{18}$O $J=2$--1 (Riquelme-V\'asquez et al in prep.) and of SiO $J=2$--1 \citep{2012MNRAS.419.2961J} toward Sgr C.
The model grid parameters are given in Table \ref{grid}.

We calculated the values of $\chi^2$ to evaluate the goodness of fit for each point on the grid of five parameters ($n_{\rm H_2}$, $T_{\rm k}$, $N_{\rm 13CO}$, $N_{\rm C18O}$ and $N_{\rm SiO}$):

\begin{equation}
    \chi^2=\sum_{i=1}^n \frac{[I_i^{mod}-I_i^{obs}]^2}{\sigma_i^2},
\end{equation}

where $I_i^{mod}$ and $I_i^{obs}$ are the modeled and observed integrated line intensities, $\sigma_i$ are the errors in the observed integrated line intensities. $n$ is equal to 6 in our study, because we model the $J=1$--0 and $J=2$--1 transitions of $^{13}$CO and C$^{18}$O as well as the $J=2$--1 and $J=6$--5 transitions of SiO. The observed integrated line intensities or their upper limits are obtained with \textsc{MADCUBA}. We have assumed a 20\% uncertainty for the SiO $J=6$--5 fluxes. Excluding this transition of SiO from the modeling prevents us from constraining the gas density and/or temperature. 
Identifying the lowest $\chi^2$ values allows us to find the set of parameters that best fit our observations. Then, assuming a multivariate Gaussian probability distribution, we can determine a probability for each point in the grid of five parameters using the following equation:

\begin{equation}
    P(I^{obs})=\frac{1}{\left[\prod_i(2\pi\sigma_i)\right]^{0.5}} \exp\left[ -\frac{1}{2}\chi^2\right],
\end{equation}

\begin{figure*}
\includegraphics[width=18cm]{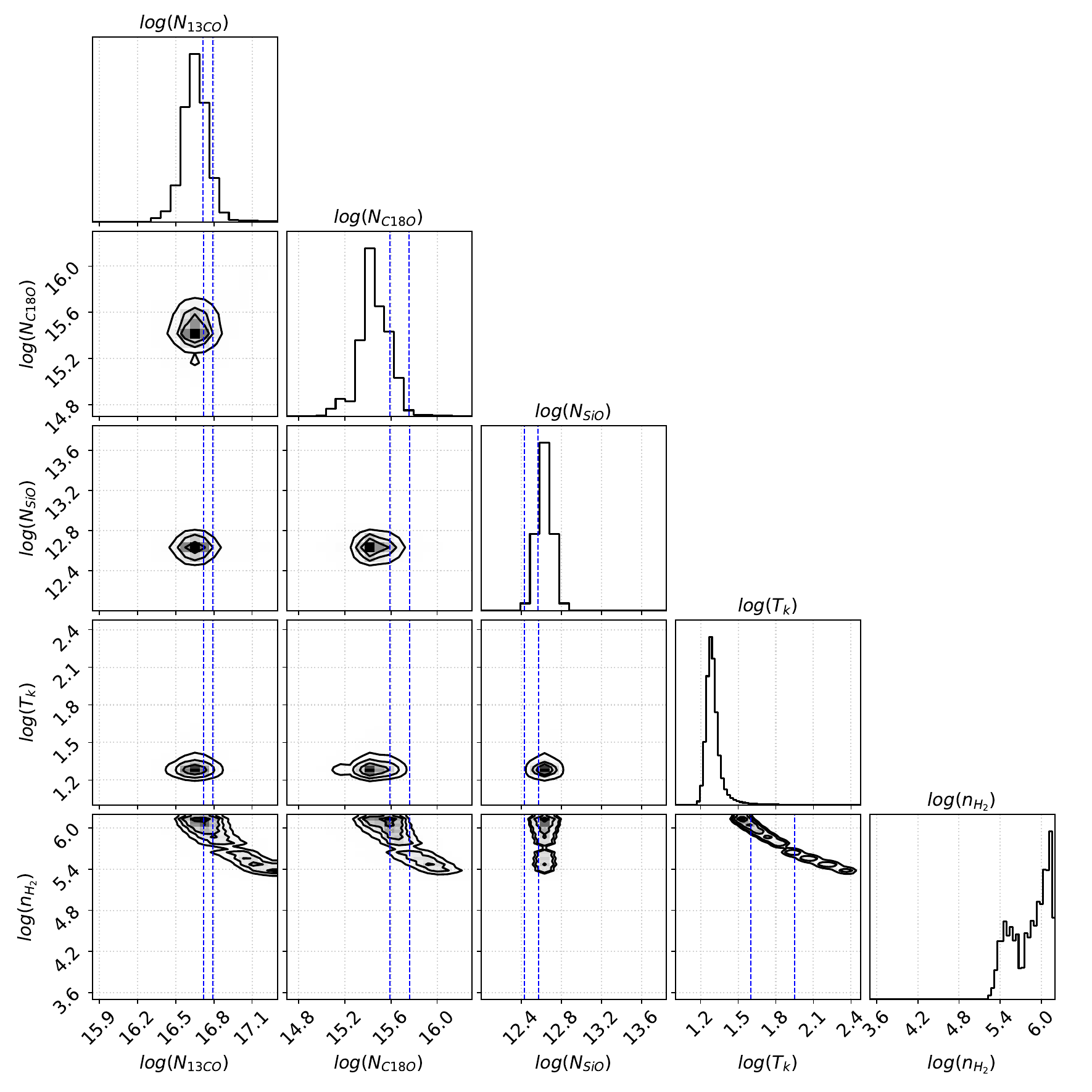}
\caption{1D and 2D likelihood distributions of five parameters predicted by RADEX for the -79 km s$^{-1}$ component in position 4(U). The blue dashed vertical lines in the plot of $\log(T_{\rm k})$ versus $\log(n_{\rm H_2})$ indicate the range of $T_{\rm k}$ values calculated using CH$_3$CCH (see Table \ref{table_ch3cch}). 
The vertical dash lines in the other panels show the molecular column densities derived in LTE for $^{13}$CO (first column), C$^{18}$O (second column) and SiO (third column) (see Tables \ref{table_13co} and \ref{table_hnco}).}\label{cornerplot_pos4_comp3}
\end{figure*}

The results of the 1D and 2D likelihood distributions are presented in Figure \ref{cornerplot_pos4_comp3} for the $-79$ km s$^{-1}$ gas component of position 4(U). We see a continuous ridge in the panel of log($T_{\rm k}$) versus log($n_{\rm H_2}$) in Figure \ref{cornerplot_pos4_comp3}, showing that $T_{\rm k}$ increases as $n_{\rm H_2}$ decreases, which is due to the excitation dependent on both parameters. The 1D panel of log($n_{\rm H_2}$) in this figure indicates the presence of a low-density solution and a high-density solution; however, the range of the $T_{\rm k}$ values calculated using CH$_3$CCH favors the high-density solution.
The 1D and 2D likelihood distributions for the -67 km s$^{-1}$ gas component of position 4(U) and the three gas components of positions 5(X) and 7(S) are shown in Figures \ref{cornerplot_pos4_comp2}-\ref{cornerplot_pos7_comp3}.
 
In most cases, the 1D distributions allow us to constrain the values of $N_{\rm C18O}$, $N_{\rm 13CO}$, $N_{\rm SiO}$ and $n_{\rm H_2}$. However, the maximum peaks of $T_{\rm k}$ in the 1D distributions do not coincide with the temperature range calculated with CH$_3$CCH for positions 1(U), 5(X) and 6(X), indicated by vertical blue dashed lines in the 2D distribution of log($T_{\rm k}$) versus log($n_{\rm H_2}$). This range of $T_{\rm k}$ allows us to identify the values of $N_{\rm C18O}$, $N_{\rm 13CO}$, $N_{\rm SiO}$ and $n_{\rm H_2}$ associated with those temperatures. 
To compare the molecular column densities of LTE with those of non-LTE, we indicate our molecular column densities of LTE with vertical dashed lines in Figures \ref{cornerplot_pos4_comp3} and \ref{cornerplot_pos4_comp2}-\ref{cornerplot_pos7_comp3}.
This shows good agreement between the LTE and non-LTE values in the majority of cases.
The temperature range in the 2D distribution of $T_{\rm k}$ versus $n_{\rm H_2}$ does not allow us to restrict a range of $n_{\rm H_2}$ for the $-67$ km s$^{-1}$ component at position 4(U), the $-60$ km s$^{-1}$ gas component at position 5(X) and the -112 km s$^{-1}$ component at position 7(S).
The parameters derived from the 1D distributions for $N_{\rm C18O}$, $N_{\rm 13CO}$, $N_{\rm SiO}$ and $n_{\rm H_2}$ are given in Table \ref{NonLTEparameters}. In some cases, it was only possible to derive limits for $n_{\rm H_2}$. We also include the $T_{\rm k}$ values obtained with RADEX in Table \ref{NonLTEparameters}, where it is also indicated whether the $T_{\rm k}$ values derived in LTE are consistent with those in non-LTE. Our 1D and 2D distributions reveal the presence of two gas components, one high-density component and one low-density component, in one of the velocity components of positions 4(U), 5(X) and 7(S) (see Table \ref{NonLTEparameters}). 
Therefore, our non-LTE modeling accounts for the presence of multiple gas components contributing to the observed line emission. 
The coincidence between $T_{\rm k}$ in LTE and non-LTE favors the presence of a gas with a density of $\log(n_{\rm H_2})\sim$6.1 cm$^{-3}$ in the regions studied of Sgr C.

\begin{figure}
\includegraphics[trim={1.1cm 0 2.3cm 0},clip,width=9cm]{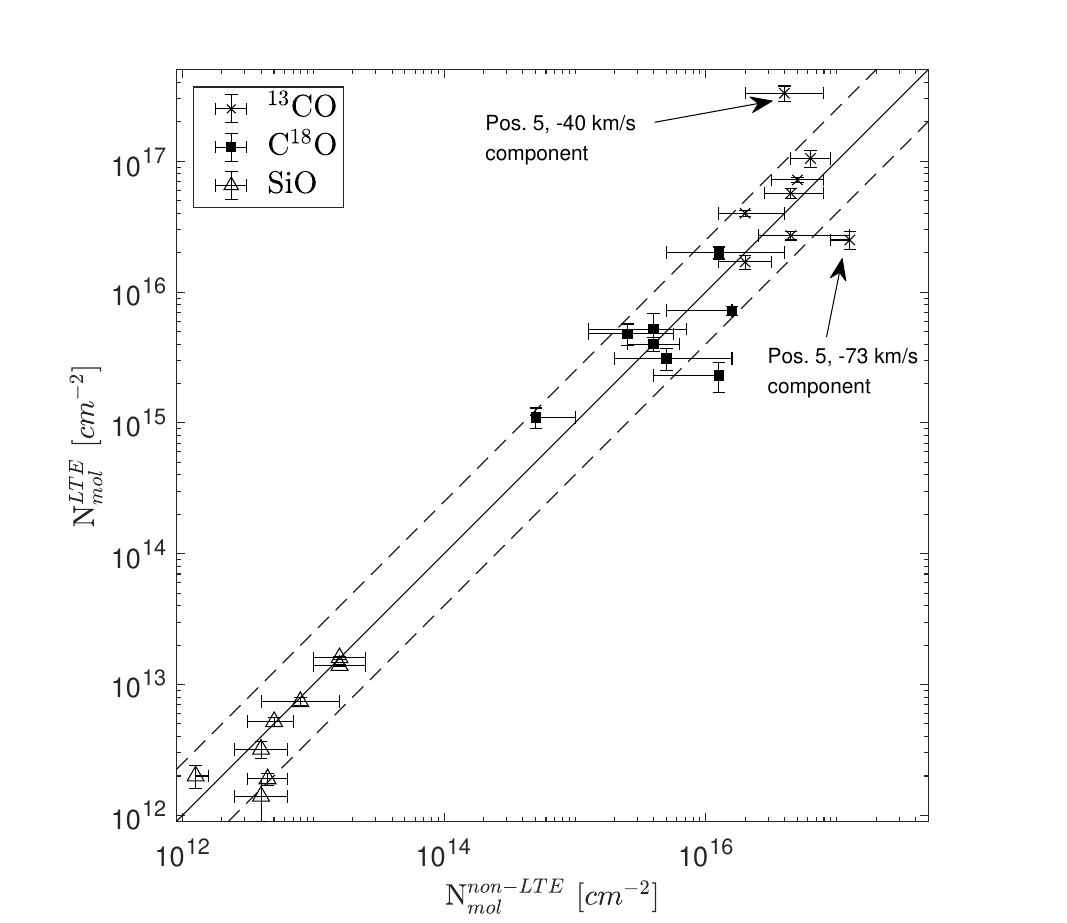}
\caption{The LTE column densities versus non-LTE column densities for $^{13}$CO, C$^{18}$O and SiO. The black line indicates equality, whereas the dashed-black lines correspond to $N_{mol}^{LTE}=\frac{N_{mol}^{non-LTE}}{2}$ and $N_{mol}^{LTE}=2\,N_{mol}^{non-LTE}$. 
The values for two velocity components of position 5(X) are indicated with arrows. There are values that do not have a positive or negative error because it was not possible to calculate it under non-LTE conditions.}\label{N13COLTEnoLTE}
\end{figure}

Figure \ref{N13COLTEnoLTE} shows that the LTE column densities of $^{13}$CO, C$^{18}$O, and SiO are consistent, within a factor of $\sim$2 and the error bars, with those calculated using the non-LTE approach. The only exception is $^{13}$CO for the -40 and -73 km s$^{-1}$ components in position 5(X). We were unable to correctly model the line intensity of $^{13}$CO $J=1$--0 and $J=2$--1 under LTE conditions toward this position (see Section \ref{C18O_mol}).

\begin{landscape}
\begin{table}
\small
\centering
\caption{Parameters derived from transitions of $^{13}$CO and C$^{18}$O observed toward eight regions of Sgr C.}
\label{table_13co}
\begin{tabular}{c@{\vline}ccccccc@{\vline}ccccccc}
\hline
Pos.  & \multicolumn{7}{c}{$^{13}$CO} & \multicolumn{7}{c}{C$^{18}$O}  \\
     & $T_{\rm ex}$\tablefootmark{a} & $V_{\rm LSR}$\tablefootmark{a} & FWHM\tablefootmark{a} & $I$ ($J=1$--0) & $I$\tablefootmark{a} ($J=2$--1) & $N_{\rm mol}$ & $N_{\rm H_2}$\tablefootmark{b} & $T_{\rm ex}$\tablefootmark{a} & $V_{\rm LSR}$\tablefootmark{a} & FWHM\tablefootmark{a} & $I$\tablefootmark{c} ($J=1$--0)& $I$\tablefootmark{c} ($J=2$--1) & $N_{\rm mol}$\tablefootmark{d} & $N_{\rm H_2}$\tablefootmark{e}  \\
     & (K) & (km s$^{-1}$) & (km s$^{-1}$) & (K) & (K) & ($\times$10$^{16}$ cm$^{-2}$) & ($\times$10$^{21}$ cm$^{-2}$) & (K) & (km s$^{-1}$) & (km s$^{-1}$) & (K) & (K) & ($\times$10$^{15}$ cm$^{-2}$)& ($\times$10$^{21}$ cm$^{-2}$) \\
\hline
1(U)  & 9.5 & [-70,-30]\tablefootmark{f} & ... & ... & ... & 4.9$\pm$0.2 & 51.8$\pm$2.1 & 9.0$\pm$1.1 & -52.2$\pm$0.2 & 9.8$\pm$0.4 & 0.85$\pm$0.05 & 1.47$\pm$0.07 & 10.0$\pm$0.5 & 130.0$\pm$6.5 \\
\hline
2(U)  & 11.5$\pm$3.3 & -54.7$\pm$1.3 & 24.9$\pm$3.0 & 0.53$\pm$0.18 & 0.52$\pm$0.40 & 0.8$\pm$0.1 & 17.9$\pm$2.2 & 8.9 & -52.4$\pm$1.6 & 8.9$\pm$3.7 & 0.07$\pm$0.05 & $<$0.30 &0.7$\pm$0.4 & 19.6$\pm$11.2\\
\hline
3(U)  & 9.5 & -54.8$\pm$1.5 & 25 & ... & 0.48$\pm$0.27 & 0.8$\pm$0.1 &13.8$\pm$1.7 & 8.9 & ... & ... & ... & $<$0.36 & $<$3.8 & $<$82.0 \\
\hline
4(U) & 14 & -38.8$\pm$1.0 & 15 & 0.36$\pm$0.28 & 0.80$\pm$0.24 & 0.7$\pm$0.1 &1.3$\pm$0.2 & 8.9 & ... & ... & $<$0.10 & $<$0.33 &$<$3.0 & $<$1.3 \\
     & 11.9$\pm$1.5 & -66.5$\pm$0.5 & 18.4$\pm$1.2 & 1.05$\pm$0.35 & 1.54$\pm$0.64 & 4.0$\pm$0.2 &8.0$\pm$0.4    & 9.5$\pm$2.0 & -66.6 & 15.0 & 0.23$\pm$0.03 & 0.37$\pm$0.07 & 4.1$\pm$0.6 &10.2$\pm$1.5 \\
  & 7.6$\pm$0.3 & -78.7$\pm$0.4 & 25.1$\pm$0.9 & 2.16$\pm$0.39 & 2.04$\pm$0.53 & 5.7$\pm$0.5 &  11.4$\pm$1.0& 8.9 & -82.1  & 15.0 & 0.28$\pm$0.06 & $<$0.33 & 3.2$\pm$0.4 &7.9$\pm$1.0\\
\hline
5(X) & 10.9$\pm$3.6 & -39.5$\pm$1.8 & 23.8$\pm$4.1 & 1.00$\pm$0.18 & 1.80$\pm$0.36 & 2.5$\pm$0.4 & 5.0$\pm$0.7  & 9 & -34 & 14.8$\pm$4.5 & 0.07$\pm$0.04 & $<$0.45 & 2.1$\pm$0.5 & 5.3$\pm$1.3\\
  & 7.0 & -60 & 13 & 4.54$\pm$0.17 & 4.19$\pm$0.07 & 10.5$\pm$1.6 & 20.9$\pm$3.2 & 8.9 & -56 & 13.8$\pm$4.1 & 0.20$\pm$0.10 & 0.46$\pm$0.15 &4.1$\pm$0.9 & 10.2$\pm$2.2\\
  & 8.1$\pm$0.2 & -73 & 12 & 3.10$\pm$0.36 & 2.61$\pm$0.38 & 33.1$\pm$4.5 & 66.2$\pm$8.9 & 8.9$\pm$0.8 & -71.3$\pm$0.5 & 15.1$\pm$1.1 & 0.89$\pm$0.10 & 1.08$\pm$0.17 & 14.8$\pm$1.3 & 37.0$\pm$3.3 \\ 
\hline 
6(X) & 9.5 & -32.7$\pm$0.2 & 12.0$\pm$0.8 & ... & 3.56$\pm$0.16 & 5.9$\pm$0.5 & 11.8$\pm$1.0 & 8.9 & -33.1$\pm$0.7 & 13.0$\pm$1.8 & ... & 0.37$\pm$0.06 &4.1$\pm$0.5 & 10.2$\pm$1.1 \\
  & 9.5 & -51 & 11 & ... & 1.86$\pm$0.22 & 2.1$\pm$0.2 & 4.3$\pm$0.4& 8.9 & -53.9$\pm$1.4 & 12.2$\pm$3.7 & ... & 0.27$\pm$0.04 & 3.0$\pm$0.4 &7.6$\pm$1.1\\
  & 9.5 & -69.2$\pm$0.4 & 15$\pm$0.8 & ... & 3.00$\pm$0.17 & 5.8$\pm$0.3 & 11.6$\pm$0.6& 8.9 & -70.6$\pm$1.0 & 12.7$\pm$2.4 & ... & 0.37$\pm$0.07 & 3.9$\pm$0.5 & 9.7$\pm$1.3\\
\hline
7(S)  & 8.8$\pm$0.9 & -43.0$\pm$0.5 & 15 & 0.92$\pm$0.13 & 1.17$\pm$0.24 & 1.7$\pm$0.2 & 3.3$\pm$0.4& 8.9 & -40.8$\pm$0.7 & 10.0 & 0.06$\pm$0.03 & $<$0.16 &  0.9$\pm$0.3 &  2.3$\pm$0.7 \\
  & 7.7$\pm$0.3 & -64.2$\pm$0.3 & 16.6$\pm$0.6 & 1.31$\pm$0.18 & 1.37$\pm$0.25 & 2.7$\pm$0.2 & 5.4$\pm$0.6 & 8.9 & -61.3$\pm$1.2 & 21.4$\pm$2.8 & 0.11$\pm$0.05 & $<$0.16 & 1.8$\pm$0.4 &4.5$\pm$0.1  \\
  & 7.5$\pm$0.2 & -112.4$\pm$0.3 & 30.9$\pm$0.6 & 1.80$\pm$0.13 & 1.76$\pm$0.17 & 7.2$\pm$0.3 & 14.5$\pm$0.6& 8.0$\pm$0.5 & -112.4$\pm$0.7 & 23.8$\pm$1.6 & 0.23$\pm$0.06 & 0.28$\pm$0.08 & 5.5$\pm$0.5 & 13.7$\pm$1.2\\
\hline  
8(S) & 9.5 & -20 & 15 & ... & 0.50 &1.3$\pm$0.2& 2.6$\pm$0.4& 8.9 & ... & ... & ... & $<$0.26 & $<$2.8 &$<$7.1  \\
     & 9.5 & -31 & 16.1$\pm$1.6 & ... & 1.50 & 1.7$\pm$0.2& 3.5$\pm$0.4& 8.9 & ... & ... & ... & $<$0.26  & $<$3.2 &$<$7.9 \\
     & 9.5 & -45 & 11 & ... & 0.70 & 0.8$\pm$0.2& 1.6$\pm$0.4& 8.9 & ... & ... & ... & $<$0.26  & $<$2.2 &$<$5.5 \\
     & 9.5 & -74 & 24.6$\pm$4.8 & ... & 0.30$\pm$0.19 & 0.8$\pm$0.3& 1.6$\pm$0.6& 8.9 & ... & ... & ... & $<$0.26  & $<$4.8 &$<$12.0  \\
     & 9.5 & -104.4$\pm$2.8 & 36.9$\pm$5.0 & ... & 0.77$\pm$0.18 & 2.0$\pm$0.3& 4.1$\pm$0.6& 8.9 & ... & ... & ... & $<$0.26 & $<$7.1 &$<$17.7 \\
\hline
\end{tabular}
\tablefoot{
\tablefoottext{a}{The $T_{\rm ex}$, $V_{\rm LSR}$, FWHM or $I$ value without uncertainty was fixed in the LTE modeling. The fixed $T_{\rm ex}$ of 9.5 K for $^{13}$CO or 8.9 K for C$^{18}$O is the mean value obtained from our measurements.}
\tablefoottext{b}{The $N_{\rm H_2}$ values in this column are derived from those of $^{13}$CO. The $N_{\rm H_2}$ values for positions 1(U), 2(U) and 3(U) are multiplied by 5.2, 11.2 and 8.6, which is necessary to correct the column densities of $^{13}$CO likely affected by UV photodissociation (see Section \ref{C18O_mol}).}
\tablefootmark{c}{Upper limit in this column is $3\sigma$.}
\tablefoottext{d}{Upper limit in this column is $3\sigma$ and was derived using the C$^{18}$O $J=2$--1 spectrum because the C$^{18}$O $J=1$--0 spectrum was not available for positions 3(U) and 8(S).}
\tablefoottext{e}{The $N_{\rm H_2}$ values in this column are derived from those of C$^{18}$O. The $N_{\rm H_2}$ values for positions 1(U), 2(U) and 3(U) are multiplied by 5.2, 11.2 and 8.6, which is necessary to correct the column densities of C$^{18}$O likely affected by UV photodissociation (see Section \ref{C18O_mol}).}
\tablefoottext{f}{The emission is integrated because the line profile shows absorption by a Galactic arm.}}
\end{table}
\end{landscape}

\begin{landscape}
\begin{table}
\centering
\caption{Parameters derived from transitions of CH$_3$CCH and HOC$^+$ observed toward eight regions of Sgr C.}
\label{table_ch3cch}
\begin{tabular}{c@{\vline}cccccc@{\vline}ccccc}
\hline
Pos. & \multicolumn{6}{c}{CH$_3$CCH} & \multicolumn{5}{c}{HOC$^+$} \\
     & $T_{\rm ex}$\tablefootmark{a} & $V_{\rm LSR}$\tablefootmark{a} & FWHM\tablefootmark{a} & $I$\tablefootmark{b} ($K=0$ and 1) & $I$\tablefootmark{c} ($K=2$) & $N_{\rm mol}$\tablefootmark{c} & $T_{\rm ex}$\tablefootmark{a} & $V_{\rm LSR}$ & FWHM\tablefootmark{a} & $I$\tablefootmark{c} ($J=1$--0) & $N_{\rm mol}$\tablefootmark{c}  \\
     & (K) & (km s$^{-1}$) & (km s$^{-1}$) & (mK) & (mK) & ($\times$10$^{14}$ cm$^{-2}$) & (K) & (km s$^{-1}$) & (km s$^{-1}$) & (mK) & ($\times$10$^{11}$ cm$^{-2}$) \\
\hline
1(U) & 41.8$\pm$1.9 & -52.5$\pm$0.1 & 6.0$\pm$0.2 & 305$\pm$30 & 93$\pm$7 & 3.9$\pm$0.2  & 6 & ... & ... & $<$20 & $<$3.0 \\
\hline
2(U) & 51  & ... & ... & $<$24 & $<$24 &$<$0.5 & 6 & ... & ... & $<$17 & $<$2.6 \\
\hline
3(U) & 51  & ... & ... & $<$33 & $<$33 &$<$0.6 & 6 & ... & ... & $<$30 & $<$4.8 \\
\hline
4(U) & 51 & ... & ... & $<$22 & $<$22 & $<$0.5 & 6 & ... & ... & $<$17 &$<$2.6 \\
     & 51 & -70.0$\pm$1.0 & 10 & 46$\pm$21 & $<$22 & 0.9$\pm$0.5& 6 & ... & ... & $<$17 & $<$2.6 \\
     & 51 & ... & ... & $<$22 & $<$22 & $<$0.5 & 6 & ... & ... & $<$17 & $<$2.6 \\
\hline
5(X) & 51 & ... & ... & $<$22 & $<$22 & $<$0.3 &6 & ... & ... & $<$17 &$<$2.6  \\
     & 54.9$\pm$22.8 & -53.8$\pm$1.0 & 10 & 81$\pm$15 & 25$\pm$5 &1.4$\pm$0.6&6 & ... & ... & $<$17 &<2.6  \\
     & 39.7$\pm$6.9 & -70.3$\pm$0.3 &  10 & 125$\pm$21 & 33$\pm$7 &2.5$\pm$0.6 &6 & -67.9$\pm$1.2 & 15 & 23$\pm$3 & 3.4$\pm$0.5 \\
\hline
6(X) &66.4$\pm$22.4 & -32.0$\pm$0.6 & 8.1$\pm$1.4 & 100$\pm$34 & 37$\pm$8 &2.8$\pm$1.0&6 & ... & ... & $<$30 &$<$4.8  \\
     & 51 & ... & ... & $<$35 & $<$35 & $<$0.8 &6 & ... & ... & $<$30 &$<$4.8  \\
     & 51 & -75.0$\pm$1.2 & 10 & 42$\pm$5 & $<$35 & 1.3$\pm$0.2&6 & ... & ... & $<$30 &$<$4.8  \\
\hline
7(S) & 51 & ... & ... & $<$19 & $<$19 &$<$0.4& 6 & ... & ... & $<$17 & $<$2.6  \\
     & 51 & ... & ... & $<$19 & $<$19 &$<$0.4& 6 & ... & ... & $<$17 & $<$2.6  \\
     & 51 & -112.8$\pm$0.8 & 16 & 56$\pm$17 & 21$\pm$5 &3.5$\pm$1.4& 6 & ... & ... & $<$17 & $<$2.6 \\
\hline
8(S) & 51 & ... & ... & $<$30 & $<$30 &$<$0.6 & 6 & ... & ... & $<$30 & $<$4.8  \\
     & 51 & ... & ... & $<$30 & $<$30 &$<$0.6 & 6 & ... & ... & $<$30 & $<$4.8  \\
     & 51 & ... & ... & $<$30 & $<$30 &$<$0.6 & 6 & ... & ... & $<$30 & $<$4.8  \\
     & 51 & ... & ... & $<$30 & $<$30 &$<$0.6 & 6 & ... & ... & $<$30 & $<$4.8  \\ 
     & 51 & ... & ... & $<$30 & $<$30 &$<$0.6 & 6 & ... & ... & $<$30 & $<$4.8  \\
\hline
\end{tabular}
\tablefoot{
\tablefoottext{a}{The $T_{\rm ex}$ ($T_{\rm k}\approx T_{\rm ex}$ in the case of CH$_3$CCH), $V_{\rm LSR}$ or FWHM value without uncertainty was fixed in the modeling. The fixed $T_{\rm ex}$ of 6 K for HOC$^+$ is a mean value taken from \cite{2020ApJ...895...57A}, whereas the fixed $T_{\rm ex}$ of 51 K for CH$_3$CCH is the mean value obtained from our measurements.}
\tablefoottext{b}{Here, we provide the blended line intensity of $K=0$ and $K=1$ components.}
\tablefoottext{c}{Upper limit in this column is $3\sigma$.}}
\end{table}
\end{landscape}

\begin{landscape}
\begin{table}
\centering
\caption{Parameters derived from transitions of HCO and H$^{13}$CO$^+$ observed toward eight selected positions of Sgr C.}
\label{table_hco}
\begin{tabular}{c@{\vline}cccccc@{\vline}cccccc}
\hline
Pos. & \multicolumn{6}{c}{HCO} & \multicolumn{6}{c}{H$^{13}$CO$^+$} \\
     & $T_{\rm ex}$\tablefootmark{a} & $V_{\rm LSR}$ & FWHM & $I$\tablefootmark{b} ($F=2$-1) & $I$\tablefootmark{b} ($F=1$-0) & $N_{\rm mol}$\tablefootmark{b} & $T_{\rm ex}$\tablefootmark{a} & $V_{\rm LSR}$\tablefootmark{a} & FWHM\tablefootmark{a} & $I$\tablefootmark{b}($J=1$--0) & $I$\tablefootmark{b}($J=3$--2) & $N_{\rm mol}$\tablefootmark{b}  \\
     & (K) & (km s$^{-1}$) & (km s$^{-1}$) & (mK) & (mK) & ($\times$10$^{12}$ cm$^{-2}$) & (K) & (km s$^{-1}$) & (km s$^{-1}$) & (mK) & (mK) & ($\times$10$^{12}$ cm$^{-2}$) \\
\hline
1(U)  &5 & -51.1$\pm$0.9 & 15.1$\pm$2.8 & 23$\pm$6 & 16$\pm$4 &8.9$\pm$1.2 & 8.9$\pm$0.2 & -52.0$\pm$0.1 & 7.1$\pm$0.3 & 670$\pm$30 & 780$\pm$40 & 7.2$\pm$0.3 \\
\hline
2(U)  &5 & ... & ... & $<$22 & $<$22 &$<$6.8 & 8.9 & ... & ... & $<$30 & $<$100 & $<$0.3  \\
\hline
3(U)  &5 & ... & ...... & $<$38 & $<$38 &$<$11.2& 8.9 & ... & ... & $<$42 & $<$411 &$<$0.4 \\
\hline
4(U) &5 & ... & ... & $<$24 & $<$24 &$<$6.8 & 8.9 & -44 & 14 & 30$\pm$10 & $<$94 & 0.6$\pm$0.2 \\
     &5 & ... & ... & $<$24 & $<$24 &$<$6.8 & 8.9 & -63.3$\pm$1.1 & 17.2$\pm$3.8 & 110$\pm$20 & $<$94 & 1.9$\pm$0.4 \\
     &5 & ... & ...& $<$24 & $<$24 &$<$6.8 & 8.9 & -77.0$\pm$3.3 & 23.9$\pm$9.2 & 40$\pm$20 & $<$94 & 1.0$\pm$0.4 \\
\hline
5(X) &5 & ... & ...& $<$24 & $<$24 &$<$6.8 & 8.9 & -37 & 16.7$\pm$5.1 & 30$\pm$10 & $<$92 & 0.6$\pm$0.2  \\
     &5 & ... & ...& $<$24 & $<$24 &$<$6.8& 8.9 & -53.4$\pm$0.7 & 10.2$\pm$1.5 & 150$\pm$10 & $<$92 & 2.0$\pm$0.2 \\
     &5 & ... & ...& $<$24 & $<$24 &$<$6.8& 8.9 & -69.8$\pm$0.8 & 15.6$\pm$1.9 & 180$\pm$10 & $<$92 & 3.4$\pm$0.2 \\
\hline
6(X) &5 &  ... & ... & $<$45 & $<$45 &$<$13.5& 8.9  &  -31 & 10 & 190$\pm$70 & $<$450 & 2.0$\pm$0.1 \\
     &5 &  ... & ... & $<$45 & $<$45 &$<$13.5& 8.9 &   -56 & 10 &  70$\pm$50 & $<$450 & 1.0$\pm$0.1 \\
     &5 &  ... & ... & $<$45 & $<$45 &$<$13.5& 8.9  &  -72 & 10 & 190$\pm$60 & $<$450 & 2.2$\pm$0.1 \\
\hline
7(S) &5 & ... & ... & $<$21 & $<$21 &$<$6.5&  8.9 & -50 &  6.1$\pm$2.3 & 30$\pm$10 & $<$90 & 0.3$\pm$0.1 \\
     &5 & ... & ... & $<$21 & $<$21 &$<$6.5&  8.9 & -64 & 13.5$\pm$5.2 & 40$\pm$6 & $<$90 & 0.8$\pm$0.1 \\
     &5 & ... & ... & $<$21 & $<$21 &$<$6.5&  8.9 & -112.0$\pm$2.8 & 32.2$\pm$6.6 & 50$\pm$4 & $<$90 & 1.8$\pm$0.1 \\
\hline
8(S) &5 & ... & ...& $<$38  & $<$38 &$<$11.2& 8.9 & -22 & 10 & 50$\pm$10 & $<$420 & 0.6$\pm$0.1 \\
     &5 & ... & ... & $<$38 & $<$38 &$<$11.2& 8.9 & -32 & 10 & 60$\pm$7 & $<$420 & 0.7$\pm$0.1 \\
     &5 & ... & ... & $<$38 & $<$38 &$<$11.2& 8.9 & ... & ... & $<$41 & $<$420 & $<$0.4 \\
     &5 & ... & ... & $<$38 & $<$38 &$<$11.2& 8.9 & ... & ... & $<$41 & $<$420 & $<$0.4 \\
     &5 & ... & ... & $<$38 & $<$38 &$<$11.2& 8.9 & ... & ... & $<$41 & $<$420 & $<$0.4 \\
\hline
\end{tabular}
\tablefoot{
\tablefoottext{a}{The $T_{\rm ex}$, $V_{\rm LSR}$ or FWHM value without uncertainty was fixed in the modeling. The fixed $T_{\rm ex}$ of 5 K for HCO is a mean value taken from \cite{2020ApJ...895...57A}, whereas the fixed $T_{\rm ex}$ of 8.9 K for H$^{13}$CO$^+$ is derived in position 1(U).}
\tablefoottext{b}{Upper limit in this column is $3\sigma$.}}
\end{table}
\end{landscape}

\begin{landscape}
\begin{table}
\centering
\caption{Parameters derived from transitions of HNCO and SiO observed toward eight selected positions of Sgr C.}
\label{table_hnco}
\begin{tabular}{c@{\vline}cccccc@{\vline}cccccc}
\hline
Pos. & \multicolumn{6}{c}{HNCO} & \multicolumn{6}{c}{SiO} \\
     & $T_{\rm ex}$\tablefootmark{a} & $V_{\rm LSR}$\tablefootmark{a} & FWHM\tablefootmark{a} & $I$\tablefootmark{b}(4$_{04}$-3$_{03}$) & $I$\tablefootmark{b}(4$_{13}$-3$_{12}$) & $N_{\rm mol}$\tablefootmark{b} & $T_{\rm ex}$\tablefootmark{a} & $V_{\rm LSR}$\tablefootmark{a} & FWHM\tablefootmark{a} & $I$\tablefootmark{b}($J=2$--1) & $I$\tablefootmark{b}($J=6$--5) & $N_{\rm mol}$\tablefootmark{b} \\
     & (K) & (km s$^{-1}$) & (km s$^{-1}$) & (mK) & (mK) & ($\times$10$^{13}$ cm$^{-2}$)& (K) & (km s$^{-1}$) & (km s$^{-1}$) & (mK) & (mK) & ($\times$10$^{12}$ cm$^{-2}$)\\
\hline
1(U)  & 11.2$\pm$1.8& -52.8$\pm$0.1& 7.1$\pm$0.1 & 1290$\pm$20 & 28$\pm$7 & 12.0$\pm$0.2 & 9.8$\pm$0.3 & -52.8$\pm$0.1 & 9.1$\pm$0.3 & 670$\pm$33 & 180$\pm$21 & 18.0$\pm$0.6 \\
\hline
2(U)  & 11.2 & -56.5$\pm$1.5 & 16.7$\pm$3.4 & 20$\pm$4 & $<$20 & 0.4$\pm$0.1 & 9.8 & ... & ... & $<$28 & $<$120 &$<$0.6 \\
\hline
3(U)  & 11.2 & ... & ... & $<$34 & $<$34 & $<$1.4 & 9.8 & ... & ... & $<$39 & $<$470 &$<$0.8 \\
\hline
4(U) & 11.2 & -46.2$\pm$1.7 & 23.2$\pm$2.9 & 70$\pm$4 & $<$20 & 1.1$\pm$0.2 & 9.8 & -39.9$\pm$1.0 & 19 & 75$\pm$6 & $<$95 & 3.3$\pm$0.3  \\
     & 11.2 & -64.9$\pm$0.3 & 14.8$\pm$0.8 & 340$\pm$5 & $<$20 & 13.2$\pm$0.2   & 9.8 & -68.1$\pm$0.6 & 25 & 268$\pm$8 & $<$95 & 16.0$\pm$0.5 \\
    & 11.2 & -77.6$\pm$2.3 & 26.0$\pm$2.6 & 190$\pm$4 & $<$20 & 2.2$\pm$0.2    & 9.8 & -86.8$\pm$1.6 & 20 & 68$\pm$11 & $<$95 & 3.2$\pm$0.5 \\
\hline
5(X) & 11.2 & -38 & 13 & 70$\pm$3  & $<$20 & 1.3$\pm$0.1 & 9.8 & -39 & 16 & 51$\pm$5 & $<$110 & 1.9$\pm$0.2 \\
     & 11.2 & -53.2$\pm$0.3 & 7.7$\pm$0.2  & 700$\pm$9 & $<$20 & 7.8$\pm$0.2 & 9.8 & -53.2$\pm$0.4 & 8.9$\pm$0.5 & 253$\pm$23 & $<$110 & 5.2$\pm$0.4\\
     & 11.2 & -70.0$\pm$0.2 & 14.3$\pm$0.4 & 470$\pm$7 & $<$20 & 9.3$\pm$0.2 & 9.8 & -69.1$\pm$0.7 & 19.2$\pm$1.3 & 164$\pm$15 & $<$110 & 7.4$\pm$0.5 \\
\hline
6(X) & 11.2 & -31.7$\pm$0.1 & 11.0$\pm$0.3 & 560$\pm$4 & $<$34 & 7.4$\pm$0.1 & 9.8 &  -32.7$\pm$0.7 & 16 & 145$\pm$7 & $<$520 & 3.7$\pm$0.3 \\
     & 11.2 & -54 & 16 & 70$\pm$9 & $<$34 & 1.6$\pm$0.2 & 9.8 &  -55.0$\pm$0.8 & 10.5$\pm$1.8 & 84$\pm$21 & $<$520 & 2.0$\pm$0.4 \\
     & 11.2 & -72.1$\pm$0.2 & 13.7$\pm$0.4 & 320$\pm$9 &  $<$34 & 6.2$\pm$0.2 & 9.8 &  -74.4$\pm$0.7 & 18.4$\pm$1.9 & 122$\pm$16 & $<$520 & 5.2$\pm$0.4 \\
\hline
7(S) & 11.2 & -45.8$\pm$0.8 & 17.7$\pm$1.8 & 50$\pm$41 & $<$20 & 0.9$\pm$0.1 & 9.8 & -47.0$\pm$3.0 & 19.6$\pm$6.5 & 32$\pm$15 & $<$110 & 1.4$\pm$0.5 \\
     & 11.2 & -63.6$\pm$0.2 & 17.7$\pm$0.5 & 140$\pm$4 & $<$20 & 3.8$\pm$0.1 & 9.8 & -62.6$\pm$1.0 & 13 & 67$\pm$13 & $<$110 & 2.0$\pm$0.4 \\
     & 11.2 & -111.5$\pm$0.9 & 24.7$\pm$2.2 & 210$\pm$3 & $<$20 & 6.5$\pm$0.1 & 9.8 & -113.5$\pm$0.3 & 32.5$\pm$0.7 & 205$\pm$6 & $<$110 & 14.0$\pm$0.3 \\
\hline
8(S) & 11.2 & -22 & 12.0$\pm$1.0 & 250$\pm$11 & $<$37 & 4.3$\pm$0.3 & 9.8 & -22.9$\pm$1.8 & 14 & 76$\pm$19 & $<$470 & 2.5$\pm$0.6 \\
     & 11.2 & -32 & 10 & 150$\pm$7 & $<$37 & 2.4$\pm$0.2 & 9.8 & -32.5$\pm$1.4 & 34 & 90$\pm$20 & $<$470 & 2.7$\pm$0.6 \\
     & 11.2 & -49 & 10 & 70$\pm$5 & $<$37 & 0.5$\pm$0.1 & 9.8 & -48.9$\pm$0.8 & 10 & 64$\pm$8 & $<$470 & 1.5$\pm$0.2 \\
     & 11.2 & ... & ... & $<$40 & $<$37 & $<$0.5  & 9.8 & ... & ... & $<$42 & $<$470 & $<$0.9 \\
     & 11.2 & -106.1$\pm$1.2 & 16 & 50$\pm$4 & $<$37 & 1.0$\pm$0.1 & 9.8 & -105.4$\pm$0.7 & 10 & 65$\pm$8 & $<$470 & 1.5$\pm$0.2 \\
\hline
\end{tabular}
\tablefoot{
\tablefoottext{a}{The $T_{\rm ex}$, $V_{\rm LSR}$ or FWHM value without uncertainty was fixed in the modeling. The fixed $T_{\rm ex}$ of 11.2 K for HNCO and 9.8 K for SiO are the values obtained for position 1(U).}
\tablefoottext{b}{Upper limit in this column is $3\sigma$.}}
\end{table}
\end{landscape}

\begin{table}
	\centering
	\caption{Model grid parameters.}
	\label{grid}
	\begin{tabular}{lccc} 
	\hline
	Parameter & Range & N$^{\rm th}$ term & number \\
              &       & formula\tablefootmark{a}   & of steps  \\  
	\hline
	$n_{\rm H_2}$ [cm$^{-3}$]  & 10$^2$-10$^{6.3}$ & $n_{\rm H_2}^{\rm min}\times$10$^{4i/60}$ & 65\\
	$T_{\rm k}$ [K]            & 10-300 & $T_{\rm k}^{\rm min}\times$30$^{i/60}$ & 60\\
	$N_{\rm 13CO}$ [cm$^{-2}$] & 7$\times$10$^{15}$-6$\times$10$^{17}$ & $N_{\rm 13CO}^{\rm min}$+$\left(i\times10^{16.02}\right)$ & 57\\
	$N_{\rm C18O}$ [cm$^{-2}$] & 5$\times$10$^{14}$-5$\times$10$^{16}$ & $N_{\rm C18O}^{\rm min}$+$\left(i\times10^{14.95}\right)$ & 57\\
    $N_{\rm SiO}$ [cm$^{-2}$] & 1$\times$10$^{12}$-7$\times$10$^{13}$ & $N_{\rm SiO}^{\rm min}$+$\left(i\times10^{12.09}\right)$ & 57\\
	\hline
	\end{tabular}
    \tablefoot{
\tablefoottext{a}{$n_{\rm H_2}^{\rm min}$, $T_{\rm k}^{\rm min}$, $N_{\rm 13CO}^{\rm min}$, $N_{\rm C18O}^{\rm min}$, and $N_{\rm SiO}^{\rm min}$ are the minimum values explored in our modeling, whereas $i$ runs from 1 to the maximum number of steps.}}
\end{table}

\begin{table*}
	\centering
	\caption{Non-LTE parameters derived using RADEX.}
	\label{NonLTEparameters}
	\begin{tabular}{lcccccccc} 
	\hline
	Pos.  & $V_{\rm LSR}$\tablefootmark{a} & component & $\log(n_{\rm H_2})$ & $\log(T_{\rm k})$ & LTE/non-LTE & $\log(N_{\rm 13CO})$ & $\log(N_{\rm C18O})$ &  $\log(N_{\rm SiO})$ \\
	       & (km s$^{-1}$) & & (cm$^{-3}$ ) & (K)  & consistency in $T_{\rm k}$\tablefootmark{b} & (cm$^{-2}$) & (cm$^{-2}$) & (cm$^{-2}$)\\
    \hline
    4(U)  &  -67       & 1 & 6.2$^{+0.2}_{-0.2}$ & 1.3$^{+0.2}_{-0.1}$ & No & 16.3$^{+0.3}_{-0.2}$ & 15.6$^{+0.2}_{-0.2}$ & 13.2$^{+0.2}_{-0.2}$\\
          &            & 2 & 5.0$^{+0.4}_{-0.2}$ & $\gtrsim$1.9 & No & 16.9$^{+0.3}_{-0.5}$ & 16.1$^{+?}_{-0.3}$ & 13.1$^{+0.2}_{-0.2}$\\
 	     &  -79       &1& 6.2$^{+?}_{-0.5}$ & 1.5$^{+0.4}_{-0.1}$ & Yes & 16.7$^{+0.3}_{-0.2}$ & 15.4$^{+0.4}_{-0.3}$& 12.6$^{+0.2}_{-0.2}$\\
	\hline
    5(X)  & -40        &1&  6.0$^{+0.3}_{-0.6}$ & $\gtrsim$1.6 & Yes & 17.1$^{+?}_{-0.2}$ & 16.1$^{+?}_{-0.5}$  & 12.7$^{+0.2}_{-0.2}$\\
	         & -60        &1& $\gtrsim$6.0 & $\lesssim$1.1 & No & 16.8$^{+0.2}_{-0.2}$ & 15.6$^{+0.3}_{-0.5}$ &12.7$^{+0.2}_{-0.2}$\\
          &            &2& $\lesssim$4.2 & $\lesssim$1.4 & No & 16.7$^{+0.4}_{-?}$ & 15.5$^{+0.3}_{-0.5}$ &$\gtrsim$13.1\\
 	     & -73        &1& 6.1$^{+?}_{-0.7}$ & $\gtrsim$1.2 & Yes & 16.6$^{+0.3}_{-0.3}$ & 16.1$^{+0.5}_{-0.4}$& 12.9$^{+0.3}_{-0.3}$\\
  	\hline
    7(S)  & -43        &1& 6.1$^{+?}_{-0.4}$ & 1.5$^{+0.4}_{-0.1}$ & Yes & 16.3$^{+0.2}_{-0.2}$ & 14.7$^{+0.3}_{-?}$  & 12.6$^{+0.2}_{-0.2}$\\
	         & -64        &1& 6.0$^{+?}_{-0.4}$ & $\gtrsim$1.9 & Yes & 16.7$^{+0.5}_{-0.3}$ & 15.7$^{+0.5}_{-0.4}$& 12.1$^{+0.1}_{-?}$\\
 	     & -112       &1& 6.0$^{+?}_{-0.2}$ & $\lesssim$1.2 & No & 16.7$^{+0.2}_{-0.2}$  & 16.2$^{+?}_{-0.5}$& 13.2$^{+0.2}_{-0.2}$ \\
          &           &2& 4.0$^{+0.3}_{-0.2}$ & $\gtrsim$1.1 & No & 16.7$^{+0.1}_{-0.1}$ & 16.2$^{+?}_{-0.3}$&$\gtrsim$13.6\\
         \hline
	\end{tabular}
    \tablefoot{
\tablefoottext{a}{The $V_{\rm LSR}$ value corresponds to that of $^{13}$CO.}
\tablefoottext{b}{"Yes" indicates consistency between the range of $T_{\rm k}$ values derived from the non-LTE analysis and the values obtained from our LTE analysis of CH$_3$CCH (see Table \ref{table_ch3cch}), for a given position. Conversely, "No" indicates that the LTE and non-LTE results are not consistent.}
}
\end{table*}

\section{Analysis of the X-ray data}\label{X-rays}

In Figure \ref{fig:SgrC_positions}, we show the C1, C2, C3 and C4 regions encompassing the emission clumps of the 6.4 keV Fe K$\alpha$ line observed in Sgr C in 2000 and studied by \cite{2018A&A...612A.102T}. As mentioned above, our millimeter observations of positions 5(X) and 6(X) were pointed toward emission peaks of the Fe K$\alpha$ line at 6.4 keV in regions C2 and C4, respectively.
The other positions studied here were observed toward regions with little or no emission of the 6.4 keV Fe K$\alpha$ line, but further analysis, described below, is required to quantify the X-ray emission at each position.

\begin{figure*}
	\begin{subfigure}{0.3\textwidth}
	\includegraphics[trim={2cm 0 0 0},clip,width=7.2cm]{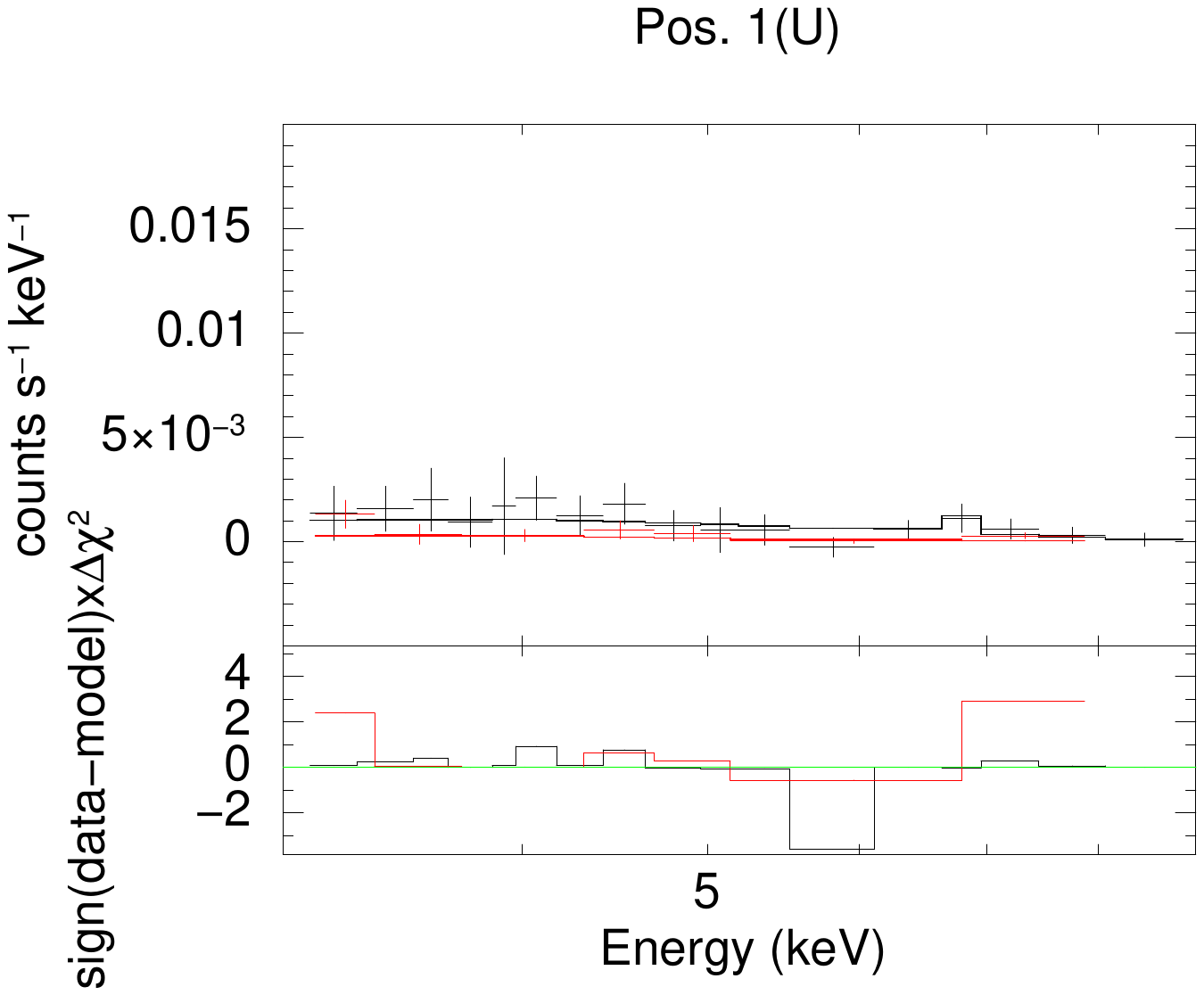}
	\end{subfigure}
	\begin{subfigure}{0.3\textwidth}
	\includegraphics[trim={2cm 0 0 0},clip,width=7.2cm]{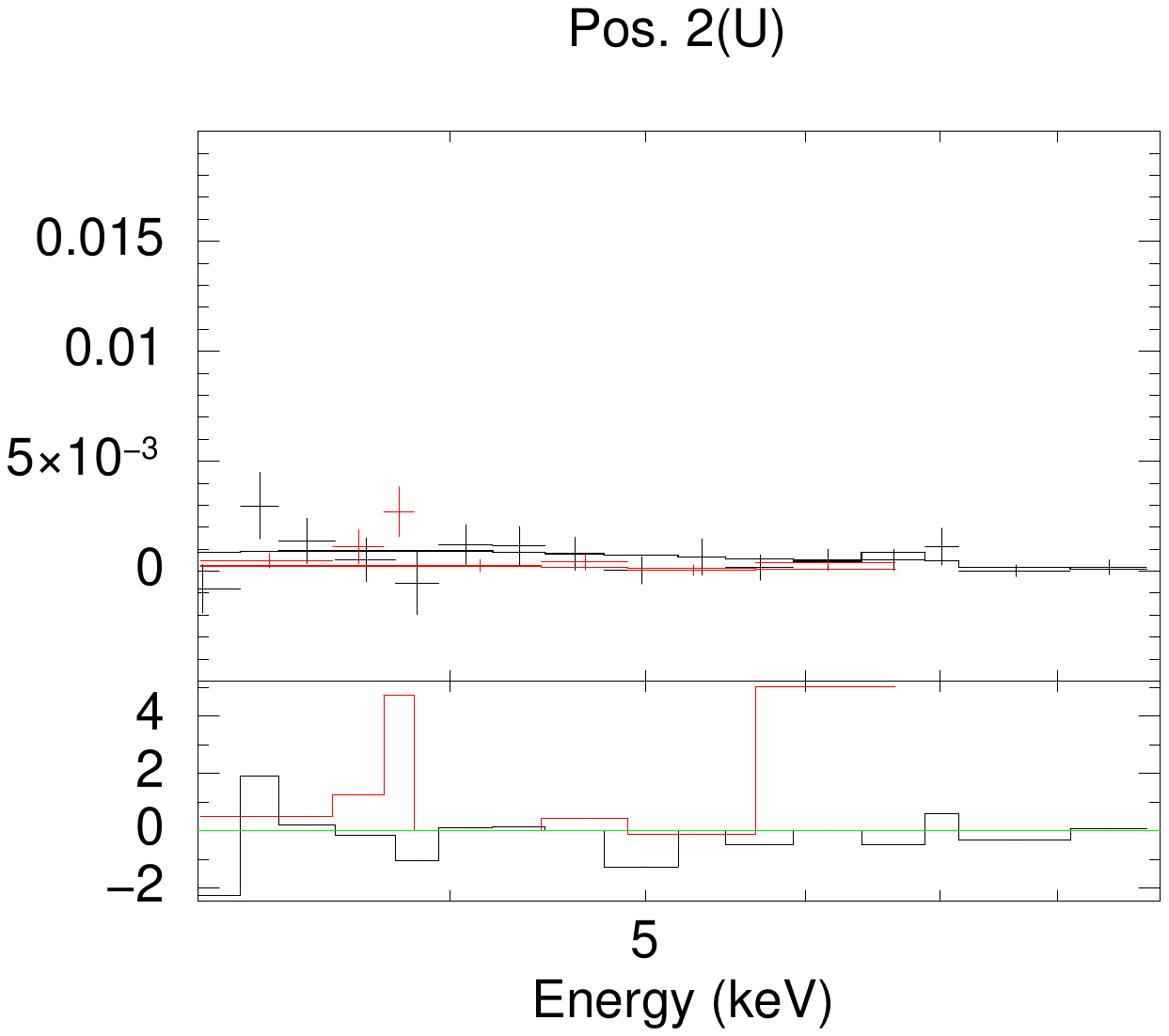}
	\end{subfigure}
	\begin{subfigure}{0.3\textwidth}
	\includegraphics[trim={2cm 0 0 0},width=7.2cm]{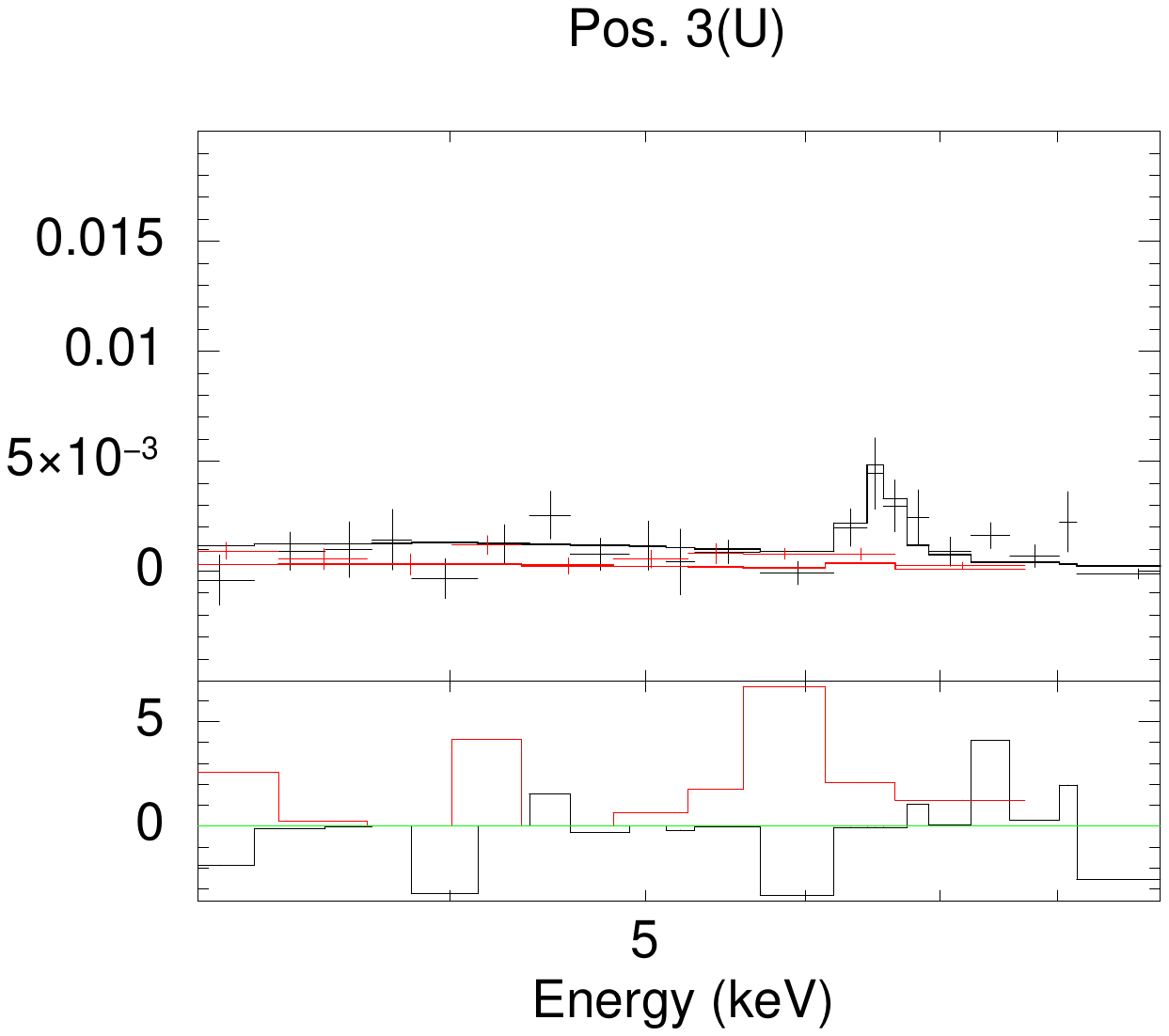}
	\end{subfigure}
    \begin{subfigure}{0.3\textwidth}
	\includegraphics[trim={2cm 0 0 0},width=7.2cm]{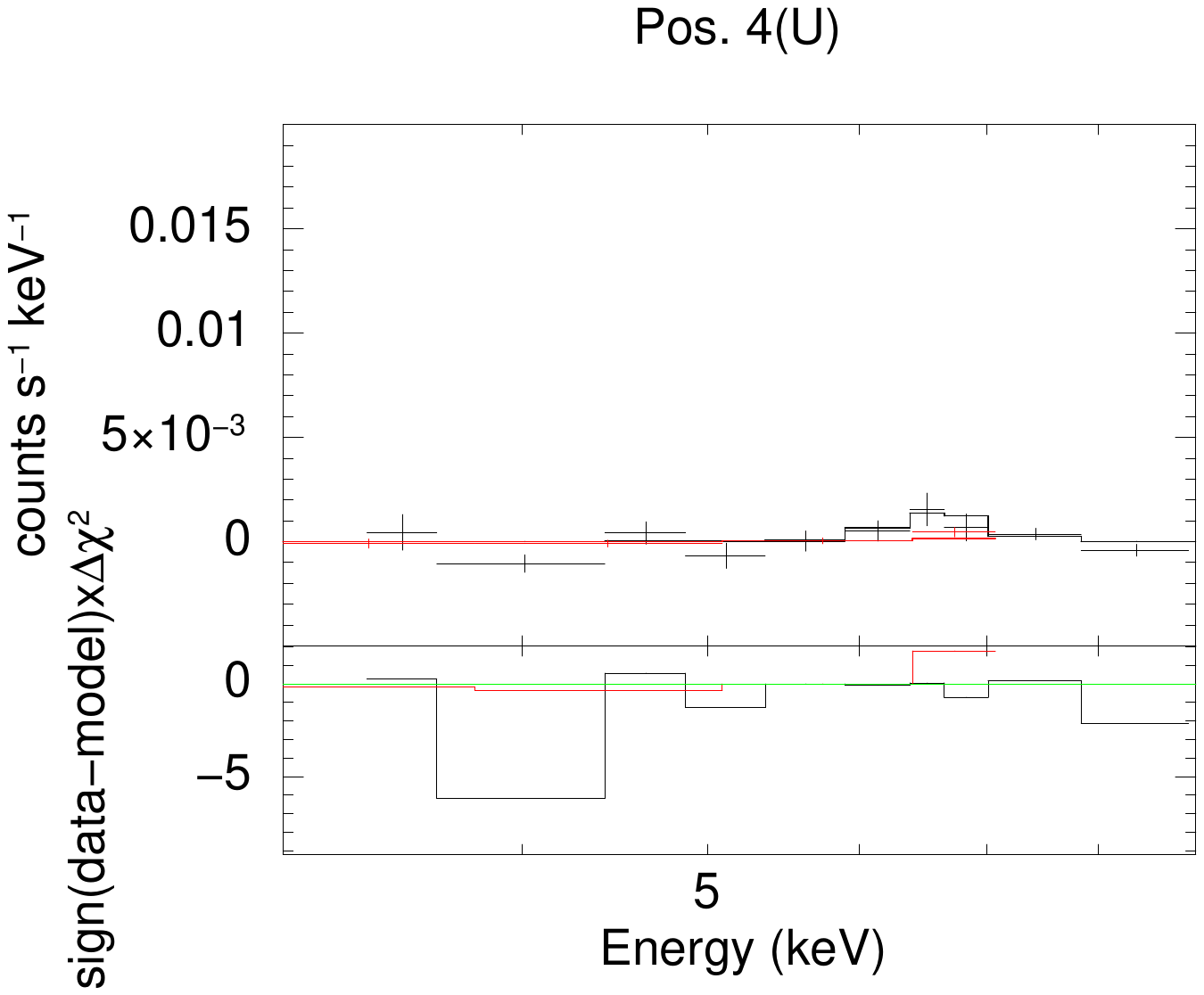}
	\end{subfigure}
    \begin{subfigure}{0.3\textwidth}
	\includegraphics[trim={2cm 0 0 0},width=7.2cm]{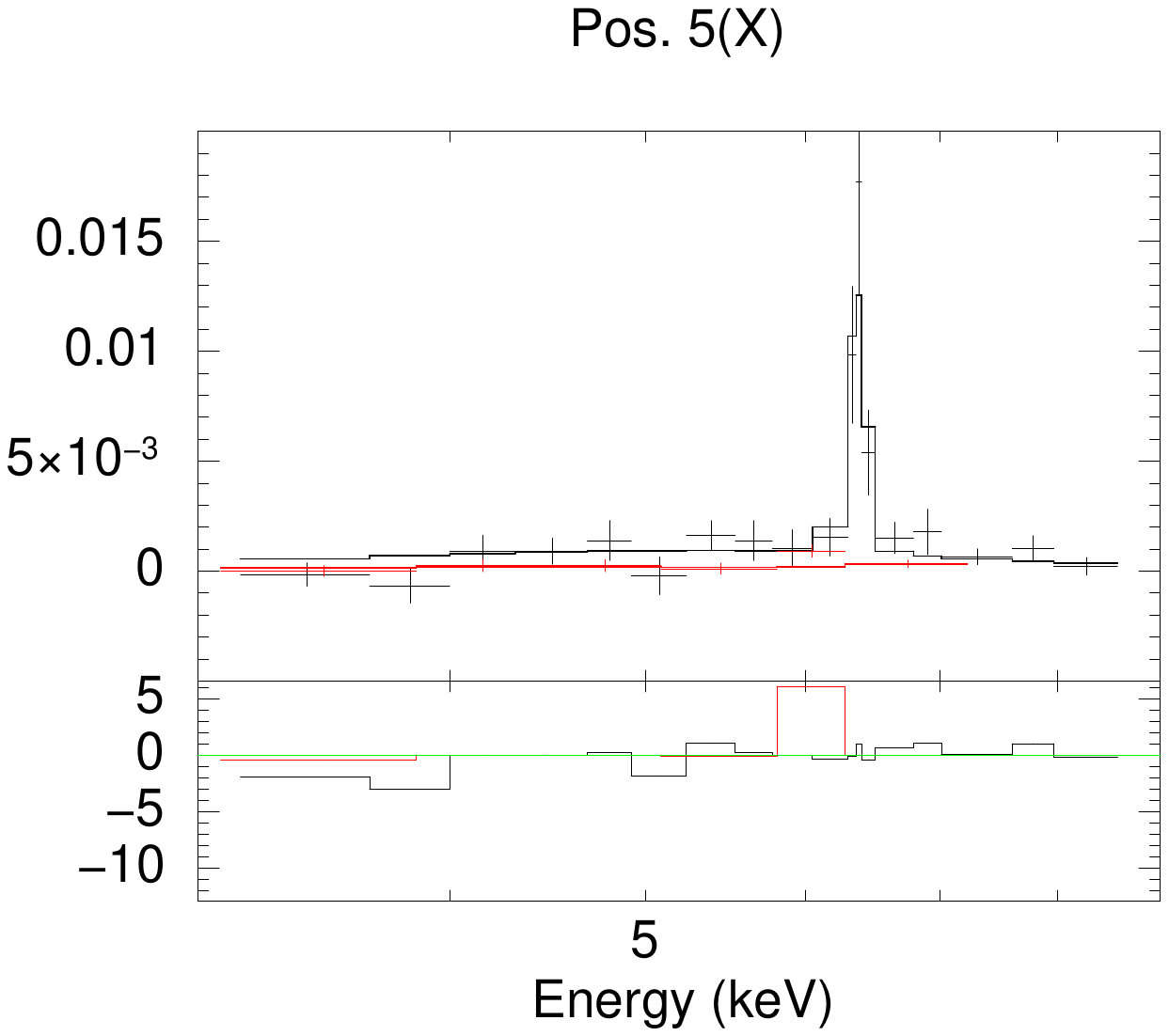}
	\end{subfigure}
    \begin{subfigure}{0.3\textwidth}
	\includegraphics[trim={2cm 0 0 0},width=7.2cm]{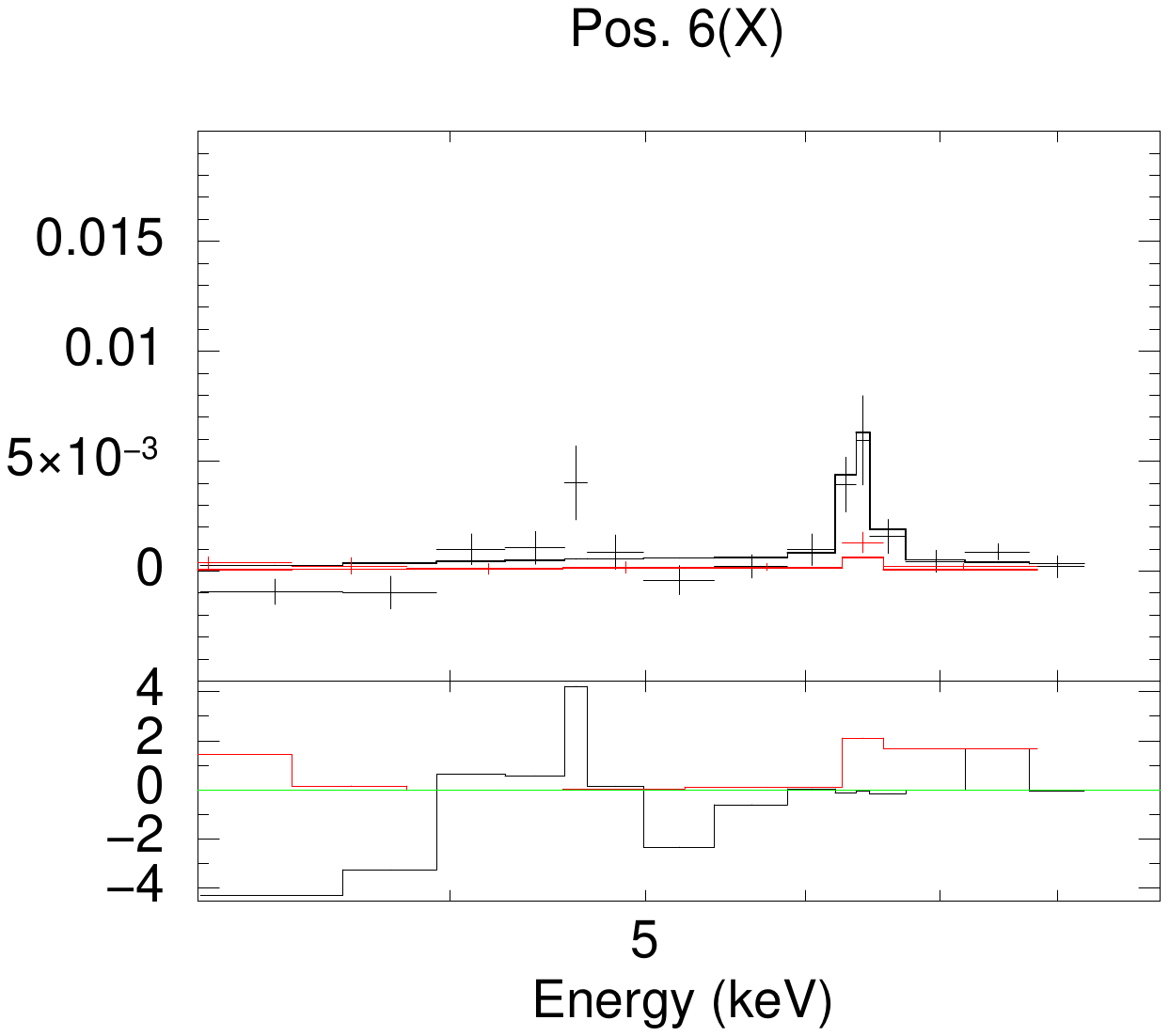}
	\end{subfigure}
    \begin{subfigure}{0.3\textwidth}
	\includegraphics[trim={2cm 0 0 0},width=7.2cm]{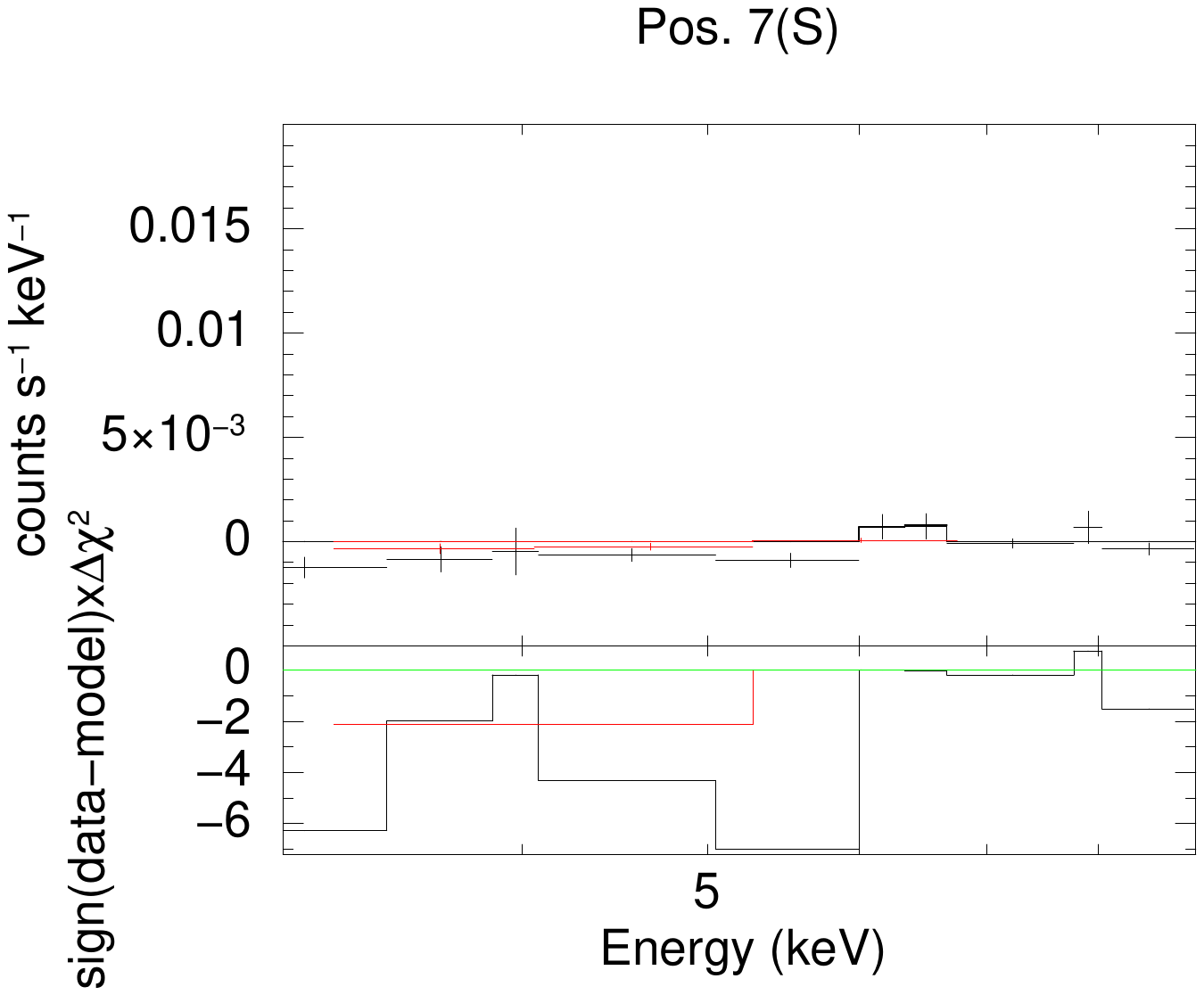}
	\end{subfigure}
    \begin{subfigure}{0.3\textwidth}
	\includegraphics[trim={0 0 0 0},width=7.7cm]{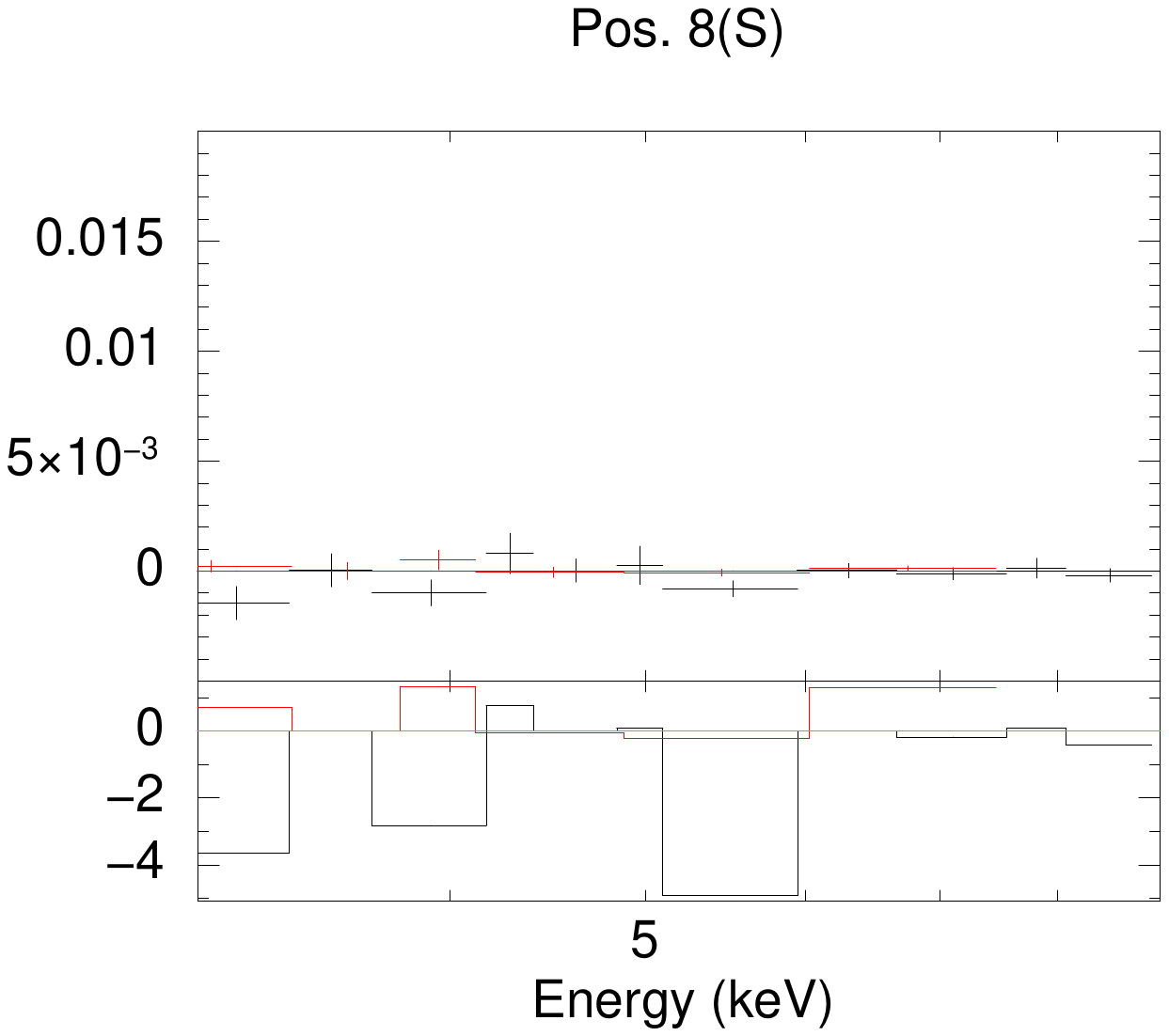}
    \end{subfigure}
    \caption{The top panels in each plot present EPIC and MOS camera spectra with black and red crosses, respectively, for the eight studied positions in Sgr C. The best-fit models to the EPIC and MOS spectra are indicated with black and red lines, respectively. The 6.4 keV Fe K$\alpha$ line emission is not detected in positions 1(U)-2(U), whereas neither the 6.4 keV Fe K$\alpha$ line emission nor the continuum emission is detected in positions 7(S)-8(S). The bottom panels in each plot show the contribution to the $\chi^2$ value with a sign according to the difference between the data and the model for each data point.}\label{Xray_spectra}
\end{figure*}

Using \textsc{SAS}, we extracted X-ray spectra in the eight positions of Sgr C to derive the 6.4 keV Fe K$\alpha$ line flux and X-ray luminosity. Figure \ref{Xray_spectra} shows these spectra averaged over circular regions with a radius of 30\arcsec to obtain more counts in the spectra. Using \textsc{Xspec} v12.12.0 \citep{1996ASPC..101...17A}, we modeled the extracted X-ray spectra in positions 3(U), 4(U), 5(X), and 6(X), considering the same components as in \cite{2018A&A...612A.102T}: a plasma with temperature kT of 6.5 keV and solar abundances, a Gaussian component for the 6.4 keV Fe K$\alpha$ line, a power law for the continuum underlying the 6.4 keV Fe K$\alpha$ line emission, and an additional component absorbing the above three components characterized by a fixed column density of 7$\times$10$^{22}$ cm$^{-2}$. Our \textsc{Xspec} models provide good fits to the X-ray spectra from positions 3(U)-6(X) because values of $\chi^2$/d.o.f. within $\sim$1.3-1.8 are obtained, where d.o.f. is the number of bins in the data minus the number of model parameters. Thus, we estimated the flux and peak energy of the Fe K$\alpha$ line, as well as the absorption-corrected luminosity in the 2-10 keV band, adopting a distance to Sgr C of 8.2 kpc \citep{2019A&A...625L..10G}. These values are listed in Table \ref{tab:Fe_fluxes}.

\begin{figure}
	\includegraphics[width=0.5\textwidth]{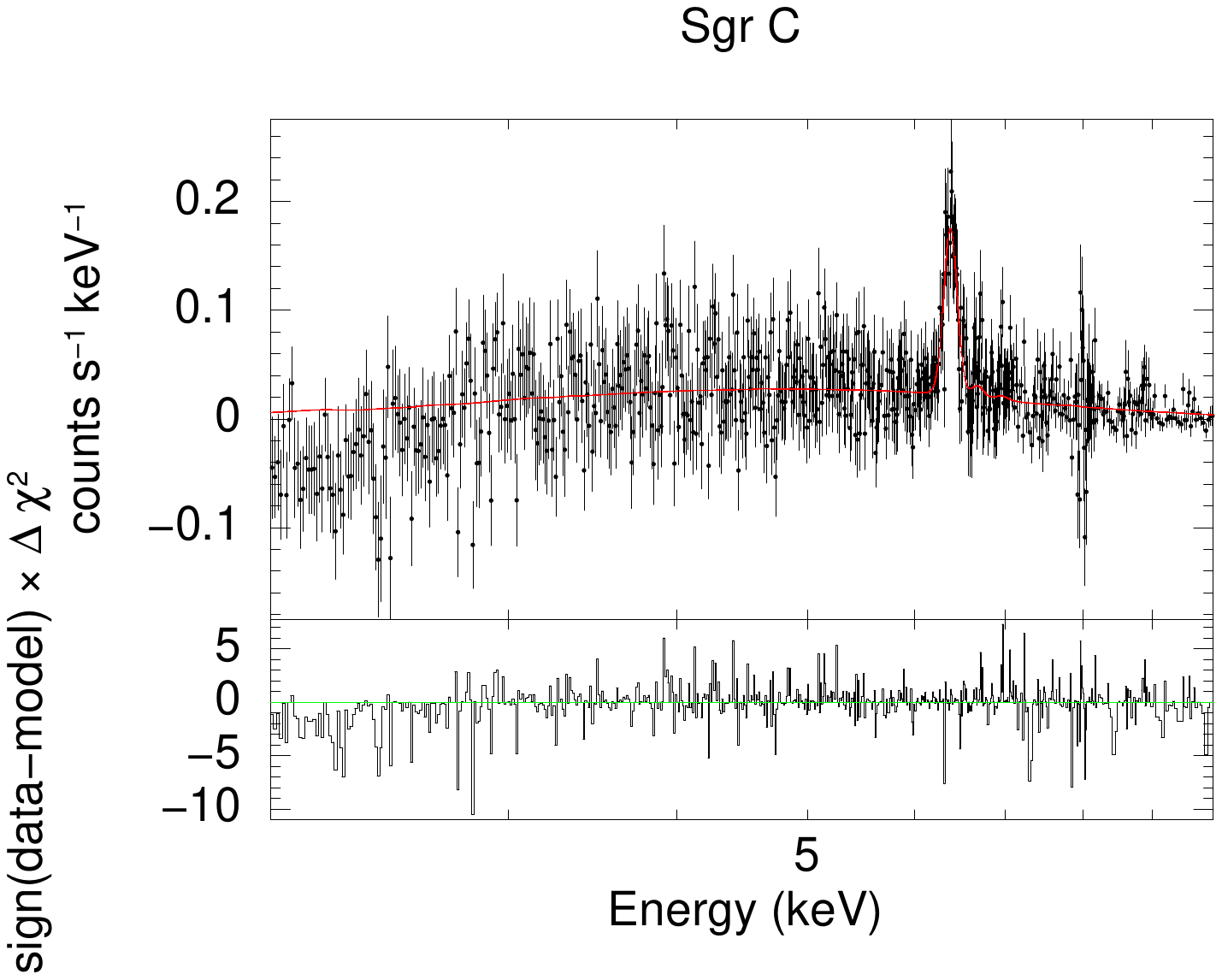}
    \caption{\textbf{Top panel}: EPIC camera spectrum for a region selected in Sgr C by \cite{2018A&A...612A.102T}. The best-fit model to the EPIC spectrum is indicated with a red line. \textbf{Bottom panel}: Contribution to the $\chi^2$ value with a sign according to the difference between the data and the model for each data point.}\label{Xray_SgrC}
\end{figure}

We detected 6.4 keV Fe emission from positions 3(U)-6(X) toward the regions C1, C2 and C4.
It is not clear whether the X-rays are reflected in all or some of the three velocity components in positions 4(U)-6(X).
We derived upper limits to the Fe K$\alpha$ line emission of $<$10$^{-13.55}$ erg s$^{-1}$ cm$^{-2}$ for positions 1(U)-2(U) and 7(S)-8(S) as well as upper limits to the luminosity in the 2-10 keV band of $<$10$^{36}$ erg s$^{-1}$ for positions 7(S)-8(S) in Table \ref{tab:Fe_fluxes}.
As expected from the emission distribution of the 6.4 keV Fe K$\alpha$ line in Figure \ref{fig:SgrC_positions}, the highest flux of $\sim$10$^{-13}$ erg s$^{-1}$ cm$^{-2}$ for this line is determined for positions 5(X) and 6(X). 
We also determine the logarithm flux of -12.19$^{+0.06}_{-0.07}$ erg s$^{-1}$ cm$^{-2}$ for the Fe K$\alpha$ line, which was measured for the region selected for Sgr C by \cite{2018A&A...612A.102T} (outlined by a white ellipse in their Figure 10). As expected, our line flux for Sgr C is in agreement with that found by \cite{2018A&A...612A.102T} for the period 2000-2001. The X-ray spectrum extracted toward the target region in Sgr C is shown in Figure \ref{Xray_SgrC}, where our best fit is indicated, obtained considering the same model components as above.

In the following, we will discuss the possible effects of X-rays on the molecular gas in Sgr C by estimating the X-ray ionization rate, which can be calculated by using the equation by \cite{1996ApJ...466..561M}:

\begin{equation}
\zeta_{\rm X} \sim 1.4\times 10^{-11} \text{s}^{-1} \left(\frac{L_{\rm X}}{10^{44} \text{erg} \,\, \text{s}^{-1}} \right) \left( \frac{r}{10^2 \text{pc}} \right)^{-2} \left( \frac{N_{\rm H_2}}{10^{22} \text{cm}^{-2}}\right)^{-1}
\end{equation}

where $L_{\rm X}$ is the X-ray luminosity and $r$ is the distance from the X-ray source. We find $\zeta_{\rm X}$ values of 10$^{-18.6}$ s$^{-1}$-10$^{-17.2}$ s$^{-1}$ for positions 1(U)-6(X) and of <10$^{-18.9}$ s$^{-1}$ for positions 7(S) and 8(S), adopting 75 pc as the distance to Sgr~A* \citep{2018A&A...610A..34C} and using the $L_{\rm X}$ values in Table \ref{tab:Fe_fluxes} and the values of $N_{\rm H_2}$ listed in Table \ref{table_13co}. Here, we consider the $N_{\rm H_2}$ values derived from $^{13}$CO for position 3(U), position 8(S) and the -39 km s$^{-1}$ component of position 4(U), and from C$^{18}$O for the remaining velocity components and positions. Our calculations are performed assuming that the X-ray reflection takes place in all gas components at positions 4(U)-8(X). This assumption is not required for positions 1(U)-3(U), because they show only one gas component (see Table \ref{tab:Fe_fluxes}). 
Considering that the X-rays are produced in only one velocity component of positions 4(U)-8(X) leads to a change in the maximum values of our $\zeta_{\rm X}$ values to 10$^{-17.0}$-10$^{-16.7}$ s$^{-1}$ in positions 5(X) and 6(X), whereas the $\zeta_{\rm X}$ values are <10$^{-18.0}$ s$^{-1}$ in positions 7(S) and 8(S) (see Table \ref{tab:Fe_fluxes}).

\begin{table*}
	\centering
	\caption{Fluxes of the 6.4 keV Fe K$\alpha$ line, X-ray luminosities and $\zeta_{\rm X}$ toward eight positions of Sgr C.}
	\label{tab:Fe_fluxes}
	\begin{tabular}{lcccccc} 
	\hline
	Pos. & log(Flux\tablefootmark{a}$_{\rm Fe \,K\alpha}$) & Energy\tablefootmark{b} & log($L_{\rm X}$\tablefootmark{c}) & $\chi^2$/d.o.f.& log($\zeta_{\rm X}^{total}$)\tablefootmark{d} & log($\zeta_{\rm X}^{ind}$)\tablefootmark{d}  \\
		 & (erg s$^{-1}$ cm$^{-2}$) & (keV) & (erg s$^{-1}$) &   & (s$^{-1}$)& (s$^{-1}$)\\
	\hline
	1(U) & $<$-14.66 & ... & 37.1$^{+0.1}_{-0.2}$ & 23/24&-18.6$\pm$0.4&-18.6$\pm$0.4\\
	2(U) & $<$-13.55 & ... & 37.1$^{+0.2}_{-0.2}$ & 25/26 &-17.8$\pm$0.1&-17.8$\pm$0.1\\
	3(U) & -13.31$^{+0.32}_{-0.43}$ & 6.4\tablefootmark{e} & 37.5$^{+0.2}_{-0.2}$ & 39/30 &-17.2$\pm$0.4&-17.2$\pm$0.4\\
	4(U) & -13.35$^{+0.21}_{-0.45}$ & 6.4\tablefootmark{e} & 36.6$^{+0.2}_{-0.4}$ & 23/13 & -18.3$\pm$0.3 & -17.1$\pm$0.3\\
         & ... & ... & ... & ... & ... & -18.0$\pm$0.3\\
         & ... & ... & ... & ... & ... & -17.9$\pm$0.3\\
	5(X) & -12.94$^{+0.12}_{-0.17}$ & 6.36$^{+0.03}_{-0.03}$ & 37.6$^{+0.1}_{-0.2}$ & 28/21 & -17.7$\pm$0.4 &-16.7$\pm$0.3\\
     &  ... & ... & ... & ... & ... &-17.0$\pm$0.3\\
     &  ... & ... & ... & ...  & ... &-17.6$\pm$0.3\\
    6(X) & -13.09$^{+0.17}_{-0.24}$ & 6.38$^{+0.06}_{-0.07}$ & 37.6$^{+0.2}_{-0.3}$ & 27/17 & -17.4$\pm$0.4 & -17.0$\pm$0.3\\
     & ... & ... & ... & ... & ... &-16.9$\pm$0.3\\
     & ... & ... & ... & ... & ... &-17.0$\pm$0.3\\
    7(S) & $<$-13.58 & ... & $<$36.0 & 32/12 & <-18.9 & <-18.0\\
     & ...  & ... & ... & ... & ... & <-18.3\\
     & ...  & ... & ... & ... & ... & <-18.7\\
	8(S) & $<$-14.36 & ... & $<$35.1 & 24/16 & <-19.6 & <-18.9\\
     & ... & ... & ... & ... & ... & <-19.0\\
     & ... & ... & ... & ... & ... & <-18.7\\
     & ... & ... & ... & ... & ... & <-18.7\\
     & ... & ... & ... & ... & ... & <-19.1\\
	\hline
	\end{tabular}
    \tablefoot{
\tablefoottext{a}{The 6.4 keV Fe K$\alpha$ line emission is not detected in positions 1(U)-2(U) and 7(S)-8(S). We derived an upper limit to the flux of this line for the four positions by assuming a line width of 50 eV, which is the mean value of the detected lines in positions 3(U)-6(X), as well as a peak energy of 6.4 keV. The value or limit of the 6.4 keV Fe K$\alpha$ line flux corresponds to the total of the multiple gas components in positions 4(U)-8(S).}
\tablefoottext{b}{Peak energy of the Fe K$\alpha$ line emission.}
\tablefoottext{c}{Absorption-corrected luminosity in the 2-10 keV range. Upper limits to the luminosity is estimated for positions 7(S) and 8(S) because both the Fe K$\alpha$ line emission and continuum are not detected. The value or limit of the X-ray luminosity corresponds to the total of the multiple gas components in positions 4(U)-8(S).}
\tablefoottext{d}{The $\zeta_{\rm X}^{total}$ is the total value along the line of sigh. The $\zeta_{\rm X}^{ind}$ value corresponds to the value calculated for one gas component along the line of sight in each position, assuming that the X-rays are produced in only one gas component. The values given from top to bottom for each position correspond to components with velocities ranging from lowest to highest velocities, as listed in Table \ref{table_13co}.}
\tablefoottext{e}{Fixed parameter in the modeling.}}
\end{table*}

\section{Discussion}\label{Discussion}

\subsection{Relationship between X-rays/UV-photons with HOC$^+$ and HCO}\label{HOCpandHCO}

Here, we discuss whether HOC$^+$ and HCO detected in Sgr C trace regions exposed to UV radiation and/or X-rays.
As mentioned, the emission of HOC$^+$ $J=1$--0 is only detected at position 5(X).  
The emission of the H42$\alpha$ RRL is undetected in position 5(X) (see Table \ref{fig:mol_group1} and Figure \ref{fig:mol_group1}). Therefore, the chemistry of HOC$^+$ in position 5(X) seems to be related to exposure by X-rays. Despite position 6(X) showing a high flux of the Fe K$\alpha$ line, the HOC$^+$ $J=1$--0 line emission is not detected at any of the emission peaks at $-33$, $-51$ and $-69$ km s$^{-1}$ shown by $^{13}$CO toward this position (see Figures \ref{fig:mol_group1} and \ref{hocpftswilma}). As mentioned in Section \ref{X-rays}, positions 5(X) and 6(X) were observed toward the bright 6.4 keV Fe K$\alpha$ emission regions C2 and C4, respectively, as detected in 2000 with the XMM-Newton telescope. Whereas the 6.4 keV Fe K$\alpha$ line emission in region C4 had almost disappeared between 2000 and 2007, this line emission in C2 remained bright during the same period.
If HOC$^+$ is tracing the X-ray chemistry in Sgr C, the coincidence in the emission from the HOC$^+$ $J=1$--0 transition and the 6.4 keV Fe K$\alpha$ line in C2 suggests that the gas must be persistently irradiated, at least for the time between the XMM Newton observations, for the production of HOC$^+$.

\begin{figure}
	\begin{subfigure}{0.5\textwidth}
	\includegraphics[trim={0.5cm 0 2.5cm 0},width=8.0cm]{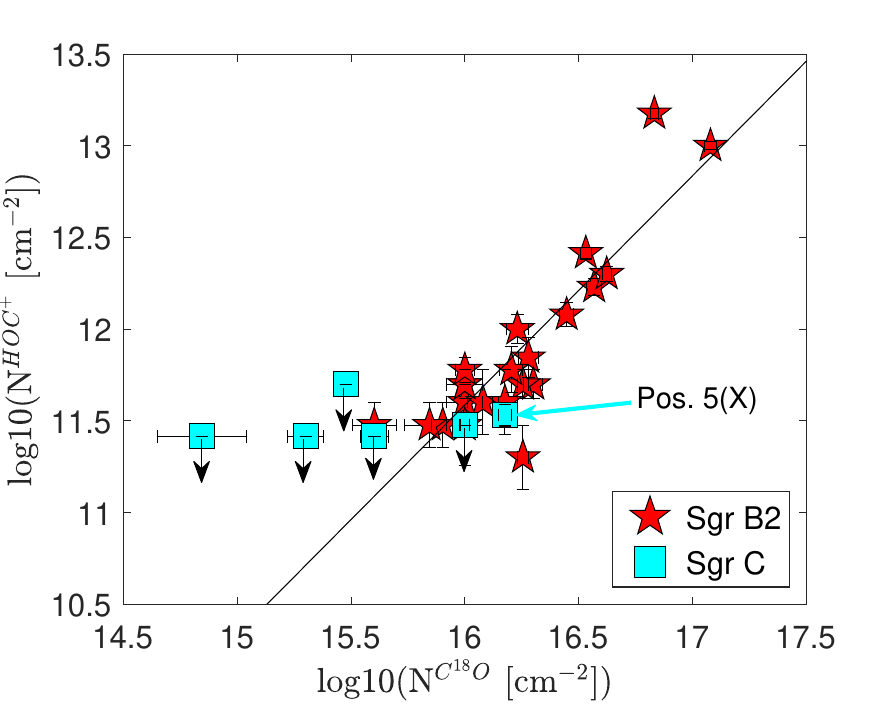}
	\end{subfigure}
	\begin{subfigure}{0.5\textwidth}
	\includegraphics[trim={0.2cm 0 2.5cm 0},width=8.1cm]{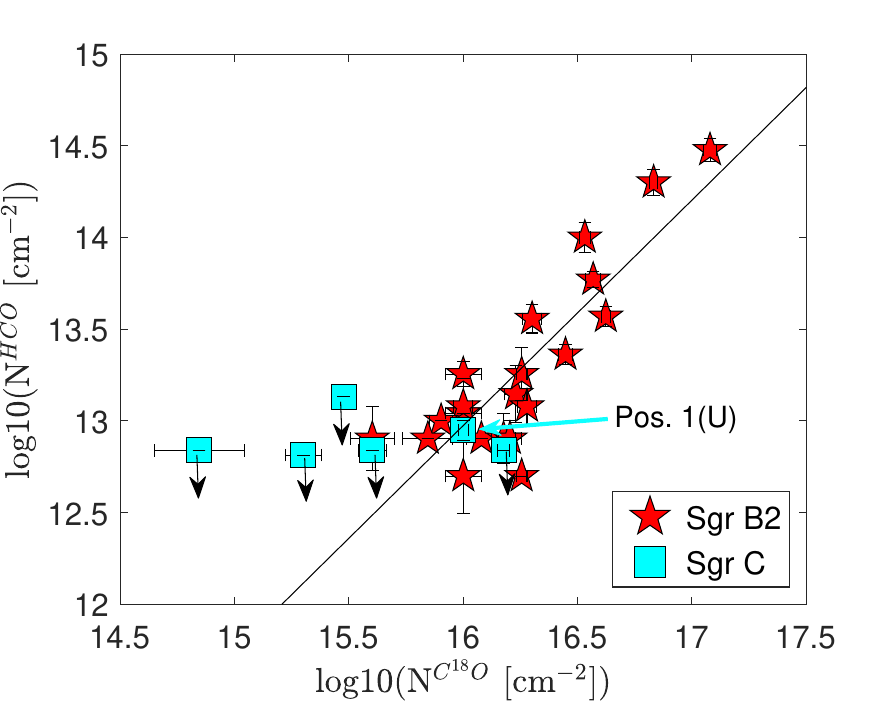}
	\end{subfigure}
    \caption{\textbf{Top panel}: Column densities of C$^{18}$O versus those of HOC$^+$ for Sgr B2 \citep{2020ApJ...895...57A} and Sgr C (from this work, for positions 1(U), 2(U) and 4(U)-7(X)). Black arrows indicate $3\sigma$ upper limits to the column density of HOC$^+$. Only the column density of HOC$^+$ corresponding to the highest column density of C$^{18}$O for each position of Sgr B2 is included in this plot. The black line shows a linear regression to data of Sgr B2. The blue arrow indicates the value derived for position 5(X) of Sgr C. \textbf{Bottom panel}: The same as in the top panel, but here we show the column densities of HCO instead of those of HOC$^+$ and that the blue arrow indicates the value for position 1(U).}
    \label{fig:NC18OvsNHOCp}
\end{figure}

The top panel of Figure \ref{fig:NC18OvsNHOCp} shows the comparison of the column densities of C$^{18}$O and HOC$^+$ found for Sgr C with those for Sgr B2 \citep{2020ApJ...895...57A}. We calculate a Pearson coefficient of 0.88 for the column densities of Sgr B2 in Figure \ref{fig:NC18OvsNHOCp}, which supports a dependence between the column densities of both molecules. As seen in Figure \ref{fig:NC18OvsNHOCp}, the column densities derived for Sgr C agree with the above dependence seen in Sgr B2.

HCO shows high abundances in both, star-forming regions \citep{2009ApJ...706.1323M,2015A&A...579A.101A}, where UV photons dominate the chemistry, and in regions exposed to X-rays \citep{2004A&A...419..897U}. We expected to detect emission from HCO at positions 1(U)-4(U) that have a component of ionized gas (see Section \ref{ionized_H2}), but it is detected only at position 1(U), where there are embedded UV sources (as mentioned in Section \ref{positions}). As shown in the bottom panel of Figure \ref{fig:NC18OvsNHOCp}, there is a dependence between the column densities of HCO and C$^{18}$O for Sgr B2 \citep{2020ApJ...895...57A} because we found a Pearson coefficient of 0.85 for the two variables. The values or limits to the column density of HCO and the column densities of C$^{18}$O found for Sgr C follow the above dependence. HCO emission is detected only in position 1(U), possibly because this position has the second highest C$^{18}$O column density (see Table \ref{table_13co}) and contains a component of ionized gas. HCO requires both a high total column density and UV photons, because the $-71$ km s$^{-1}$ component in position 5(X), which has the highest column density of C$^{18}$O, does not reveal emission from the H42$\alpha$ line and HCO.

We also derived the abundance ratio HCO$^+$/HCO of 16$\pm$2 for position 1(U). The column density of HCO$^+$ is derived from that of H$^{13}$CO$^+$ using the $^{12}$C/$^{13}$C ratio of 20 for GC sources \citep{1994ARA&A..32..191W}. Our HCO$^+$/HCO ratio is much larger than those reported for the Galactic photon dominated regions Horsehead and Orion bar \citep[1.2-1.4,][]{2009A&A...494..977G,2001A&A...372..291S}, supporting that the gas in position 1(U) is not as affected by the UV radiation as in photon dominated regions.

\subsection{Chemical models of HNCO and SiO}\label{Chemistry}

\begin{figure*}
	\includegraphics[trim={1.5cm 0 2cm 0},width=18cm]{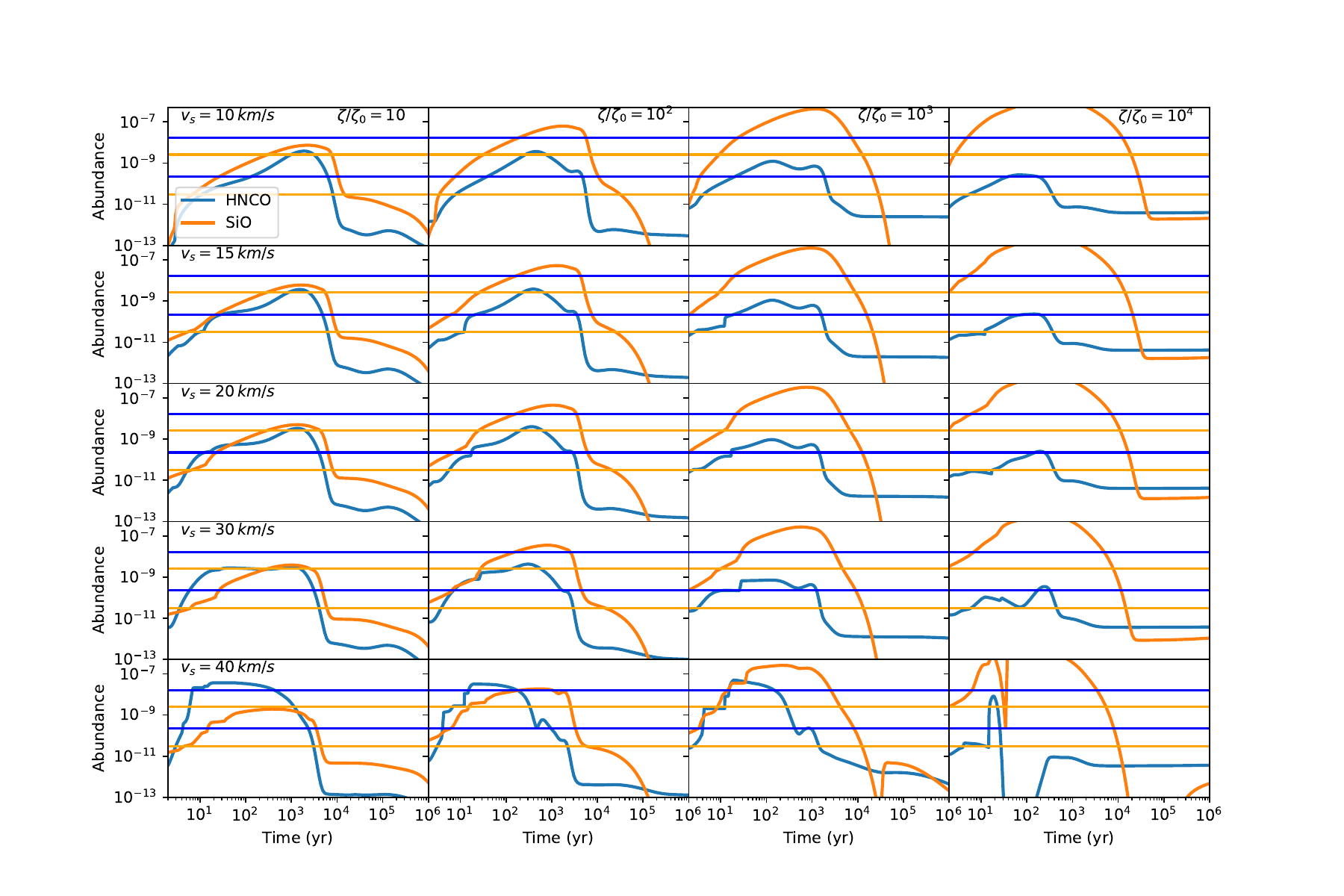}
    \caption{Fractional abundances of HNCO and SiO obtained from chemical models \citep{2025A&A...703A..46D} for a gas density of 10$^6$ cm$^{-3}$ and an interstellar FUV radiation field $G_{\rm 0}$ of 10$^4$ Habing. The normalized cosmic-ray ionization rate $\zeta/\zeta_0$, increases from 10 to 10$^4$ from left to right. Models with shock velocities $v_{\rm s}$ of 10, 15, 20, 30, and 40 km s$^{-1}$ are shown from top to bottom. The blue and orange horizontal lines indicate the range of HNCO and SiO abundances, respectively, derived from our observations.}
    \label{modelos_quimicos}
\end{figure*}

\begin{figure*}
	\includegraphics[trim={1.5cm 0 2cm 0},width=18cm]{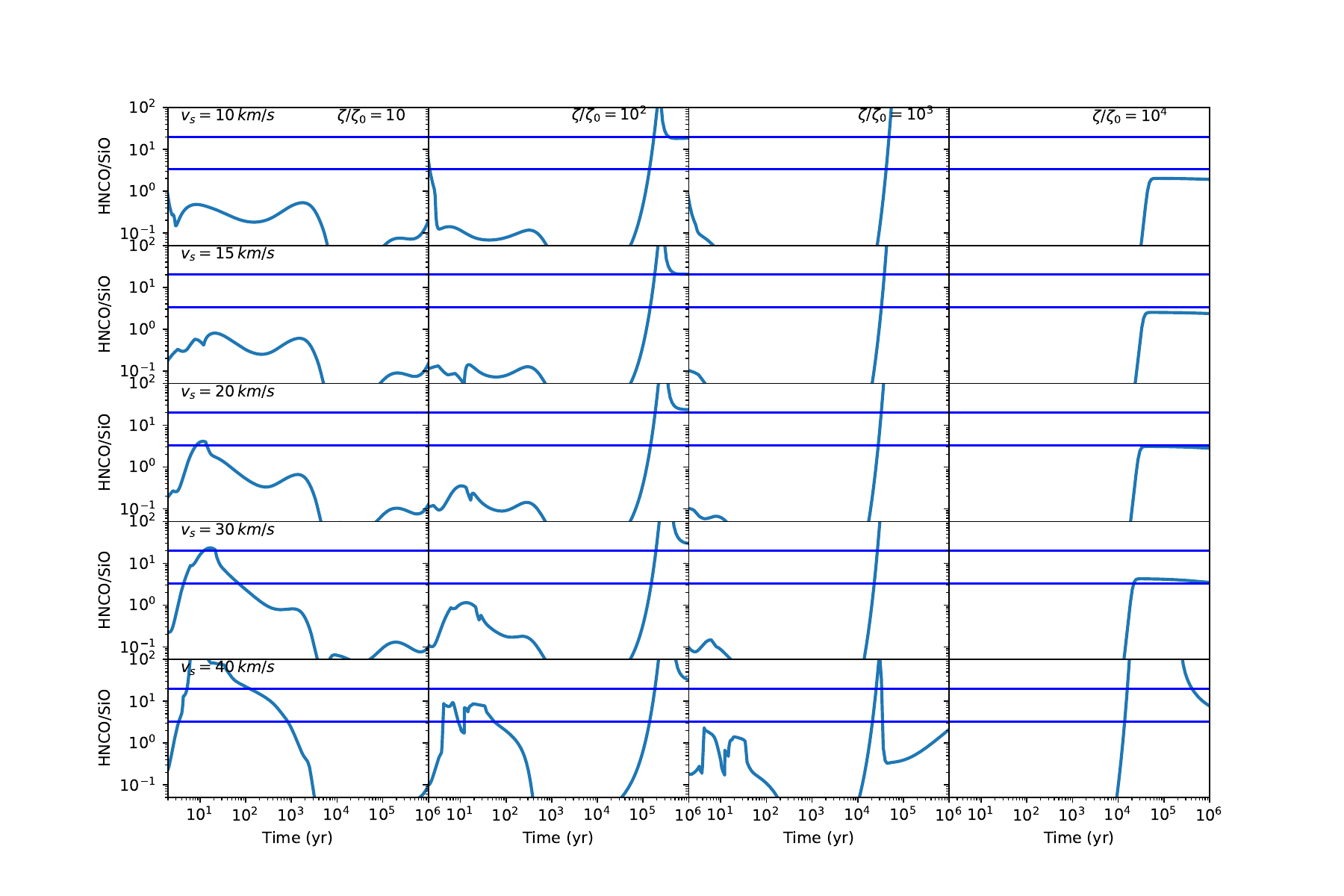}
    \caption{HNCO/SiO abundance ratios for the chemical models presented in Figure \ref{modelos_quimicos}. The blue horizontal lines indicate the range of HNCO/SiO ratios (3.3-20) derived from our observations.}
    \label{modelos_ratio}
\end{figure*}

We derive abundances with respect to H$_2$ of 10$^{-9.7}$-10$^{-7.8}$ and 10$^{-10.5}$-10$^{-8.6}$ for HNCO and SiO, respectively. Here, we compare these abundances with those from UCLCHEM modeling \citep{2025A&A...703A..46D} to investigate the mechanisms that could be playing a role in the production of both molecules in Sgr C. The chemical models used in our study are tailored to CMZ conditions to characterize the chemical signatures of shocked gas, exploring density, temperature, cosmic-ray ionization rate, UV field, and shock parameters. Although the chemical models account for the time-dependent changes in density and temperature during shock propagation, they do not reproduce the complex three-dimensional density structure of molecular clouds.
Figure \ref{modelos_quimicos} shows the modeled abundances of HNCO and SiO obtained for a gas density of 10$^6$ cm$^{-3}$, as estimated for Sgr C (see Section \ref{gasproperties}), the normalized cosmic-ray ionization rate $\zeta/\zeta_0$ values of 10, 10$^2$, 10$^3$ and 10$^4$ with $\zeta_0$ being the canonical Galactic value of 1.31$\times$10$^{-17}$ s$^{-1}$, the FUV interstellar radiation field $G_0$ of 10$^4$ Habing, shock velocities $v_{\rm s}$ of 10, 15, 20, 30 and 40 km s$^{-1}$, and evolutionary timescales of around 10$^6$ years. 
In our analyzed models, a transverse magnetic field strength $B_0$ of 1400 $\mu$G is used. The value of $B_0$ is proportional to the square root of the gas density \citep{2025A&A...703A..46D}, which in our case is $\sim$10$^6$ cm$^{-3}$. 
We indicate the range of the calculated abundances of HNCO and SiO for Sgr C in Figure \ref{modelos_quimicos}, where we see that the modeled SiO abundances reach values that are several orders of magnitude higher than our highest SiO abundance of 10$^{-8.6}$ as we go from the $\zeta/\zeta_0$ value of 10 to 10$^4$ for the five $v_{\rm s}$ values, whereas the modeled abundances of HNCO are consistent with the calculated range of HNCO at different values of $\zeta/\zeta_0$ and $v_{\rm s}$. 
Figure \ref{modelos_ratio} displays the abundance ratio of HNCO/SiO for the same parameters as in Figure \ref{modelos_quimicos}, where the range of HNCO/SiO ratios of 3.3-20 derived in our study (see Section \ref{HNCOoverSiOratio}) is also indicated.
These comparisons show that the calculated abundances and their ratios are better explained simultaneously by models that consider the $v_{\rm s}$ values of 30 and 40 km s$^{-1}$ and the $\zeta/\zeta_0$ value of 10 for evolutionary timescales $\lesssim$10$^3$ years.
The $\zeta$ value of 1.3$\times$10$^{-16}$ s$^{-1}$ derived for Sgr C is consistent with the value required to reproduce the observed HOC$^+$ abundance in Sgr B2 \citep{2020ApJ...895...57A}.
Shock velocities of 30 and 40 km s$^{-1}$ are consistent with the 5-50 km s$^{-1}$ range of internal shock velocities produced by simulations of a cloud-cloud collision in Sgr B2 \citep{2020MNRAS.499.4918A}.
Moreover, we find only minor changes in the predicted abundances as the parameter $G_0$ decreases from 10$^4$ to 10. This was expected because \cite{2025A&A...703A..46D} reported that the FUV radiation field has only a minor influence on the modeled CMZ chemistry under high visual extinction.
Therefore, shocks and cosmic rays may indeed play an important role in the production of HNCO and SiO in Sgr C.

\subsection{Expanding gas structures}\label{shocks}

Here, we discuss the observational evidence in favor of the presence of an expanding molecular gas shell near Sgr C. The lines of $^{13}$CO $J=2$--1, HNCO $4_{0,4}-3_{0,3}$ and SiO $J=2$--1 show emission peaks at high negative velocities (within $-115$ and $-106$ km s$^{-1}$) toward positions 7(S) and 8(S) (see Figures \ref{fig:mol_group1} and \ref{fig:mol_group2}). In addition, the lines of $^{13}$CO $J=1$--0, C$^{18}$O $J=1$--0, $2-1$, CH$_3$CCH $5-4$ and H$^{13}$CO$^+$ $J=1$--0 all reveal emission peaks around $-112$ km s$^{-1}$ toward position 7(S) (see Figures \ref{fig:mol_group1} and \ref{fig:mol_group2}). 
The presence of these high-velocity components supports the possibility that the gas toward positions 7(S) and 8(S) is part of Shell 2 identified by \cite{2014ApJ...783...62T}, which contains gas spanning velocities from $-130$ to $-10$ km s$^{-1}$. They estimated a molecular mass of $6\times10^4\,M_{\odot}$ and a kinetic energy of $7\times10^{50}$ erg for Shell 2. \cite{2014ApJ...783...62T} suggested that the large kinetic energy of Shell 2 could have been supplied by multiple supernovae or hypernovae, highlighting Shell 2 as a possible remnant of past energetic activity in Sgr C.
As mentioned above, $^{13}$CO is the only species in our study that shows a gas component at $-74$ km s$^{-1}$ in position 8(S), toward Shell 2. Multiple supernovae or hypernovae, proposed as possible origins of Shell 2, toward position 8(S) may have created the five velocity components traced by $^{13}$CO, four of which are also traced by HNCO and SiO (see Table \ref{table_hnco}). 
[We note, however, that the broad line width of the $^{13}$CO $J=2$--1 line at $-104$ km s$^{-1}$ at position 8(S) may be due to line overlap with emission from the EMR].
HNCO, SiO, and some of the other molecules studied here show FWHM values $\gtrsim$24 km s$^{-1}$ for the gas component of $-112$ km s$^{-1}$ in position 7(S) (see Tables \ref{table_13co}-\ref{table_hnco}). The high velocities and broad lines of the molecules may indeed be taken as evidence that toward position 7(S) we trace expanding gas at the edge of Shell 2.

Shell 2 in Sgr C shares important similarities with the molecular shells reported by \cite{1999ApJ...519..667M} in Sgr B2 and by \cite{2024A&A...691A..70N} in the M0.8--0.2 cloud, because all shells in the three CMZ regions have shell- or ring-like molecular structures with disturbed kinematics that are interpreted as possible signatures of energetic stellar feedback or explosive events. However, their physical properties differ substantially: the shells of \cite{1999ApJ...519..667M} are relatively small ($\sim$1--2.6 pc), with expansion velocities of $\sim$6--10 km s$^{-1}$, interpreted mainly as wind-blown bubbles from evolved massive stars, whereas Shell 2 is larger ($\sim$10 pc) with a mass of $\sim6\times10^4\,M_{\odot}$. In comparison, the ring of \cite{2024A&A...691A..70N} has an even larger mass of $\sim10^6\,M_{\odot}$, an expansion velocity of $\sim$20 km s$^{-1}$, and a kinetic energy $>$10$^{51}$ erg, leading the authors to propose a hypernova as its most likely origin. Thus, although Shell 2 is less massive than the M0.8--0.2 ring, its high kinetic energy and broad velocity range place it among the most dynamically energetic molecular shell-like structures in the CMZ.

Also, toward position 4(U), where the emission from C$^{18}$O, $^{13}$CO, CH$_3$CCH, H$^{13}$CO$^+$, HNCO, and SiO reaches velocities of about $-100$ km s$^{-1}$, the gas may be shocked in interaction with the expanding \ion{H}{ii} region (see Figures \ref{fig:mol_group1} and \ref{fig:mol_group2}).

We also discuss here the possible enhancement of the abundances of HNCO and SiO toward regions of expanding gas.
The top panel of Figure \ref{histograma} shows that there is no increase in SiO and HNCO abundances at the highest velocities at positions 4(U), 7(S) and 8(S)—in the components that show evidence of expanding gas—compared to the other velocity components of the same position, except for SiO in position 7(S).

\subsection{HNCO/SiO ratio}\label{HNCOoverSiOratio}

\begin{figure*}
	\includegraphics[trim={0.5cm 0 2.5cm 0},width=17cm]{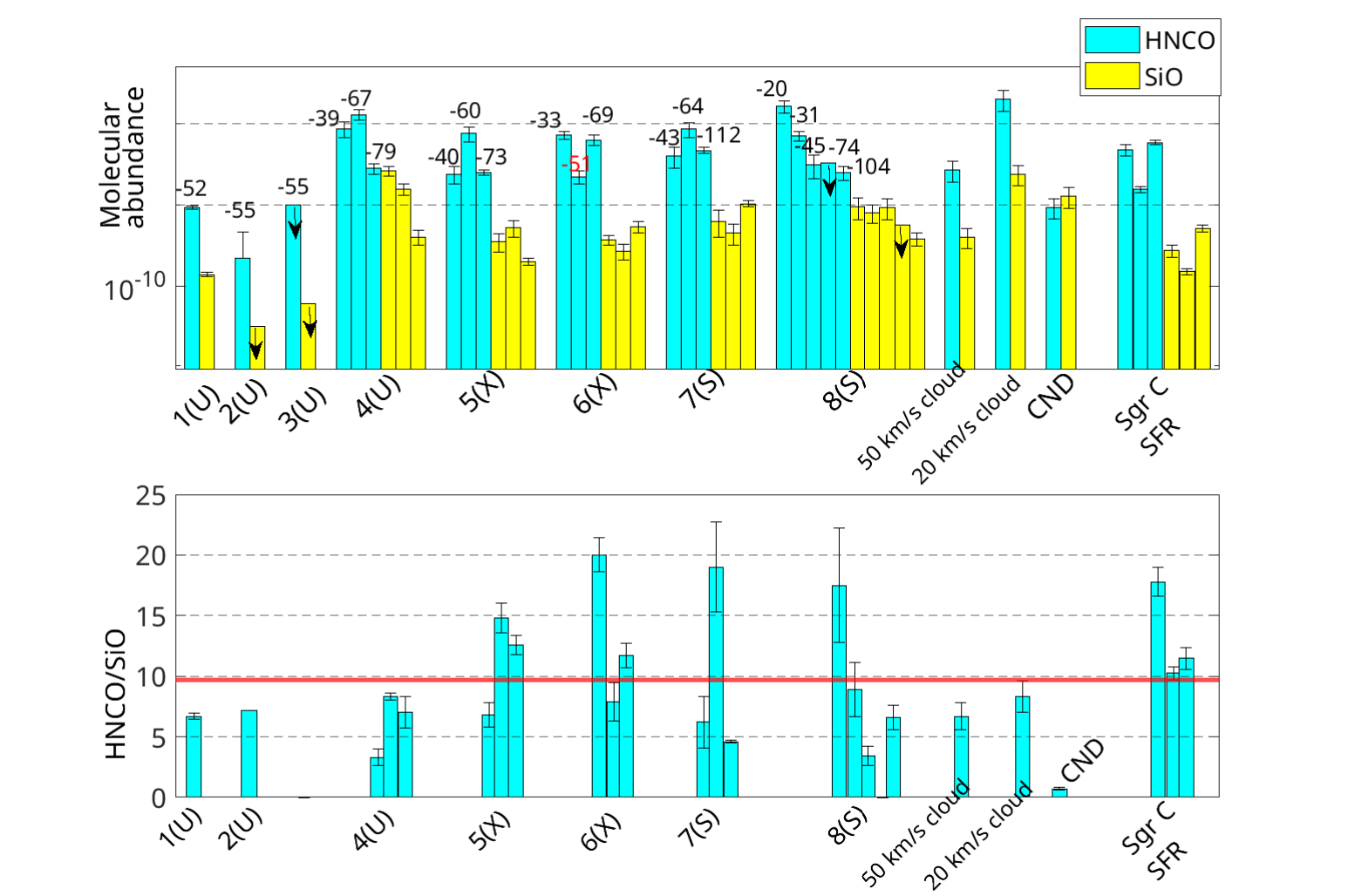}
    \caption{\textbf{Top panel}: abundances of HNCO and SiO for eight positions in Sgr C, as well as for the 50 km s$^{-1}$, the 20 km s$^{-1}$ and the circumnuclear disk (CND) taken from \cite{2011A&A...526A..54A} and for three massive star-forming regions of Sgr C taken from \cite{2021ApJS..253....2H}. There are multiple bars for positions 4(U)-8(S) because more than one velocity component are found. The bars are ordered from left to right corresponding to gas components ranging from low to high velocities indicated on top of the blue bars representing the abundances of HNCO. Upper limits are indicated with arrows on top of bars. \textbf{Bottom panel}: column density ratios of HNCO/SiO derived for the sources indicated in the top panel. The red horizontal line indicates the mean value of 9.7 found for our regions studied in Sgr C.}
    \label{histograma}
\end{figure*}

The bottom panel of Figure \ref{histograma} shows the ratios of HNCO/SiO for the sources shown in the top panel of this figure. The mean value (9.7) of the HNCO/SiO ratio for the eight positions studied in Sgr C is only slightly lower than the mean value of 13.2 derived by \cite{2021ApJS..253....2H} for three massive star-forming regions in Sgr C included in our comparison.
As shown in Figure \ref{histograma}, the HNCO/SiO ratios for two regions of Sgr A \citep{2011A&A...526A..54A}, the 20 km s$^{-1}$ cloud and the 50 km s$^{-1}$ cloud fall within the range of values we estimate for positions 4(U)-8(S).
On the other hand, the HNCO/SiO ratio of 0.7 for the circumnuclear disk (CND) of Sgr A is much lower than those of 6.7 for position 1(U) and >7.2 for position 2(U) in Sgr C. \cite{2011A&A...526A..54A} found that HNCO is strongly dissociated by UV photons in the CND, whereas SiO appeared to be more resistant to UV photons or was produced more efficiently by strong shocks. We do not see those effects in SiO and HNCO simultaneously, because the HNCO abundances are $\gtrsim$7 higher than those of SiO at positions 1(U) and 2(U).

\cite{2021ApJS..253....2H} found that the HNCO/SiO ratio varies with Galactic latitude in the CMZ, which they interpret as evidence for variations in shock strength associated with the dynamics of the CMZ and the x1/x2 orbital structure. Lower HNCO/SiO ratios may correspond to relatively stronger shocks, in which SiO is enhanced more efficiently, whereas higher ratios may be associated with weaker shocks \citep{2021ApJS..253....2H}. 
Our mean HNCO/SiO ratio of 9.7 lies between the mean values of 6.7 and 17.1 derived by \cite{2021ApJS..253....2H} for massive star-forming regions in Sgr A and Sgr B2, respectively. This could suggest that the shocks that affect Sgr C have intermediate strengths compared with those in Sgr A and Sgr B2. 
The models in Figure \ref{modelos_ratio} show a trend contrary to what was mentioned in \cite{2021ApJS..253....2H}, the HNCO/SiO ratio increases as the shock velocity increases from 10 km s$^{-1}$ to 40 km s$^{-1}$ for $\zeta/\zeta_0$ of 10.

\subsection{X-rays in Sgr C}\label{XraysSgrC}

As mentioned above, we find $\zeta_{\rm X}$ values ranging from 10$^{-18.6}$ s$^{-1}$ to 10$^{-17.2}$ s$^{-1}$ for positions 1(U)-6(X) when considering the case in which X-rays affect all the gas components in positions 4(U)-6(X). The maximum value, 10$^{-17.2}$ s$^{-1}$, is found for position 3(U), which is a factor of 20 lower than the $\zeta$ value of 1.3$\times$10$^{-16}$ s$^{-1}$ derived in Section \ref{Chemistry} - implying that gas heating by X-rays is much less important than that due to cosmic rays. 
This conclusion is based on the consideration that the effects of X-rays on molecular gas are similar to those of cosmic rays \citep{2015A&A...584A.102H}.
However, higher values of $\zeta_{\rm X}$, ranging from 10$^{-17.0}$ s$^{-1}$ to 10$^{-16.7}$ s$^{-1}$, are found for some gas components of positions 5(X) and 6(X) when considering the case where only one gas component is exposed to X-rays. These high values are only a factor of 7-13 lower than the $\zeta$ value of 1.3$\times$10$^{-16}$ s$^{-1}$. In this second case, X-rays will have a greater impact on gas heating for gas components with values of $\zeta_{\rm X}$ >10$^{-17.0}$ s$^{-1}$.

Next, we discuss the possible impact of X-rays on chemistry using the HCO$^+$/HOC$^+$ ratio, which could be a valuable chemical probe \citep{2007A&A...461..793M}. We calculate a HCO$^+$/HOC$^+$ ratio of 200$\pm$30 for the $\sim$-73 km s$^{-1}$ gas component at position 5(X).
The column densities of HCO$^+$ are derived from those of H$^{13}$CO$^+$ as in Section \ref{HOCpandHCO}. 
HOC$^+$ emission is detected only in the -73 km s$^{-1}$ component at position 5(X), possibly because this component has the highest C$^{18}$O column density among all the positions and velocity components studied in Sgr C and is exposed to X-rays.
The gas component of -73 km s$^{-1}$ of position 5(X) has the $\zeta_{\rm X}$ of 10$^{-17.6}$ s$^{-1}$, a factor of 52 lower than the $\zeta$ value of 1.3$\times$10$^{-16}$ s$^{-1}$, suggesting negligible effects of X-rays than cosmic rays at this gas component.
Our HCO$^+$/HOC$^+$ ratio is much higher than those predicted for XDR, 1-10 for H$_{\rm 2}$ column densities of $\sim$10$^{22}$ cm$^{-2}$ \citep{2007A&A...461..793M}, indicating negligible effects of X-rays on the chemistry of HOC$^+$ and H$^{13}$CO$^+$ for this gas component.

\subsection{Gas ionized/removed by UV radiation}\label{Discussion3}

As mentioned above, positions 2(U) and 3(U) were observed toward the Sgr C \ion{H}{ii} region. We derive an abundance only for HNCO in position 2(U), whereas for HOC$^+$, HCO, CH$_3$CCH, H$^{13}$CO$^+$, and SiO only a limit is shown in Table \ref{abundances} due to their undetected emission in this region. This is likely because the molecular gas has been removed by expanding gas and/or ionized by UV photons from a massive star of spectral type O5 (see Section \ref{ionized_H2}), as proposed by \cite{1995ApJS...98..259L}. 

The removal or destruction of molecular gas by the Sgr C \ion{H}{ii} region and its ionizing stars is also observed at position 3(U) with the highest electron density between the four regions with a component of diffuse ionized gas studied in our work. We only detect the emission from $^{13}$CO in position 3(U). We see here clearly the feedback effects of the star formation on the molecular material associated with Sgr C. In fact, we found the lowest abundances of the molecules studied here at positions 1(U)–3(U).

The diffuse ionized gas shows velocities from -64 to -69 km s$^{-1}$ in positions 1(U)-4(U)(see Table \ref{tab:RRL_parameters}), consistent with the velocities shown by the CO isotopologues and other molecules in these four positions. The analysis of chemical models in Section \ref{Chemistry} shows that UV photons do not significantly affect gas with densities of $\sim$10$^6$ cm$^{-3}$, which may explain the high abundances of HNCO and SiO observed at a gas velocity of -67 km s$^{-1}$ at position 4(U).

\section{Conclusions}\label{Conclusion}

We used data observed with the IRAM 30-meter and APEX telescopes toward the Sgr C region of the Galactic Center to study the physical conditions and drivers of the gas heating in eight selected positions. Ancillary data from the XMM-Newton telescope were also used in our study. The main results of our study are as follows:

\begin{enumerate}
    \item Assuming LTE conditions, we studied the column density of eight molecules ($^{13}$CO, C$^{18}$O, HOC$^+$, HCO, CH$_3$CCH, H$^{13}$CO$^+$, HNCO, and SiO) for the eight regions in Sgr C. We derived the excitation temperatures only for a subset of these molecules.
    Fitting the integrated line intensities of CO isotopologues and SiO with the non-LTE code RADEX, we derived the mean H$_2$ density of 10$^6$ cm$^{-3}$ for four positions in Sgr C. Analyzing the lines of CH$_3$CCH $J=5$--4, we determined gas temperatures of $\sim$40-70 K for three of the eight positions studied in Sgr C.
    
    \item A ZAMS star of spectral type O5 is responsible for powering the Sgr C \ion{H}{ii} region, corroborating the results by \cite{1995ApJS...98..259L}. Another ZAMS star O9.5 is powering a nearby \ion{H}{ii} region toward one position labeled 4(U), where there is evidence of expanding gas as probed by broad molecular lines and high negative velocities.
    
    \item We detected the emission of the 6.4 keV Fe K$\alpha$ line toward four of the positions studied in Sgr C, with the highest fluxes of the X-ray line for two regions labeled as positions 5(X) and 6(X). 
    We found that X-rays would play a minimal role in gas heating when all velocity components in the multi-component regions of Sgr C are exposed to X-rays from Sgr~A*. Conversely, X-rays would have a greater impact on gas heating and/or chemistry—particularly when considering the scenario where X-rays affect only a single gas component of regions with multiple gas components, but much lower than that due to cosmic rays.

    \item We found evidence that the HOC$^+$(1--0) and HCO(1$_{0,1}$--0$_{0,0}$) lines in Sgr C mainly trace the total gas column density.
    We also found evidence that UV photons and a high total column density are needed for HCO production. We found a HCO$^+$/HCO ratio of 16$\pm$2 for a position labeled 1(U), where evidence of recent star formation has been found \citep{2019ApJ...872..171L}. Our HCO$^+$/HCO ratio is much higher than those of 1.1-2.4 for Galactic PDRs \citep{2009A&A...494..977G,2001A&A...372..291S}, supporting the scenario that the gas in this position is not as affected by UV radiation as in PDRs.

    \item The detection of emission only from the high-column density molecules ($^{13}$CO, C$^{18}$O and HNCO) toward two positions labeled 2(U) and 3(U) confirms the feedback effects of the Sgr C \ion{H}{ii} region and its powering star in ionizing and/or removing the molecular gas from that region in Sgr C. In fact, the lowest abundances of HNCO and SiO are found in the Sgr C \ion{H}{ii} region (positions 1(U)-3(U)).

    \item The observed abundances of HNCO (10$^{-9.7}$-10$^{-7.8}$) and SiO (10$^{-10.5}$-10$^{-8.6}$), as well as the HNCO/SiO ratios within 3.3-20, in the eight studied regions are consistent with those of chemical models \citep{2025A&A...703A..46D} that mimic the effects of 30 km s$^{-1}$ and 40 km s$^{-1}$ shocks, the cosmic-ray ionization rate $\zeta$ of 1.3$\times$10$^{-6}$ s$^{-1}$ on evolutionary timescales $\lesssim$10$^3$ years. 
    We did not find a clear trend of SiO and HNCO abundances increasing in the highest velocities associated with the expanding gas toward two regions of Sgr C, labeled as positions 7(S) and 8(S).

    \item We found a mean HNCO/SiO ratio of 9.7, which is slightly lower than the mean value of 13.2 previously found for three massive star-forming regions in Sgr C \citep{2021ApJS..253....2H}. The chemical models analyzed in our study showed that the HNCO/SiO ratio increases as the shock velocity increases from 10 km s$^{-1}$ to 40 km s$^{-1}$ for the cosmic-ray ionization rate $\zeta$ of 1.3$\times$10$^{-16}$ s$^{-1}$.
\end{enumerate}


\begin{acknowledgements}
This work is based on observations obtained under project number 055-21 with the IRAM 30-meter telescope. IRAM is supported by INSU/CNRS (France), MPG (Germany) and IGN (Spain).
This publication is based on data acquired with the Atacama Pathfinder Experiment (APEX).
APEX is a collaboration between the Max-Planck-Institut fur Radioastronomie, the European Southern Observatory, and the Onsala Space Observatory. This research is also based on observations obtained with XMM-Newton, an ESA science mission with instruments and contributions directly funded by ESA Member States and NASA. 
V.M.R. acknowledges support from the grant PID2022-136814NB-I00 by the Spanish Ministry of Science, Innovation and Universities/State Agency of Research MICIU/AEI/10.13039/501100011033 and by ERDF, UE; the grant RYC2020-029387-I funded by MICIU/AEI/10.13039/501100011033 and by "ESF, Investing in your future", and from the Consejo Superior de Investigaciones Cient{\'i}ficas (CSIC) and the Centro de Astrobiolog{\'i}a (CAB) through the project 20225AT015 (Proyectos intramurales especiales del CSIC); and from the grant CNS2023-144464 funded by MICIU/AEI/10.13039/501100011033 and by “European Union NextGenerationEU/PRTR”.
D.R. acknowledges the financial support of DIDULS/ULS, through the project PAAI 2023. The authors thank the anonymous referee for their helpful comments that improved the quality of the manuscript. We acknowledge the use of the high-performance computing facilities of the Ecuadorian Corporation for the Development of Research and Academia (CEDIA), where part of the computational analysis presented in this work was performed.
\end{acknowledgements}

\bibliographystyle{aa}
\bibliography{example}

\begin{appendix} 

\section{Emission detections}

Table \ref{detections} presents the emission detection for our eight molecular species.

\begin{table*}
\centering
\caption{Molecular detection toward eight selected regions of Sgr C.}
\label{detections}
\begin{tabular}{cccccccccc}
\hline
Pos. & $V_{\rm LSR}$\tablefootmark{a} &  $^{13}$CO\tablefootmark{b}  & C$^{18}$O\tablefootmark{b} & HOC$^+$ & HCO & CH$_3$CCH & H$^{13}$CO$^+$ & HNCO & SiO\\
     & km s$^{-1}$ &  &  &  &  &  &  &  &  \\
\hline
1(U)  & -52 & yes & yes & no & yes &yes & yes & yes & yes \\
\hline
2(U)  & -55 & yes & yes & no & no &no & no & yes & no \\
\hline
3(U)  & -55 & yes & no & no &  no & no & no & no & no \\
\hline
4(U) & -39 & yes & no  & no & no & no & yes & yes & yes \\
     & -67 & yes & yes & no & no & yes & yes & yes & yes \\
     & -79 & yes & yes & no & no & no & yes & yes & yes \\
\hline
5(X)  & -40 & yes & yes & no  & no & no & yes & yes & yes \\
      & -60 & yes & yes & no  & no & yes & yes & yes & yes \\
      & -73 & yes & yes & yes & no & yes & yes & yes & yes \\
\hline
6(X) & -33 & yes & yes & no & no & yes & yes & yes & yes \\
     & -51 & yes & yes & no & no & no & yes & yes & yes \\
     & -69 & yes & yes & no & no & yes & yes & yes & yes \\
\hline
7(S) & -43 & yes & yes & no & no & no & yes & yes & yes \\
     & -64 & yes & yes & no & no & no &yes  & yes & yes \\
     & -112& yes & yes & no & no & yes&yes  & yes & yes \\
\hline
8(S) & -20& yes & no & no & no & no & yes & yes & yes \\
     & -31& yes & no & no & no & no & yes & yes & yes \\
     & -45& yes & no & no & no & no & no & yes & yes \\
     & -74& yes & no & no & no & no & no & no & no \\
     & -104& yes & no & no & no &no & no & yes & yes \\
\hline
\end{tabular}
\tablefoot{In some cases the molecular emission is detected from one transition, whereas in other cases it is detected from two transitions (see Tables \ref{table_13co}-\ref{table_hnco}).
\tablefoottext{a}{The $V_{\rm LSR}$ value corresponds to that of $^{13}$CO except in position 1(U), in such a case the velocity corresponds to that of C$^{18}$O (see Table \ref{table_13co}).}
\tablefoottext{b}{Only the $^{13}$CO $J=2$--1 and C$^{18}$O $J=2$--1 spectra were available for checking the emission detection in positions 3(U), 6(X), and 8(S).}}
\end{table*}

\section{Abundances of our target molecules}

Table \ref{abundances} presents the abundances for our eight molecular species.

\begin{table*}
\centering
\caption{Molecular abundances for eight selected regions of Sgr C.}
\label{abundances}
\begin{tabular}{cccccccc}
\hline
Pos. & $V_{\rm LSR}$\tablefootmark{a} & HOC$^+$ & HCO & CH$_3$CCH & H$^{13}$CO$^+$ & HNCO & SiO \\
     & km s$^{-1}$ & $\times$10$^{-11}$ & $\times$10$^{-9}$ & $\times$10$^{-8}$ & $\times$10$^{-10}$ & $\times$10$^{-9}$ & $\times$10$^{-10}$  \\
\hline
1(U)  & -52 & <0.2 &  0.07$\pm$0.01 & 0.3$\pm$0.02 & 0.6$\pm$0.04 & 0.9$\pm$0.05 & 1.4$\pm$0.08 \\
\hline
2(U)  & -55 & <1.3 & <0.4 & <0.2 & <0.2 & 0.2$\pm$0.2 & <0.3 \\
\hline
3(U)  & -55 & <3.5 & <0.8 & <0.5 & <0.3 & <1.0 & <0.6 \\
\hline
4(U)  & -39 & <21.0       & <5.4 & <4.1 &  1.7$\pm$0.7  &   8.7$\pm$1.9 &  26.2$\pm$3.8 \\
      & -67 & <2.6 & <0.7 &        0.9$\pm$0.5 &  1.8$\pm$0.4  &  13.0$\pm$2.0 &  15.6$\pm$2.4 \\
      & -79 & <3.3 & <0.9 &        <0.6 &         1.3$\pm$0.6  &   2.8$\pm$0.4 &   4.0$\pm$0.8 \\
\hline
5(X) & -40 & <4.9 & <1.3 &        <0.5  & 1.2$\pm$0.5 & 2.4$\pm$0.6 & 3.5$\pm$0.9  \\
     & -60 & <2.6 & <0.7 &        1.4$\pm$0.7  & 2.0$\pm$0.5 & 7.6$\pm$1.6 & 5.2$\pm$1.2 \\
     & -73 & 0.9$\pm$0.2 & <0.2 & 0.7$\pm$0.2  & 0.9$\pm$0.1 & 2.5$\pm$0.2 & 2.0$\pm$0.2 \\
\hline
6(X) & -33 & <4.7 & <1.3 &  2.8$\pm$1.1 & 2.0$\pm$0.3 & 7.3$\pm$0.8 & 3.7$\pm$0.5  \\
     & -51 & <6.3 & <1.8 &  <1.0 & 1.3$\pm$0.3 & 2.2$\pm$0.4 & 2.7$\pm$0.6 \\
     & -69 & <4.9 & <1.4 &  1.3$\pm$0.3 & 2.3$\pm$0.3 & 6.3$\pm$0.9 & 5.4$\pm$0.9 \\
\hline
7(S) & -43 & <11.5 & <2.8 & <1.8 & 1.3$\pm$0.4 &  4.0$\pm$1.2 & 6.3$\pm$2.3 \\
     & -64 & <5.9 &  <1.5 & <0.9 & 1.8$\pm$0.4 &  8.6$\pm$1.8 & 4.5$\pm$1.3 \\
     & -112& <1.9 &  <0.5 & 0.3$\pm$0.1 & 1.3$\pm$0.1 &  4.7$\pm$0.4 & 10.3$\pm$0.9 \\
\hline
8(S) & -20& <18.4 &  <4.3 & <2.2 & 2.2$\pm$0.5 & 16.5$\pm$2.8 & 9.4$\pm$2.8  \\
     & -31& <14.1  & <3.3 & <1.7 & 2.1$\pm$0.4 &  7.1$\pm$1.0 & 7.9$\pm$2.0  \\
     & -45& <29.9 &  <7.0 & <3.6 &      <2.7   &  3.1$\pm$1.0 & 9.2$\pm$2.6  \\
     & -74& <29.9 &  <7.0 & <3.6 &      <2.7   &  <3.3 & <5.7  \\
     & -104&<12.8 &  <2.8 & <1.4  &     <1.1   &  2.5$\pm$0.5 & 3.8$\pm$0.7 \\
\hline
\end{tabular}
\tablefoot{In some cases, $3\sigma$ upper limit to the molecular abundance is given. The abundances are relative to the $H_{\rm 2}$ column density (given in Table \ref{table_13co}) derived from $^{13}$CO for position 3(U) and position 8(S) (where the $J=1$--0 transition of C$^{18}$O was not observed), as well as for the gas component of -39 km s$^{-1}$ for position 4(U) (where the emission of C$^{18}$O was not detected), and from C$^{18}$O for the other positions.
\tablefoottext{a}{The $V_{\rm LSR}$ value corresponds to that of $^{13}$CO except in position 1(U), in such a case the velocity corresponds to that of C$^{18}$O (see Table \ref{table_13co}).}}
\end{table*}

\section{HOC$^+$ and HCO spectra for the eight selected positions in Sgr C}

\begin{figure*}
\centering
	\includegraphics[width=15cm]{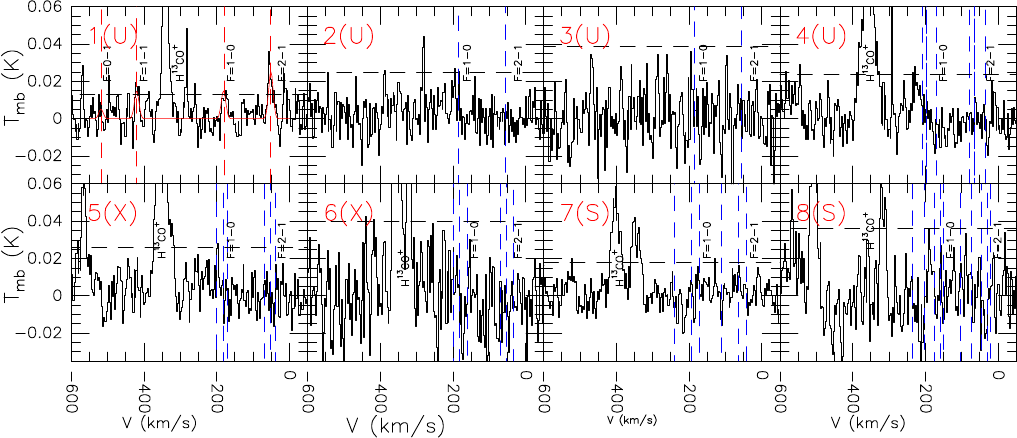}
    \caption{Spectra covering the velocities of the four hyperfine transitions 1$_{01}$-0$_{00}$ $F=2$-1, 1-0, 1-1, and 0-1 (labeled in the panel of position 1(U), whereas for the other panels, only the two most intense transitions are labeled, i.e. $F=2$-1 and 1-0) of HCO for the eight positions studied in Sgr C. The positions are labeled on the left-top corner of each panel. The LTE best fits to the HCO lines and the LSR velocities obtained with \textsc{MADCUBA} are shown with red and dashed-red lines, respectively, in position 1(U) (see Section \ref{HOCp_mol}). The dashed-blue vertical lines in positions 2(U)-8(S) indicate the velocities at which the emission from the two most intense transitions of HCO studied here is expected, but not detected. The horizontal dashed line indicates $3\sigma$ in each panel.}\label{hcofour}
\end{figure*}

\begin{figure*}
\centering
	\includegraphics[width=15cm]{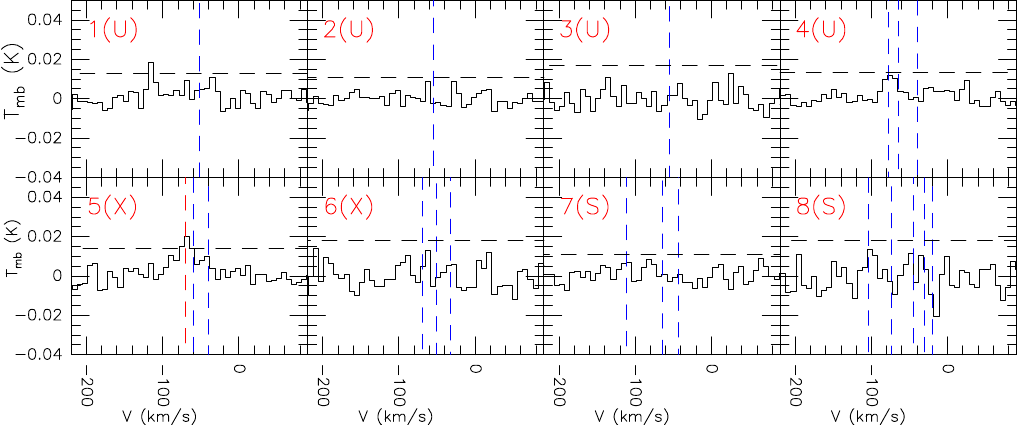}
    \caption{HOC$^+$ $J=1$--0 spectrum for eight positions studied in Sgr C, which was obtained by combining data from the FTS and WILMA backends of the IRAM 30-meter telescope. The positions are labeled on the left-top corner of each panel. The emission from HOC$^+$ $J=1$--0 is only detected in position 5(X) (see Section \ref{HOCp_mol}). The dashed-red line in position 5(X) indicates the LSR velocity of the detected emission obtained with \textsc{MADCUBA}. The blue-dashed lines in all the positions represent velocities of gas components shown by C$^{18}$O in position 1(U) and $^{13}$CO in the other positions where the HOC$^+$ $J=1$--0 emission is not detected. $3\sigma$ noise level for each position is indicated with the dashed horizontal line, which ranges from $\sim$15 mK to $\sim$20 mK.}\label{hocpftswilma}
\end{figure*}

Figure \ref{hcofour} presents the spectra of the four transitions ($F=2$-1, 1-0, 1-1, and 0-1) of HCO for our eight selected positions in Sgr C. Figure \ref{hocpftswilma} displays the spectra of HOC$^+$ $J=1$--0 obtained by combining data from the FTS and WILMA backends of the IRAM 30-m telescope.

\section{Likelihood distributions}

\begin{figure*}
\includegraphics[width=18cm]{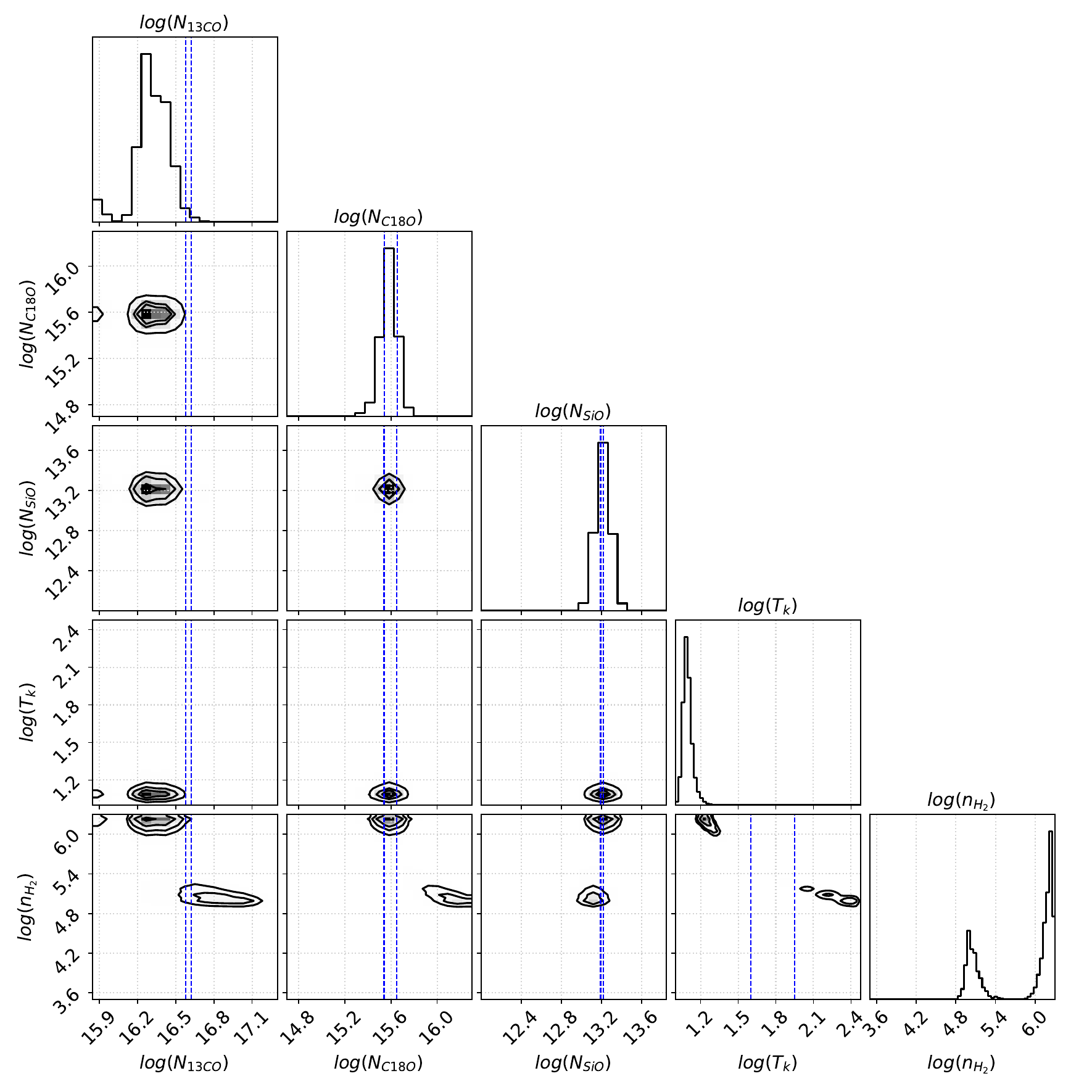}
\caption{1D and 2D likelihood distributions of five parameters predicted by RADEX for the -67 km s$^{-1}$ component in position 4(U). The blue dashed vertical lines in the plot of $\log(T_{\rm k})$ versus $\log(n_{\rm H_2})$ indicate the range of $T_{\rm k}$ values calculated using CH$_3$CCH (see Table \ref{table_ch3cch}). 
The vertical dash lines in the other panels show the molecular column densities derived in LTE for $^{13}$CO (first column), C$^{18}$O (second column) and SiO (third column) (see Tables \ref{table_13co} and \ref{table_hnco}).}\label{cornerplot_pos4_comp2}
\end{figure*}

\begin{figure*}
\includegraphics[width=18cm]{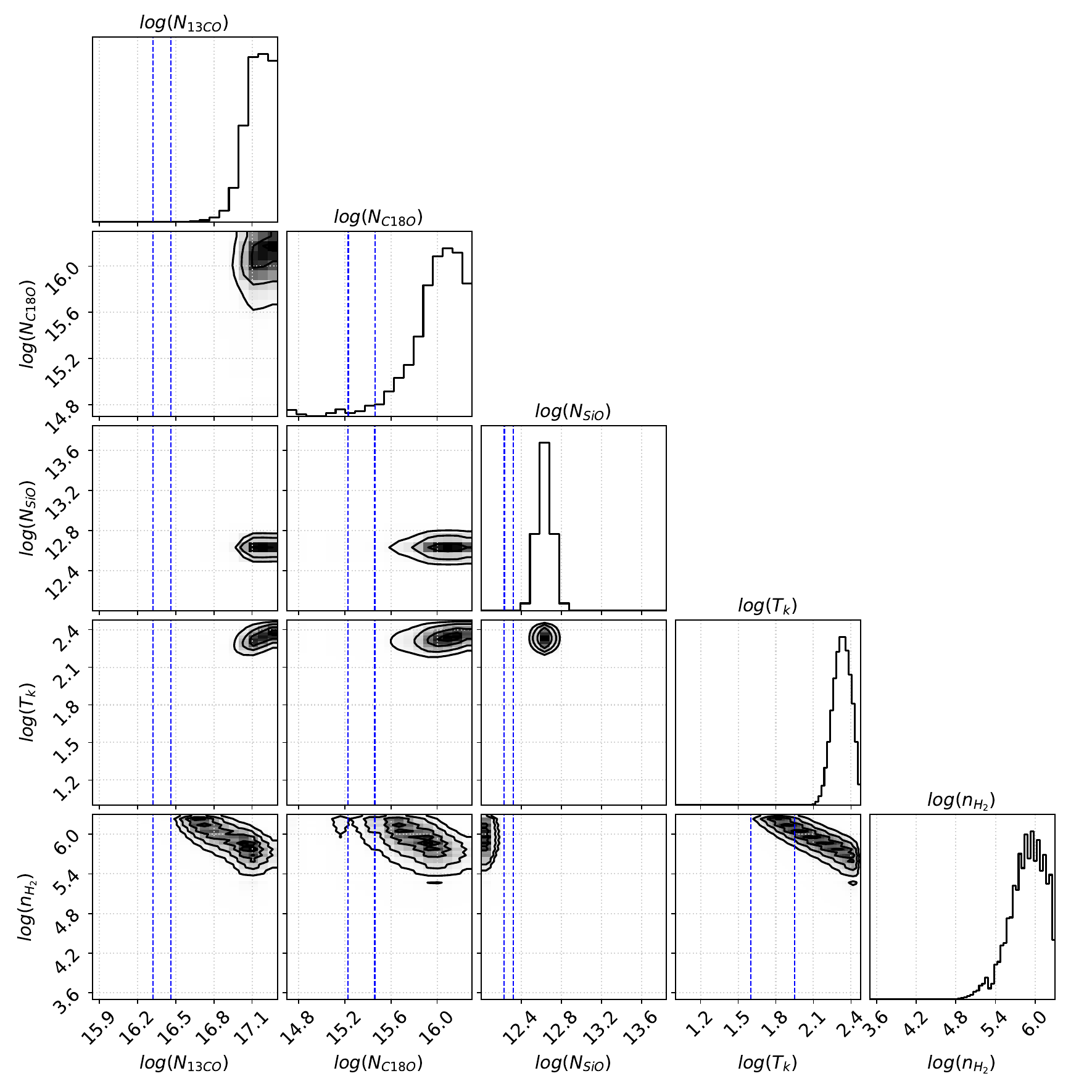}
\caption{1D and 2D likelihood distributions of five parameters predicted by RADEX for the -40 km s$^{-1}$ component in position 5(X). The vertical dashed-blue lines in the plot of $\log(T_{\rm k})$ versus $\log(n_{\rm H_2})$ indicate the range of $T_{\rm k}$ values calculated using CH$_3$CCH (see Table \ref{table_ch3cch}). The vertical dash lines in the other panels show the molecular column densities derived in LTE for $^{13}$CO (first column), C$^{18}$O (second column) and SiO (third column) (see Tables \ref{table_13co} and \ref{table_hnco}).}\label{cornerplot_pos5_comp1}
\end{figure*}

\begin{figure*}
\includegraphics[width=18cm]{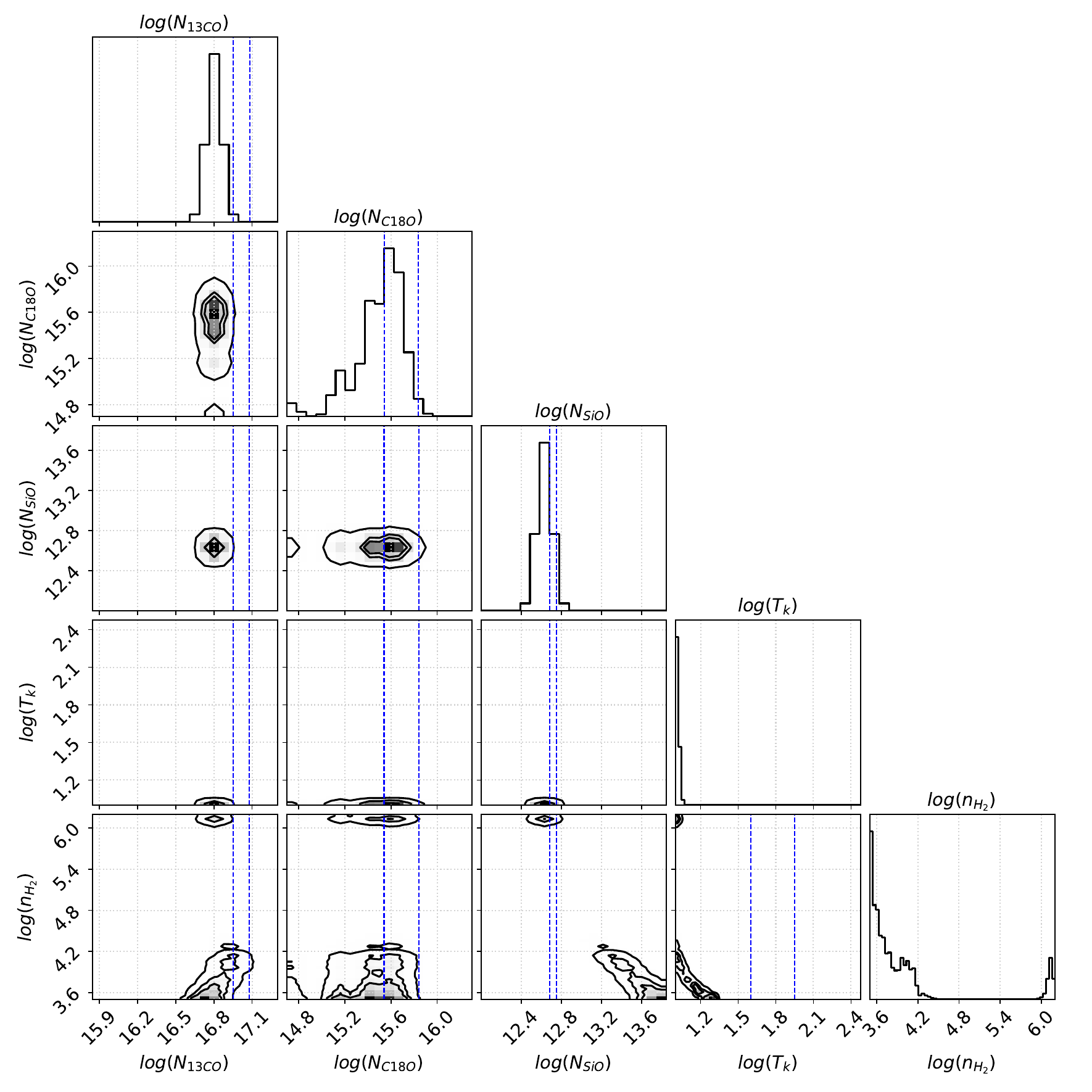}
\caption{1D and 2D likelihood distributions of five parameters predicted by RADEX for the -60 km s$^{-1}$ component in position 5(X). The blue dashed vertical lines in the plot of $\log(T_{\rm k})$ versus $\log(n_{\rm H_2})$ indicate the range of $T_{\rm k}$ values calculated using CH$_3$CCH (see Table \ref{table_ch3cch}). 
The vertical dash lines in the other panels show the molecular column densities derived in LTE for $^{13}$CO (first column), C$^{18}$O (second column) and SiO (third column) (see Tables \ref{table_13co} and \ref{table_hnco}).}\label{cornerplot_pos5_comp2}
\end{figure*}

\begin{figure*}
\includegraphics[width=18cm]{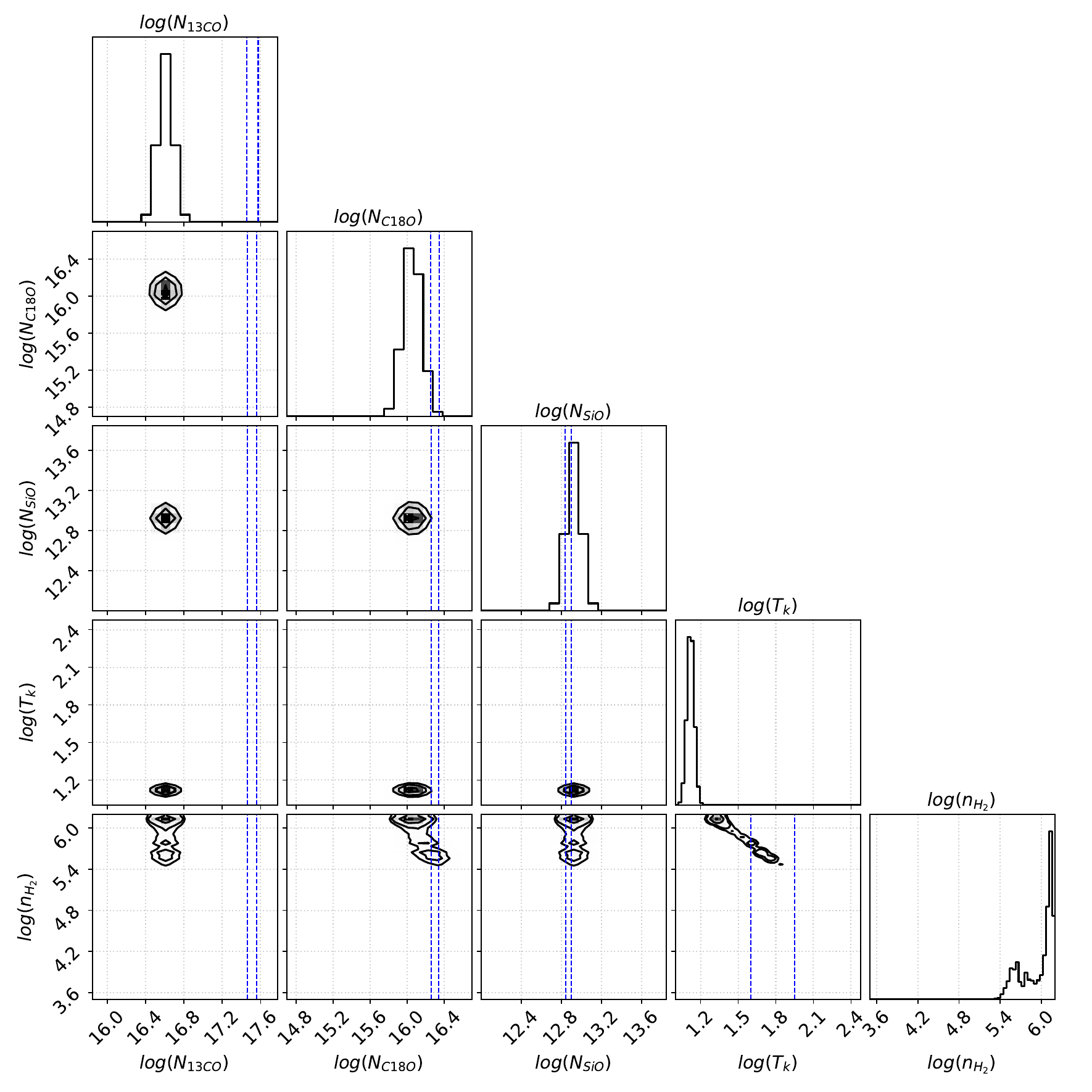}
\caption{1D and 2D likelihood distributions of five parameters predicted by RADEX for the -73 km s$^{-1}$ component in position 5(X). The blue dashed vertical lines in the plot of $\log(T_{\rm k})$ versus $\log(n_{\rm H_2})$ indicate the range of $T_{\rm k}$ values calculated using CH$_3$CCH (see Table \ref{table_ch3cch}). 
The vertical dash lines in the other panels show the molecular column densities derived in LTE for $^{13}$CO (first column), C$^{18}$O (second column) and SiO (third column) (see Tables \ref{table_13co} and \ref{table_hnco}).}\label{cornerplot_pos5_comp3}
\end{figure*}

\begin{figure*}
\includegraphics[width=18cm]{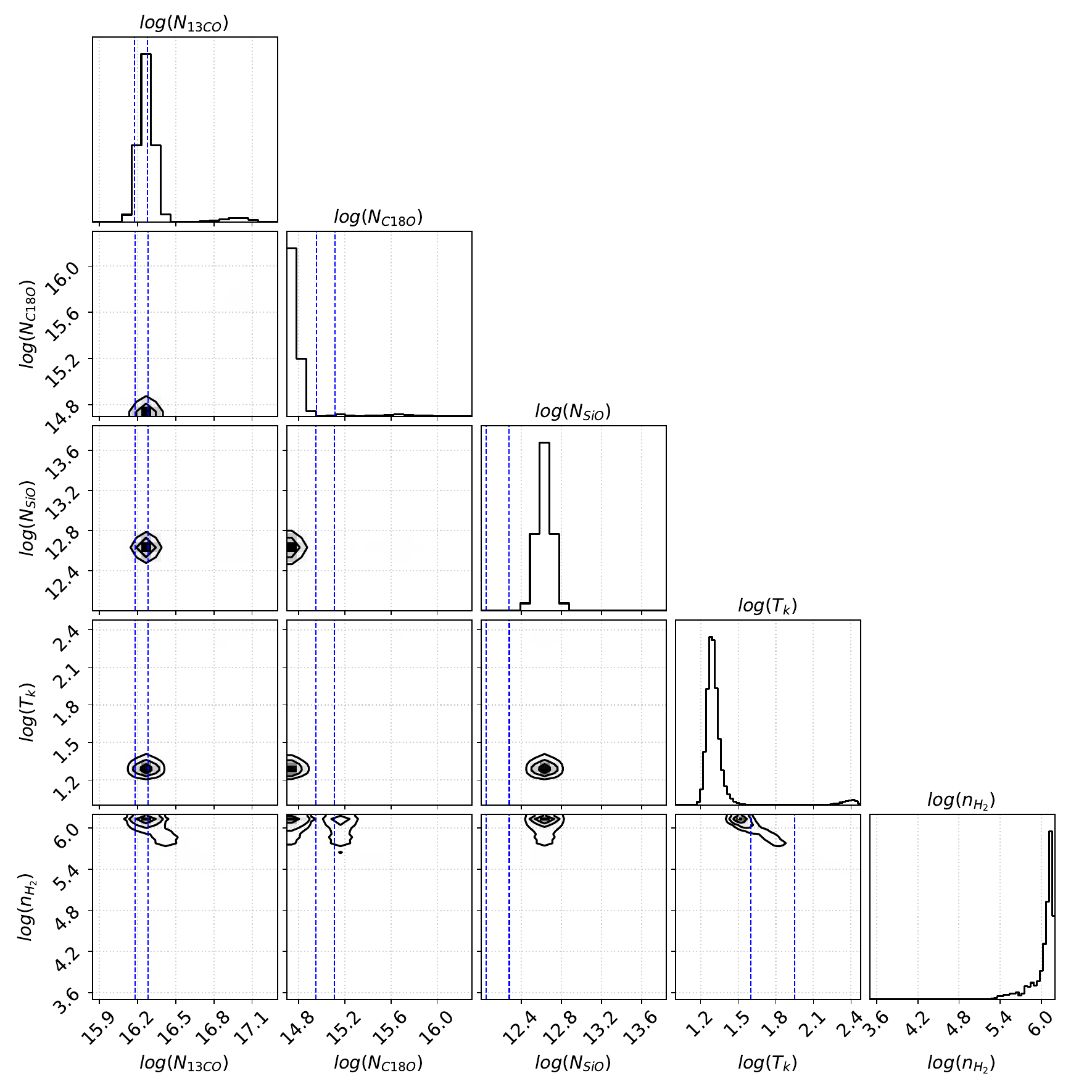}
\caption{1D and 2D likelihood distributions of five parameters predicted by RADEX for the -43 km s$^{-1}$ component in position 7(S). The blue dashed vertical lines in the plot of $\log(T_{\rm k})$ versus $\log(n_{\rm H_2})$ indicate the range of $T_{\rm k}$ values calculated using CH$_3$CCH (see Table \ref{table_ch3cch}). 
The vertical dash lines in the other panels show the molecular column densities derived in LTE for $^{13}$CO (first column), C$^{18}$O (second column) and SiO (third column) (see Tables \ref{table_13co} and \ref{table_hnco}).}\label{cornerplot_pos7_comp1}
\end{figure*}

\begin{figure*}
\includegraphics[width=18cm]{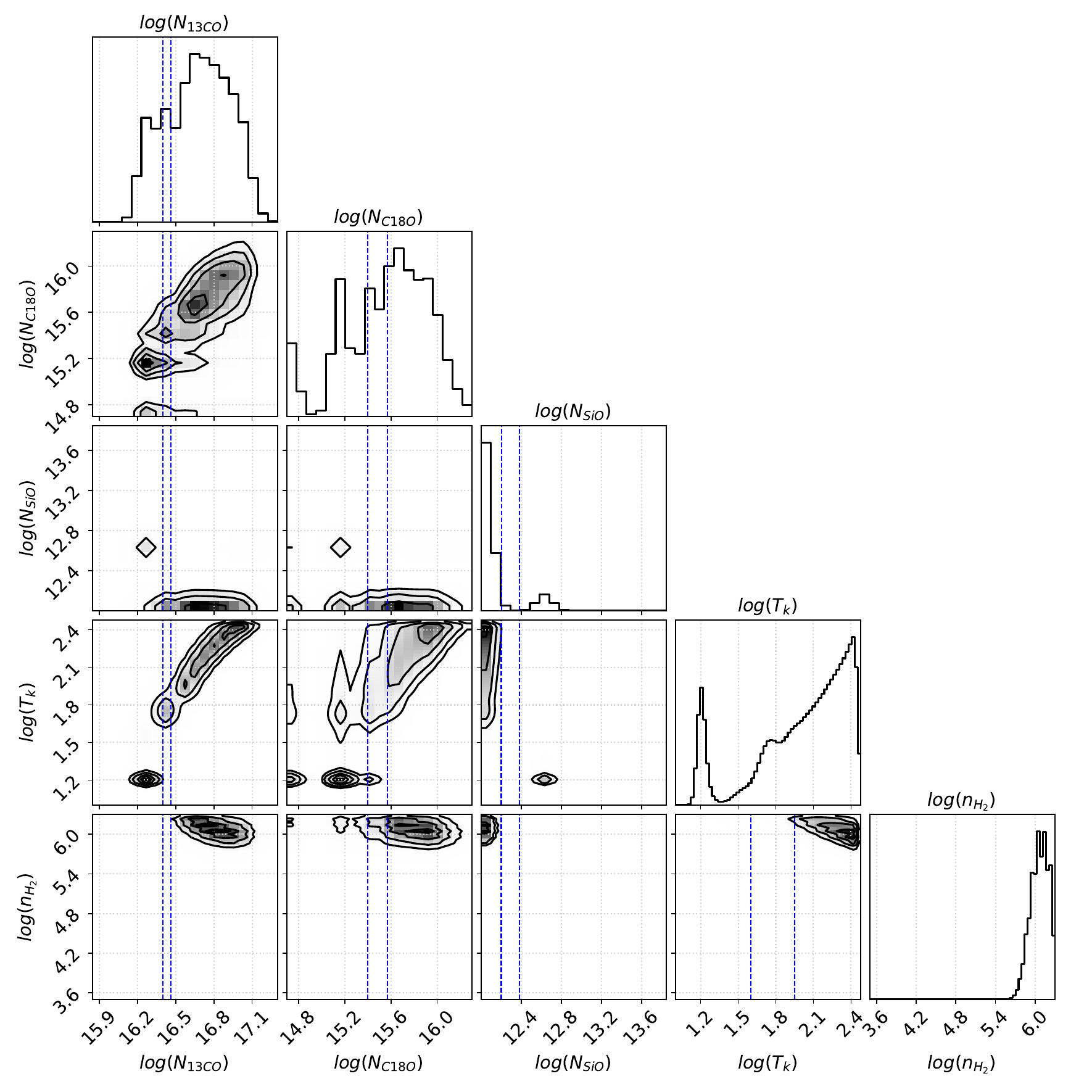}
\caption{1D and 2D likelihood distributions of five parameters predicted by RADEX for the -64 km s$^{-1}$ component in position 7(S). The blue dashed vertical lines in the plot of $\log(T_{\rm k})$ versus $\log(n_{\rm H_2})$ indicate the range of $T_{\rm k}$ values calculated using CH$_3$CCH (see Table \ref{table_ch3cch}). 
The vertical dash lines in the other panels show the molecular column densities derived in LTE for $^{13}$CO (first column), C$^{18}$O (second column) and SiO (third column) (see Tables \ref{table_13co} and \ref{table_hnco}).}\label{cornerplot_pos7_comp2}
\end{figure*}

\begin{figure*}
\includegraphics[width=18cm]{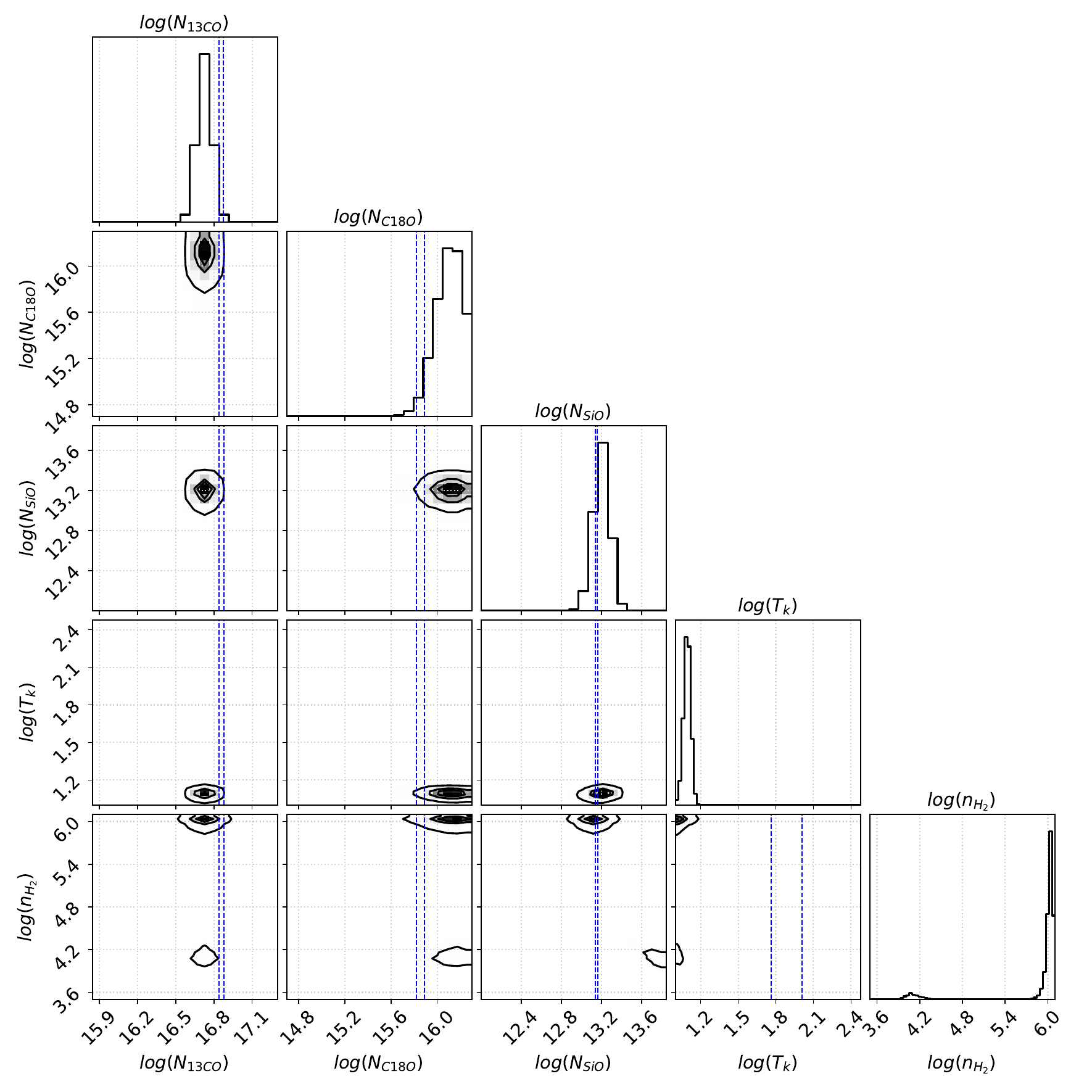}
\caption{1D and 2D likelihood distributions of five parameters predicted by RADEX for the -112 km s$^{-1}$ component in position 7(S). The blue dashed vertical lines in the plot of $\log(T_{\rm k})$ versus $\log(n_{\rm H_2})$ indicate the range of $T_{\rm k}$ values calculated using CH$_3$CCH (see Table \ref{table_ch3cch}). 
The vertical dash lines in the other panels show the molecular column densities derived in LTE for $^{13}$CO (first column), C$^{18}$O (second column) and SiO (third column) (see Tables \ref{table_13co} and \ref{table_hnco}).}\label{cornerplot_pos7_comp3}
\end{figure*}
\end{appendix}
\end{document}